%% file: main.tex
\documentclass[aps,prl,reprint,superscriptaddress]{revtex4-2}
\usepackage{amsmath,amssymb,bm,graphicx}
\usepackage{xcolor}
\usepackage[colorlinks=true,linkcolor=blue,citecolor=blue,urlcolor=blue]{hyperref}
\usepackage{cleveref}
\crefname{figure}{Fig.}{Figs.}
\Crefname{figure}{Fig.}{Figs.}
\crefname{table}{Tab.}{Tabs.}
\Crefname{table}{Tab.}{Tabs.}
\crefname{equation}{Eq.}{Eqs.}
\Crefname{equation}{Eq.}{Eqs.}
\crefname{section}{Sec.}{Secs.}
\Crefname{section}{Sec.}{Secs.}
\usepackage{placeins}
\newcommand{\kk}{\mathbf{k}}
\newcommand{\qq}{\mathbf{q}}
\newcommand{\RR}{\mathbf{R}}

\def\ba#1\ea{\begin{align}#1\end{align}}
\newcommand{\LNOn}{La$_{n+1}$Ni$_n$O$_{2n+2}$}

\begin{document}
\title{Electronic Correlations and $d$-Wave Superconductivity in La$_6$Ni$_5$O$_{12}$}

\author{Yue Liu}
\affiliation{Department of Physics, University of Science and Technology of China, Hefei, Anhui 230026, China}

\author{Changming Yue}

\affiliation{State Key Laboratory of Quantum Functional Materials, Department of Physics, Southern University of Science and Technology, Shenzhen 518055, China}
\affiliation{Quantum Science Center of Guangdong-Hong Kong-Macao Greater Bay Area, Shenzhen 518045, China}

\author{Haoyu Hu}
\email{huhaoyu314@ustc.edu.cn}
\affiliation{Department of Physics, University of Science and Technology of China, Hefei, Anhui 230026, China}

\begin{abstract}
The discovery of bulk superconductivity at ambient pressure in the five-layer nickelate La$_6$Ni$_5$O$_{12}$ opens a new route to studying superconductivity in square-planar nickelates. Using density functional theory and dynamical mean-field theory, we find that the low-energy electronic structure is dominated by Ni $d_{x^2-y^2}$ bands, with a small electron pocket near $(\pi,\pi)$ that has predominantly La $d_{xy}$ character and appreciable Ni $d_{z^2}$ weight. 
Electron--electron interactions renormalize the Ni $d_{x^2-y^2}$ bands across all five NiO$_2$ layers, whereas the Ni $d_{z^2}$ and La $d_{xy}$ orbitals exhibit only weak correlation effects. 
Functional renormalization group calculations of a multi-orbital extended Hubbard model and a slave-boson mean-field treatment of the effective $t$--$J$ model both favor spin-singlet $d$-wave pairing that is predominantly intralayer. The gap vanishes where the Fermi surface crosses $k_x=\pm k_y$, yielding a nodal superconducting state. Our study establishes a microscopic basis for understanding electronic correlations and pairing in bulk square-planar nickelates at ambient pressure.
\end{abstract}

\maketitle

The search for superconductivity in nickelates was motivated by their resemblance to the cuprates. In both families, square-planar coordination favors a band with predominantly $d_{x^2-y^2}$ character near the Fermi level~\cite{Botana2020PRX,Karp2020,Wu2020PRB,Kitatani2020npj}. Ni$^{1+}$ in the infinite-layer nickelates also has the same nominal $3d^9$ configuration as Cu$^{2+}$ in the parent cuprates. 
These parallels suggested that hole doping might also induce superconductivity in infinite-layer nickelates. 
The first experimental evidence for superconductivity in nickelates emerged from measurements on Nd$_{0.8}$Sr$_{0.2}$NiO$_2$ thin films~\cite{Li2019}. 
Superconductivity was subsequently observed in other hole-doped infinite-layer nickelates~\cite{Osada2020,Osada2021,Zeng2022,Chow2025} and in thin films of the five-layer square-planar nickelate Nd$_6$Ni$_5$O$_{12}$~\cite{Pan2022,LaBollita2022FiveLayer,Worm2022}. 
These experimental discoveries have motivated extensive theoretical studies of the correlation effect in square-planar nickelates~\cite{Karp2020,Petocchi2020,LaBollita2022FiveLayer,Worm2022}.
However, all of these experimental observations were made in thin films. 
Superconductivity has also been observed in oxygen-richer Ruddlesden--Popper nickelates, both in bulk samples under pressure~\cite{Sun2023,Hou2023,Zhang2024ZeroR,Wang2024La2Pr,Li2026LaSm327,Zhu2024Trilayer,Li2024Trilayer,Zhang2025Trilayer,Shi2025La5311} and in epitaxially strained thin films at ambient pressure~\cite{Ko2025,Zhou2025,Nie2026Superstructures}.
In these compounds, the presence of apical oxygen brings the Ni $d_{z^2}$ states close to the Fermi level~\cite{Luo2023PRL,Zhang2023Dagotto,Shen2023La327,Liu2023La327,LaBollita2024La4310,Wang2024CPLReview,Wang2025NSR,Puphal2026NRP}.
Theoretical studies have highlighted the importance of the multi-orbital character of the low-energy physics, with substantial contributions from both Ni $d_{x^2-y^2}$ and $d_{z^2}$ orbitals~\cite{Yang2023FRG327,Yang2023TwoComp,Lechermann2023La327,Liao2023La327,Qu2024PRL,Sakakibara2024La327,Lu2024La327,Ouyang2024La327,Tian2024La327,Zhang2024Weng,Sakakibara2024La4310,Yang2024FRG4310,Gu2025Wu327,Xia2025La327,Yue2025NSR,Zhang2026La5311}, making the analogy with the cuprates less direct.

The recent observation of bulk superconductivity at ambient pressure in the five-layer square-planar nickelate La$_6$Ni$_5$O$_{12}$ marks an important advance in the study of nickelate superconductivity~\cite{Shi2026La6512}. The transition sets in near 18~K, with zero resistance, diamagnetic shielding, and a specific-heat anomaly providing evidence for bulk superconductivity.
The availability of bulk samples at ambient pressure allows the electronic properties of La$_6$Ni$_5$O$_{12}$ to be studied with probes that are difficult to apply to thin films or under high pressure. 
This discovery has also stimulated theoretical investigations of superconductivity in this compound~\cite{Wang2026La6512,Shao2026La6512}. 
Here, we present a comprehensive microscopic study of La$_6$Ni$_5$O$_{12}$, encompassing its electronic structure, the role of electronic correlations in the normal state, and the nature of the superconducting state.

In this work, we combine first-principles calculations with many-body approaches to examine how electronic correlations renormalize the low-energy bands and which superconducting pairing state is favored. We first use density functional theory (DFT) to investigate the electronic structure of La$_6$Ni$_5$O$_{12}$. We observe that the low-energy states are dominated by Ni $d_{x^2-y^2}$ bands, with an additional electron pocket that has predominantly La $d_{xy}$ character and appreciable Ni $d_{z^2}$ weight. 
We then investigate electronic correlations using dynamical mean-field theory (DMFT)~\cite{Georges1996,Kotliar2006}, with interactions obtained from the constrained random-phase approximation (cRPA)~\cite{cRPA2004}. We find substantial renormalization of the Ni $d_{x^2-y^2}$ bands, while the other orbitals remain weakly to moderately correlated. 
Finally, we study superconductivity via functional renormalization group (fRG) calculations~\cite{metzner2012functional} and a strong-coupling approach based on slave-boson mean-field theory~\cite{RevModPhys.78.17}. Both approaches consistently favor predominantly spin-singlet intralayer $d$-wave pairing with the superconducting order parameters of all five layers in phase, yielding a nodal superconducting state.

\begin{figure}[htp]
 \centering
 \includegraphics[width=\columnwidth]{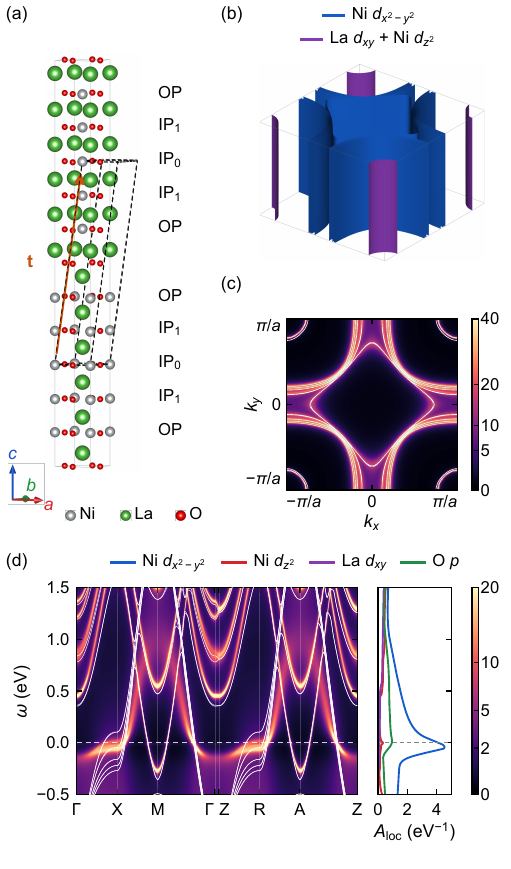}

 \caption{Crystal structure and electronic structure of La$_6$Ni$_5$O$_{12}$.
 (a) Conventional cell with the three inequivalent NiO$_2$ layers labeled as OP, IP$_1$, and IP$_0$. The dashed outline marks a primitive cell, and the arrow indicates the body-centering translation $\bm{t}$.
 (b) Three-dimensional DFT Fermi surface.
 (c) DMFT Fermi surface at $k_z=0$ (color map), overlaid with the DFT Fermi-surface contours (white lines).
 (d) DMFT spectral function overlaid with DFT bands (thin white lines) and orbital-resolved local spectral functions $A_{\mathrm{loc}}(\omega)$ from DMFT, given per spin and per conventional cell. }

 \label{fig:dft}
\end{figure}

\textit{Structure and electronic bands.---}
La$_6$Ni$_5$O$_{12}$ crystallizes in a body-centered tetragonal structure with space group $I4/mmm$, as illustrated in \cref{fig:dft}(a). The primitive cell contains five square-planar NiO$_2$ layers, indexed by $\alpha=1,\ldots,5$ from bottom to top, with adjacent five-layer units separated by fluorite-type La$_2$O$_2$ spacer layers. Mirror symmetry relates layers $\alpha=1$ and $5$, as well as $\alpha=2$ and $4$, yielding three symmetry-inequivalent Ni sites. Accordingly, we refer to $\alpha=1,5$ as the outer layers (OP), $\alpha=2,4$ as the inner layers (IP$_1$), and $\alpha=3$ as the central layer (IP$_0$).

We investigate the electronic structure using density functional theory (DFT) in the conventional unit cell. 
As shown in \cref{fig:dft}(a), the conventional cell contains two five-layer blocks related by the body-centering translation vector $\bm{t}$.
The hopping along the $z$ direction between five-layer blocks is relatively weak, allowing an effective two-dimensional description. In contrast, interlayer hopping within each five-layer block is substantial and plays an essential role in shaping the electronic band structure.

The DFT band structure is shown as thin white lines in \cref{fig:dft}(d) (see also Supplemental Material~\cite{SM}, Sec.~\ref{sec:band_structure}). The low-energy bands are predominantly of Ni $d_{x^2-y^2}$ character. 
Excluding spin degeneracy, the conventional cell gives rise to ten Ni $d_{x^2-y^2}$ Fermi surface sheets [\cref{fig:dft}(b)], which form five nearly degenerate pairs arising from two nearly decoupled five-layer blocks.
A small electron pocket with predominantly La $d_{xy}$ character also appears near $(\pi,\pi)$. 
Both the Ni $d_{x^2-y^2}$-derived and La $d_{xy}$-derived bands disperse weakly along $k_z$, reflecting the quasi-two-dimensional character of the low-energy electronic structure.

We construct a tight-binding model in a Wannier basis comprising Ni $3d$, La $5d$, La $4f$, and O $2p$ orbitals, along with interstitial $s$ orbitals~\cite{Nomura2019,Gu2020,Adhikary2020,Petocchi2020,Plienbumrung2022,Ding2023Hydrogen,Chen2023ChargeOrder,Foyevtsova2023,Meier2024,Li2024Louie,Verhoff2025,Li2025Electride,Zhou2025Interstitial,Zhang2026Interstitial,Peng2026Interstitial}.
To describe the low-energy Ni bands, we also construct a simplified five-orbital model with one Ni $d_{x^2-y^2}$ orbital per layer. The model faithfully reproduces the Ni $d_{x^2-y^2}$ bands and has the single-particle Hamiltonian 
\begin{align}
&[H_{0,\kk}]_{\alpha\beta}
=\bigl[E_\alpha+2t_{1,\alpha}(\cos k_x+\cos k_y)\nonumber\\ 
&+4t_{2,\alpha}\cos k_x\cos k_y 
+2t_{3,\alpha}(\cos 2k_x+\cos 2k_y)\bigr]\delta_{\alpha\beta}\nonumber\\
&
+t_{z,\alpha\beta}+4t'_{z,\alpha\beta}\cos k_x\cos k_y,
\label{eq:five_orbital_h0_main}
\end{align}
where $\kk$ is the momentum and $\alpha,\beta=1,\ldots,5$ label the Ni $d_{x^2-y^2}$ orbitals on the five layers. The model parameters are given in \cref{tab:five_orbital_parameters_main}. 
The splitting of the Fermi surface into five nondegenerate sheets originates from both the inequivalence of the on-site energies and the interlayer hopping of the Ni $d_{x^2-y^2}$ orbitals. The on-site energies differ by $14$--$57$~meV, whereas the vertical hopping amplitudes between adjacent layers have magnitudes of $43$--$48$~meV. 
Since the interlayer hopping is comparable to the on-site energy differences between adjacent layers, each Fermi-surface sheet typically carries weight from several layers.

\begin{table}[htbp]
 \centering
 \caption{Parameters of the simplified five-orbital model given in \cref{eq:five_orbital_h0_main}.}
 \label{tab:five_orbital_parameters_main}
 \begin{tabular}{c|rrrr}
 \hline\hline
$\alpha$ & $E_\alpha$[meV] & $t_{1,\alpha}$[meV] & $t_{2,\alpha}$[meV] & $t_{3,\alpha}$[meV]\\
 \hline
 $1,5$ & $445.134$ & $-366.919$ & $94.422$ & $-47.187$\\
 $2,4$ & $402.394$ & $-363.058$ & $93.958$ & $-44.075$\\
 $3$   & $388.209$ & $-365.545$ & $95.477$ & $-44.715$\\
 \hline\hline
 \end{tabular}
 \par\smallskip
 \begin{tabular}{c|rr}
 \hline\hline
 $(\alpha,\beta)$ & $t_{z,\alpha\beta}$[meV] & $t'_{z,\alpha\beta}$[meV]\\
 \hline
 $(1,2),(4,5)$ & $-43.604$ & $11.582$\\
 $(2,3),(3,4)$ & $-47.297$ & $11.679$\\
 $(2,4)$       & $13.621$ & $0$\\
 \hline\hline
 \end{tabular}
\end{table}

\begin{table}[htbp]
  \centering
 \caption{Average on-site energies of the O $p_\sigma$ and La $d_{xy}$ orbitals relative to the average Ni-$d_{x^2-y^2}$ on-site energy for La$_{n+1}$Ni$_n$O$_{2n+2}$ with $n=2,3,4,5,\infty$. The average hole doping per NiO$_2$ layer, $p_{\mathrm{NiO}_2}$, is measured relative to half filling and obtained by excluding the contribution from the La $d_{xy}$ bands.}
  \label{tab:cef_result_main}
  \begin{tabular}{l|c|c|c}
    \hline\hline
    & $\Delta E_{p_\sigma@\mathrm{O}}$ [eV]
    & $\Delta E_{d_{xy}@\mathrm{La}}$ [eV] & $p_{\mathrm{NiO}_2}$\\
    \hline
    $n=\infty$ & $-4.004$ & 4.223 & 0.085 \\
    $n=5$      & $-3.676$ & 4.437 & 0.219 \\
    $n=4$      & $-3.620$ & 4.456 & 0.261 \\
    $n=3$      & $-3.484$ & 4.587 & 0.333 \\
    $n=2$      & $-3.208$ & 4.890 & 0.500 \\
    \hline\hline
  \end{tabular}
\end{table}

We also compare the electronic structure of La$_6$Ni$_5$O$_{12}$ with those of other members of the La$_{n+1}$Ni$_n$O$_{2n+2}$ series, where $n$ is the number of NiO$_2$ layers per building block. In the limit $n\to\infty$, the series approaches the infinite-layer nickelate LaNiO$_2$, with one NiO$_2$ layer per primitive cell. 
We define the relative on-site energy of orbital $\alpha$ as
$\Delta E_\alpha = \overline{E}_\alpha
-\overline{E}_{d_{x^2-y^2}@\mathrm{Ni}}$, where $\alpha$ specifies the atomic species and orbital character, and $\overline{E}_\alpha$ denotes the average on-site energy of all orbitals of type $\alpha$ in the unit cell. 
\Cref{tab:cef_result_main} lists the $\Delta E_\alpha$ values for the O $p_\sigma$ and La $d_{xy}$ orbitals. 
Here $p_\sigma$ denotes the oxygen $p$ orbital that is oriented along the in-plane Ni--O bond. As $n$ increases, the O $p_\sigma$ on-site energy moves farther below the Ni $d_{x^2-y^2}$ level. 
At the same time, as $n$ increases, the La $d_{xy}$ bands shift downward and cross the Fermi level for $n=4,5,\infty$. In each of these three compounds, the electron pocket near $(\pi,\pi)$ contributes to additional hole doping of the Ni $d_{x^2-y^2}$ bands. 
We estimate the average hole doping per NiO$_2$ layer, $p_{\mathrm{NiO}_2}$, by excluding the contribution from the La $d_{xy}$ bands. The results are listed in \cref{tab:cef_result_main}. 
As $n$ decreases, the magnitude of the on-site energy separation $|\Delta E_{p_\sigma@\mathrm{O}}|$ decreases, which is expected to favor stronger superexchange. At the same time, the calculated hole concentration increases from $0.22$ at $n=5$ to $0.50$ at $n=2$. 
At smaller $n$, the higher hole concentration may suppress superconductivity enough to outweigh any enhancement of pairing from stronger superexchange. This may help explain the absence of bulk superconductivity at ambient pressure in La$_3$Ni$_2$O$_6$ ($n=2$) and La$_4$Ni$_3$O$_8$ ($n=3$). 
We also note that this comparison is qualitative. Our calculations assume ideal stoichiometry, whereas the precise oxygen content of the superconducting La$_6$Ni$_5$O$_{12}$ single crystals remains uncertain~\cite{Shi2026La6512}. 
Residual apical oxygen after incomplete reduction could therefore shift the hole concentration away from the calculated value. 
Finally, we find that $|\Delta E_{p_\sigma@\mathrm{O}}|$ in La$_6$Ni$_5$O$_{12}$ is approximately $2.2$--$2.8$ times that in five-layer cuprates (see Supplemental Material~\cite{SM}, Sec.~\ref{sec:five_layer_cuprates}), suggesting weaker superexchange coupling and providing a possible explanation for the lower observed $T_c$.

\textit{Electronic correlations.---}
We investigate electronic correlations of La$_6$Ni$_5$O$_{12}$ by applying DMFT to the multi-band Hubbard model with the full tight-binding Hamiltonian. 
The on-site multi-orbital interactions within the Ni $3d$ and La $5d$ correlated subspace are determined using cRPA, which yields on-site Hubbard interactions of $U\approx 5.9\text{--}6.1\,\mathrm{eV}$ for the Ni $d_{x^2-y^2}$ orbitals (see Supplemental Material~\cite{SM}, Sec.~\ref{sec:dmft_weights}).
To examine the dependence of correlation effects on interaction strength, we multiply all interaction parameters by a common scaling factor $r_U$, with $r_U=1$ corresponding to the original cRPA values. In the DMFT calculations, all Ni and La $d$ orbitals are treated as correlated degrees of freedom, and the self-energy is assumed to be local to each atomic site.

\begin{figure}[t]
 \centering
 \includegraphics[width=\columnwidth]{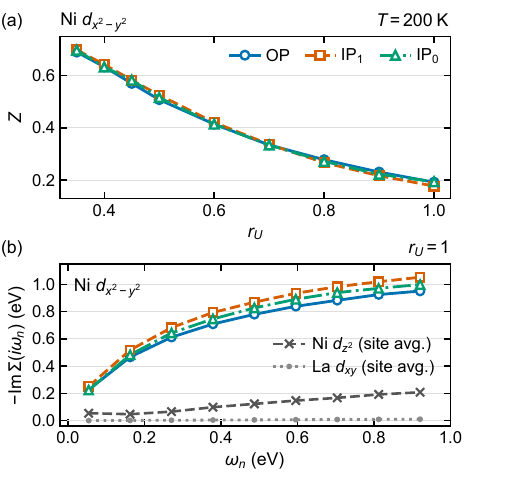}
 \caption{DMFT quasiparticle weights and Matsubara self-energies at $T=200$~K.
 (a) Ni $d_{x^2-y^2}$ quasiparticle weights $Z$ of the outer (OP), inner (IP$_1$), and central (IP$_0$) NiO$_2$ layers as functions of the interaction scaling factor $r_U$, estimated from the lowest positive Matsubara frequency.
 (b) Negative imaginary part of the diagonal Matsubara self-energy, $-\mathrm{Im}\,\Sigma(i\omega_n)$, for $\omega_n>0$ at $r_U=1$, comparing the layer-resolved Ni $d_{x^2-y^2}$ orbitals (OP, IP$_1$, and IP$_0$) with the site-averaged Ni $d_{z^2}$ and La $d_{xy}$ orbitals.
 }
 \label{fig:dmft}
\end{figure}

\Cref{fig:dft}(c) shows the zero-energy DMFT spectral intensity at $r_U=1$. The resulting Fermi surface is qualitatively similar to that obtained from DFT (see Supplemental Material~\cite{SM}, Sec.~\ref{sec:dmft_spectra}). The single-particle spectrum in \cref{fig:dft}(d) shows substantial renormalization of the predominantly Ni $d_{x^2-y^2}$ bands relative to the DFT dispersions. The quasiparticle weights extracted from the self-energies are $Z_{\mathrm{OP}}\simeq 0.192$, $Z_{\mathrm{IP}_1}\simeq 0.178$, and $Z_{\mathrm{IP}_0}\simeq 0.194$ for the outer, inner, and central NiO$_2$ layers, respectively. 
This weak layer dependence is also reflected in the similar frequency dependence of the Ni $d_{x^2-y^2}$ self-energies across the three inequivalent layers, as shown in \cref{fig:dmft}(b). 
The Matsubara self-energies in \cref{fig:dmft}(b) also indicate weaker renormalization for Ni $d_{z^2}$ and La $d_{xy}$. 
We also comment that hole-doped cuprates are commonly described as doped charge-transfer insulators, with substantial oxygen character in their low-energy states. 
In La$_6$Ni$_5$O$_{12}$, hybridization between Ni $d_{x^2-y^2}$ and O $p$ likewise gives appreciable oxygen weight near the Fermi energy, where the DMFT value of $A_{\mathrm{loc}}(0)$ for O $p$ is approximately $23\%$ of that for Ni $d_{x^2-y^2}$. Despite the renormalization of the Ni $d_{x^2-y^2}$ bands as shown in \cref{fig:dft}(d), 
we do not find clear signatures of Hubbard bands in either the momentum-resolved spectral function or $A_{\mathrm{loc}}(\omega)$, suggesting that electronic correlations manifest primarily through band renormalization and spectral broadening (see Supplemental Material~\cite{SM}, Sec.~\ref{sec:dmft_spectra}).

We further examine how the electronic structure depends on the interaction strength. The Fermi surface barely changes over the range $r_U\in[0.35,1.0]$ (see Supplemental Material~\cite{SM}, Sec.~\ref{sec:dmft_interaction_scan}).
As shown in \cref{fig:dmft}(a), the quasiparticle weights $Z_{\mathrm{OP}}$, $Z_{\mathrm{IP}_1}$, and $Z_{\mathrm{IP}_0}$ increase from $\sim 0.2$ to $\sim 0.7$ as $r_U$ decreases from $1.0$ to $0.35$, and exhibit only weak layer dependence throughout this range.

\begin{figure}[t]
 \centering
 \includegraphics[width=\columnwidth]{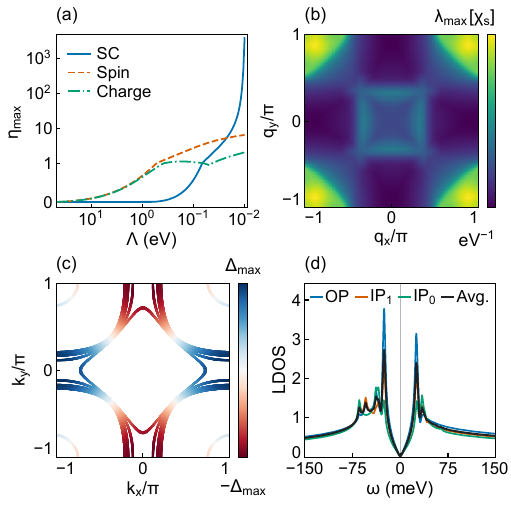}
 \caption{
 (a) Largest eigenvalue $\eta_{\max}$ of the dimensionless susceptibility kernel in the pairing, spin, and charge channels as a function of the energy scale $\Lambda$.
(b) Largest eigenvalue $\lambda_{\max}$ of the static spin-susceptibility matrix at each momentum $\qq$. The maxima occur at $(q_x,q_y)/\pi=(\pm0.875,\pm0.875)$. 
(c) Trace of the pairing matrix evaluated on the Fermi surface, exhibiting nodes where the Fermi surface crosses the lines $k_x=\pm k_y$.
(d)  Local density of states (LDOS) in the superconducting phase obtained from the slave-boson mean-field calculation of the five-layer $t$--$J$ model. The spectra are shown for the outer (OP), inner (IP$_1$), and central (IP$_0$) layers, along with the average over all five layers (Avg.). 
 }
 \label{fig:frg}
\end{figure}

\textit{$d$-wave superconductivity.---} 
Having established the normal-state electronic structure and correlation effects, we now turn to the superconductivity, which has been observed experimentally with an onset temperature of approximately 18~K~\cite{Shi2026La6512}.
We employ two complementary approaches to investigate the superconducting pairing instabilities. The first approach uses fRG as implemented in \texttt{divERGe}~\cite{SciPostPhysCodeb.26}, which treats fluctuations in the particle--hole and particle--particle channels on equal footing. The second uses a slave-boson mean-field treatment of an effective $t$--$J$ model in the strong-coupling regime.
Both approaches favor $d$-wave superconducting pairing.

In our fRG calculations, we employ the full tight-binding model and track the flow of the interaction vertex within the Ni $d_{x^2-y^2}$ orbital subspace. 
By progressively lowering the cutoff scale $\Lambda$, we follow the evolution of the interaction vertex in the particle--particle ($P$), crossed particle--hole ($C$), and direct particle--hole ($D$) channels, associated with superconducting, spin, and charge fluctuations, respectively. 
For each channel and at each scale, we extract the largest eigenvalue $\eta_{\max}$ of the dimensionless kernel $-\sqrt{\chi_0}\mathcal{V}\sqrt{\chi_0}$, where $\chi_0$ denotes the corresponding bare susceptibility obtained from fermionic bubbles and $\mathcal{V}$ is the corresponding interaction vertex (see Supplemental Material~\cite{SM}, Sec.~\ref{sec:frg_eta_definition} for details).
Singular growth of $\eta_{\max}$ signals an ordering instability in the related channel. 
The flow of $\eta_{\max}$ is shown in \cref{fig:frg}(a). 
As $\Lambda$ decreases, spin fluctuations are initially enhanced. 
The dominant spin fluctuations are antiferromagnetic, with the strongest response occurring at momentum transfers near $(\pi,\pi)$ as shown in \cref{fig:frg}(b). 
Upon further lowering $\Lambda$, the spin fluctuations generate an effective attractive interaction in the pairing channel, and superconductivity emerges as the leading instability [\cref{fig:frg}(a)]. The leading pairing state exhibits $d_{x^2-y^2}$-wave symmetry, with nodes located where the Fermi surface crosses the lines $k_x=\pm k_y$, as illustrated by the 
trace of the pairing matrix evaluated on the Fermi surface
in \cref{fig:frg}(c). 
We also examine the dependence on the initial interaction strength by varying the overall scaling factor $r_U$. Superconductivity remains the leading instability throughout the range considered, $r_U\in[0.75,1.25]$ (see Supplemental Material~\cite{SM}, Sec.~\ref{sec:frg_results}).

In addition, we also investigate superconductivity in the strong-coupling regime using a $t$--$J$ model derived from the simplified five-orbital model in the large-$U$ limit. We adopt a hole-doped description, consistent with the hole doping of the NiO$_2$ layers found in our \textit{ab initio} calculations.
A Schrieffer--Wolff transformation~\cite{PhysRev.149.491,PhysRevB.37.9753} projects out doubly occupied states and yields projected hopping and superexchange terms.
The no-double-occupancy constraint is enforced via a slave-boson representation~\cite{PhysRevB.38.5142,RevModPhys.78.17}.
We introduce a bosonic holon $b_{\RR,\alpha}$ and a fermionic spinon $f_{\RR,\alpha,\sigma}$ such that the original electron operator becomes $c_{\RR,\alpha,\sigma}=b^\dagger_{\RR,\alpha}f_{\RR,\alpha,\sigma}$.
Solving the mean-field equations self-consistently yields a superconducting state characterized by a nonzero boson condensate amplitude and finite spinon pairing. The pairing has $d$-wave symmetry, consistent with the fRG result. 
The superconducting LDOS in \cref{fig:frg}(d) shows a V-shaped suppression near the Fermi level, consistent with a nodal gap.
In addition to the superconducting coherence peaks, the LDOS exhibits peaks associated with van Hove singularities in the normal-state band structure away from the Fermi level.

Finally, we comment that the fRG and strong-coupling slave-boson calculations yield the same qualitative picture. 
Both approaches favor spin-singlet, predominantly intralayer $d$-wave pairing. The leading momentum dependence of the electron pair amplitude is 
\begin{align}
 \label{eq:dwavepairing}
 \langle c_{-\kk,\alpha,-\sigma}c_{\kk,\alpha,\sigma}\rangle
 &\propto \sigma\Delta_\alpha(\cos k_x-\cos k_y),
\end{align}
where $\Delta_\alpha$ denotes the electron pairing amplitude on layer $\alpha$. The pairing amplitudes share a common phase across all five layers, $\arg\Delta_\alpha=\phi$, due to the effective Josephson coupling induced by the interlayer hopping. 
Both approaches yield a larger pairing amplitude on the outer layers than on the inner layers. Specifically, we obtain $|\Delta_{\mathrm{OP}}|:|\Delta_{\mathrm{IP}_1}|:|\Delta_{\mathrm{IP}_0}|\approx 1.00:0.96:0.78$ from fRG and $1.00:0.89:0.87$ from the slave-boson calculation (see Supplemental Material~\cite{SM}, Secs.~\ref{sec:frg_results} and \ref{sec:tj_model}).

\textit{Summary.---}
In summary, we have investigated the electronic structure, correlations, and pairing instabilities of the five-layer nickelate superconductor La$_6$Ni$_5$O$_{12}$. The low-energy electronic structure is dominated by Ni $d_{x^2-y^2}$ bands, whose Fermi surfaces are influenced by interlayer hopping. A small electron pocket with La $d_{xy}$ character appears near $(\pi,\pi)$. 
Our DMFT calculations reveal that band renormalization occurs predominantly in the Ni $d_{x^2-y^2}$ bands, while the other orbitals remain weakly correlated. 
Both fRG calculations and the slave-boson mean-field theory identify spin-singlet $d$-wave pairing as the leading superconducting instability. The pairing predominantly involves intralayer Ni $d_{x^2-y^2}$ electrons, with a common phase across all five layers. The gap vanishes where the Fermi surface crosses the lines $k_x=\pm k_y$, yielding a nodal superconducting state.

{\it Acknowledgements. ---}\
We thank Xianhui Chen, \mbox{Junfeng He}, Tao Wu, Zhenyu Wang, Jianjun Ying, and Mengzhu Shi for useful discussions.
Changming Yue acknowledges support from the Guangdong Major Project of Basic Research (Grant No. 2025B0303000004), the Guangdong Provincial Quantum Science Strategic Initiative (Grant Nos. GDZX2401004 and GDZX2501001-1), and the National Natural Science Foundation of China (Grant No. 12474231).
We also thank the Supercomputing Center of USTC for providing computational resources for this work.

\textit{Data availability.---}
The Wannier Hamiltonians and data from our DFT, cRPA, DMFT, and fRG calculations are publicly available on Figshare~\cite{Liu2026Figshare}.

\FloatBarrier
\bibliography{references}
\include{appendix}

\end{document}

%% file: appendix.tex
\onecolumngrid
\raggedbottom
\setcounter{figure}{0}
\setcounter{table}{0}
\setcounter{equation}{0}
\setcounter{section}{0}
\setcounter{subsection}{0}
\renewcommand{\theHfigure}{supp.\arabic{figure}}
\renewcommand{\theHtable}{supp.\arabic{table}}
\renewcommand{\theHequation}{supp.\arabic{equation}}
\renewcommand{\theHsection}{supp.\arabic{section}}

\begin{center}
\large\textbf{Supplemental Material}\\ 
\end{center}

\renewcommand{\thefigure}{S\arabic{figure}}

\renewcommand{\thetable}{S\arabic{table}}

\setcounter{secnumdepth}{2}
\renewcommand{\thesection}{\arabic{section}}

\renewcommand{\theequation}{S\arabic{equation}}

\tableofcontents

\clearpage

\section{Crystal structure}
There exists a series of reduced Ruddlesden--Popper (square-planar) nickelates with chemical formula $R_{n+1}$Ni$_n$O$_{2n+2}$, where $R$ denotes a rare-earth ion. In this manuscript, we focus on $R=\mathrm{La}$. In the infinite-layer limit $n\rightarrow \infty$, the structure reduces to $R$NiO$_2$. 
For finite $n$, the crystal belongs to the body-centered tetragonal space group $I4/mmm$ (space group 139), whereas the infinite-layer compound belongs to the primitive tetragonal space group $P4/mmm$ (space group 123). The essential difference is the additional body-centering translation present in the finite-layer structures.
For both cases, we can take the lattice vectors
\ba 
\bm{a}_1 =\begin{bmatrix}
    a & 0 & 0 
\end{bmatrix},\quad 
\bm{a}_2=
\begin{bmatrix}
    0 & a & 0 
\end{bmatrix},\quad \bm{a}_3 = \begin{bmatrix}
    0 & 0 & c
\end{bmatrix}.
\ea 
For $P4/mmm$, these lattice vectors define a primitive unit cell. For $I4/mmm$, the lattice vectors define the conventional cell, which has twice the volume of the corresponding primitive cell. 
The lattice vectors of the primitive cell of $I4/mmm$ are 
\ba 
\bm{a}^{\text{primitive}}_1 =\frac{1}{2}\begin{bmatrix}
    -a & a & c 
\end{bmatrix},\quad 
\bm{a}^{\text{primitive}}_2=\frac{1}{2}
\begin{bmatrix}
    a & -a & c 
\end{bmatrix},\quad \bm{a}^{\text{primitive}}_3 =\frac{1}{2} \begin{bmatrix}
    a & a & -c
\end{bmatrix}.
\ea 

We next discuss the Wyckoff positions of the atoms. Within the conventional cell, there are $2n+2$ La atoms, $2n$ Ni atoms, and $4n+4$ O atoms. The relevant Wyckoff positions are summarized in \cref{eq:wykoff_pos_table}. The Wyckoff positions of each atom are listed below:
\begin{itemize}
    \item For $n=2m+1$ (SG 139), Ni occupies one $2b$ Wyckoff position and $m$ symmetry-inequivalent $4e$ Wyckoff positions. La occupies $m+1$ symmetry-inequivalent $4e$ Wyckoff positions. O occupies one $4c$ Wyckoff position, $m$ symmetry-inequivalent $8g$ Wyckoff positions, and one $4d$ Wyckoff position.
    \item For $n=2m$ (SG 139), Ni occupies $m$ symmetry-inequivalent $4e$ Wyckoff positions. La occupies one $2b$ Wyckoff position and $m$ symmetry-inequivalent $4e$ Wyckoff positions. O occupies $m$ symmetry-inequivalent $8g$ Wyckoff positions and one $4d$ Wyckoff position.
    \item For $n=\infty$ (SG 123), Ni occupies one $1a$ Wyckoff position with site-symmetry group $4/mmm$. La occupies one $1d$ Wyckoff position with site-symmetry group $4/mmm$, while O occupies one $2f$ Wyckoff position (site-symmetry group $mmm.$).
\end{itemize}

We further discuss the structures for the $n=2m+1$ cases, with particular emphasis on the $n=5$ compound studied in this manuscript. 
The system has a layered structure. The relevant building blocks are 
\begin{itemize}
    \item NiO$_2$ layer: Ni$@(0,0,z)$, O$@(0,\frac{1}{2},z),(\frac{1}{2},0,z)$.
    \item La layer: La$@(\frac{1}{2},\frac{1}{2},z)$.
    \item O layer: O$@(0,\frac{1}{2},\frac{1}{4}),(\frac{1}{2},0,\frac{1}{4})$.
\end{itemize}
Within each primitive cell, a central NiO$_2$ layer is located at $z=\frac{1}{2}$ and is formed by Ni$@2b$ and O$@4c$.
In addition, there are $2m$ NiO$_2$ layers located symmetrically on the two sides of the central NiO$_2$ plane. The additional NiO$_2$ planes are formed by Ni$@4e$ and O$@8g$. Between neighboring NiO$_2$ layers, there is a La layer. An additional La layer is located outside the outermost NiO$_2$ plane. Finally, an O layer formed by O$@4d$ is located between the two outermost La layers of neighboring multilayer blocks. 

\begin{table}[!hb]
\centering
\small
\renewcommand{\arraystretch}{0.95}
\begin{tabular}{c|c|c}
        Wyckoff position & Site-symmetry group & Coordinates  \\
        \hline
        $2a$ & $4/mmm$ & $(0,0,0)$\\
        $2b$ & $4/mmm$ & $(0,0,\frac{1}{2})$\\
        $4c$ & $mmm.$ & $(0,\frac{1}{2},0)$, $(\frac{1}{2},0,0)$\\ 
        $4d$ & $\overline{4}m2$ & $(0,\frac{1}{2},\frac{1}{4})$, $(\frac{1}{2},0,\frac{1}{4})$\\ 
        $4e$ & $4mm$ & $(0,0,z)$, $(0,0,-z)$ \\
        $8g$ & $2mm.$ & $(0,\frac{1}{2},z)$, $(0,\frac{1}{2},-z)$, $(\frac{1}{2},0,z)$, $(\frac{1}{2},0,-z)$
    \end{tabular}
    \caption{Relevant Wyckoff positions of space group 139. Within the conventional cell, for each listed fractional coordinate $(x,y,z)$, one should also include the body-centered partner $(x+\frac{1}{2},y+\frac{1}{2},z+\frac{1}{2})$.}
    \label{eq:wykoff_pos_table}
\end{table}
\FloatBarrier

\section{Band structure} 
\label{sec:band_structure}
We performed DFT calculations for \LNOn{} with $n=2,3,4,5,\infty$ using the Vienna \textit{Ab initio} Simulation Package (VASP)~\cite{Kresse1996CMS,Kresse1996PRB,Kresse1999PAW}.
We used the Perdew--Burke--Ernzerhof (PBE) exchange-correlation functional~\cite{Perdew1996PBE} with a plane-wave energy cutoff of $600\,\mathrm{eV}$.
The self-consistent DFT calculations used $\Gamma$-centered $k$-point meshes of $11\times11\times3$ for $n=2,3,4$, $7\times7\times3$ for $n=5$, and $11\times11\times13$ for $n=\infty$.
The Wannier basis constructed using \texttt{Wannier90}~\cite{Pizzi2020Wannier90} contains Ni $3d$, O $2p$, La $5d$ and $4f$, and interstitial $s$ orbitals centered at the vacant apical oxygen sites between neighboring NiO$_2$ layers. Using the Wyckoff convention of \cref{eq:wykoff_pos_table}, these vacant apical sites occupy $m$ symmetry-inequivalent $4e$ positions for odd $n=2m+1$ (SG 139), one $2a$ position and $m-1$ symmetry-inequivalent $4e$ positions for even $n=2m$ (SG 139), and the $1b$ position $(0,0,\frac{1}{2})$ (site-symmetry group $4/mmm$) for $n=\infty$ (SG 123).

We also briefly discuss electron counting in the system.
The neutral atomic valence configurations are 
$
\mathrm{La}: 5d^1 6s^2,
\mathrm{Ni}: 3d^8 4s^2,
\mathrm{O}: 2s^2 2p^4
$.
For the stoichiometric electron count in the Wannier subspace, we assign
$$
\mathrm{La}: 3,\qquad
\mathrm{Ni}: 10,\qquad
\mathrm{O}: 4,\qquad
\text{interstitial }s: 0
$$
electrons per atom or vacant apical site, respectively.
Therefore, the filling per formula unit is
$
3(n+1)+10n+4(2n+2) = 21n+11.
$
For finite $n$, the conventional cell contains two formula units, giving a filling of 
\ba 
N_e = 42n+22.
\ea 
Equivalently, in the ionic picture, La is treated as
$\mathrm{La}^{3+}$ and O as $\mathrm{O}^{2-}$. Charge neutrality gives $\mathrm{Ni}^{(1+\frac{1}{n})+}$, which leads to the same total filling. 
For LaNiO$_2$, one Ni $3d^9$ shell and two O $2p^6$ shells give 21 electrons per primitive cell.

\begin{figure}[!hbp]
    \centering
    \includegraphics[width=1.0\linewidth]{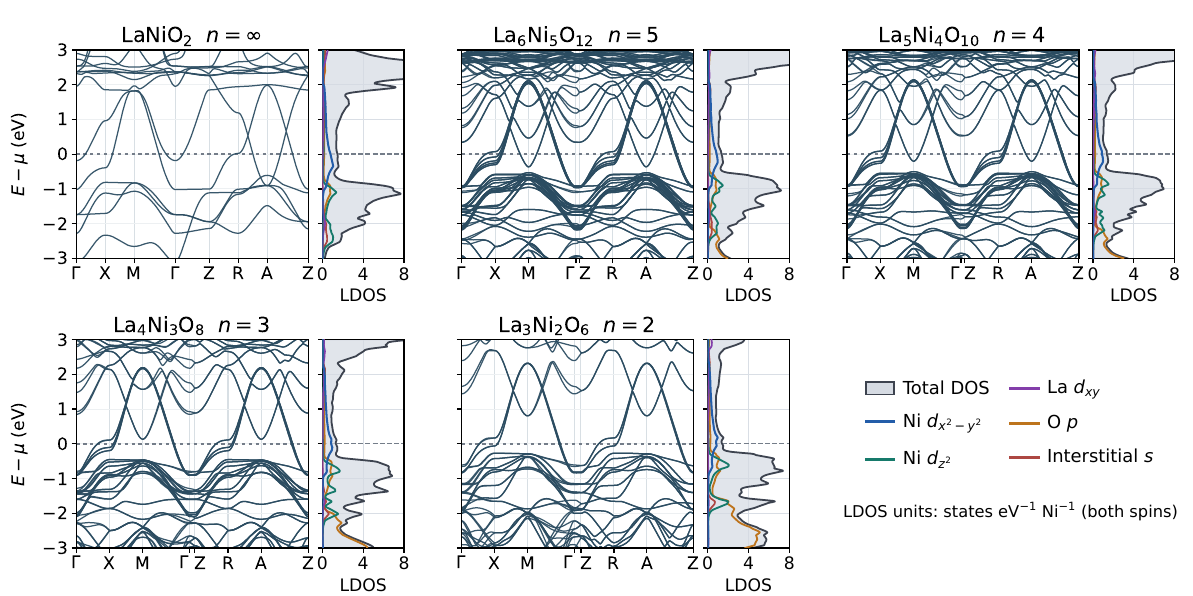}
    \caption{Wannier dispersions and orbital-resolved LDOS for \LNOn{} with $n=\infty,5,4,3,2$.
    The LDOS is summed over both spins and normalized per Ni atom (divided by the number of Ni atoms per unit cell) to enable direct comparison across structures with different numbers of Ni atoms. }
    \label{fig:full_disp}
\end{figure}

\begin{figure}[!htbp]
    \centering
    \includegraphics[width=0.85\linewidth]{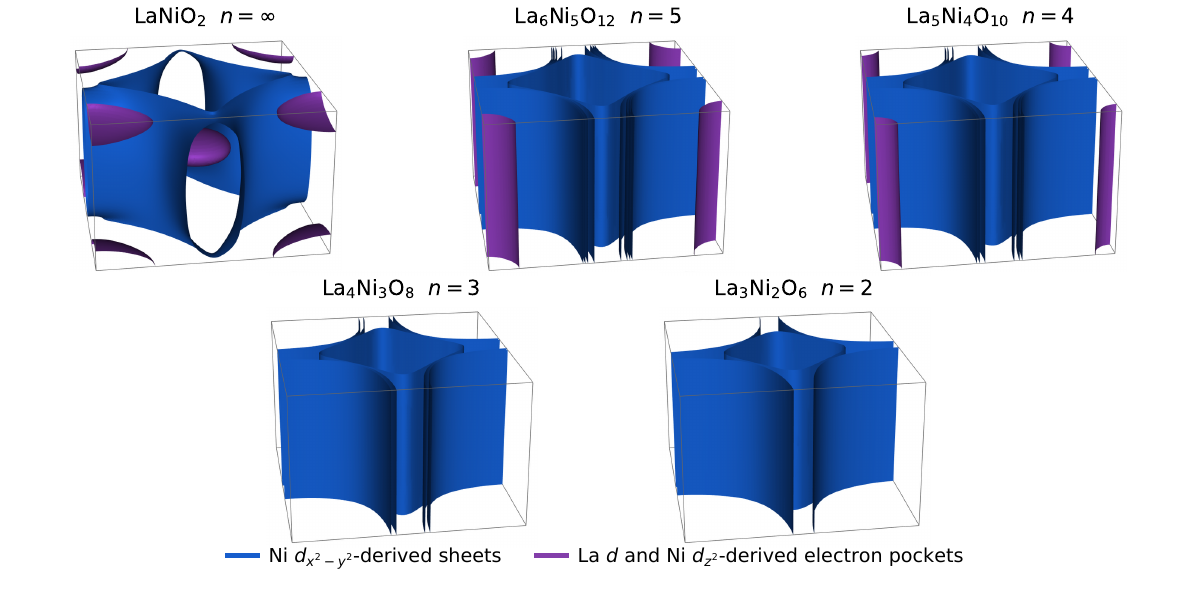}
    \caption{Three-dimensional Fermi surfaces for $n=\infty,5,4,3,2$. Blue denotes Ni $d_{x^2-y^2}$-derived sheets, and purple denotes La $d$ and Ni $d_{z^2}$-derived electron pockets.}
    \label{fig:fs}
\end{figure}

\FloatBarrier

The dispersions and LDOS are shown in \cref{fig:full_disp}, and the corresponding three-dimensional Fermi surfaces are shown in \cref{fig:fs}.

In \cref{fig:full_disp}, the conventional cell for $n=2,3,4,5$ has $2n$ predominantly Ni $d_{x^2-y^2}$ bands per spin. 
LaNiO$_2$ has one Ni $d_{x^2-y^2}$ band per spin in its primitive cell. 
The Ni $d_{x^2-y^2}$ orbitals give the largest contribution to the DOS near the Fermi energy for $n=2,3,4,5,\infty$, accounting for roughly $55$--$66\%$ of the total DOS.
For $n=2,3,4,5$, the strongest Ni $d_{z^2}$ peaks in the plotted energy window lie about $0.6$--$1.1$~eV below the Fermi energy.

For $n=2,3,4,5$, the bands with La $d_{xy}$ character have minima near $M$ and $A$. The lowest of these minima lies approximately $0.805$~eV above the Fermi energy for $n=2$, $0.130$~eV above the Fermi energy for $n=3$, $0.203$~eV below the Fermi energy for $n=4$, and $0.367$~eV below the Fermi energy for $n=5$. For $n=4,5$, the La $d_{xy}$ band crosses the Fermi energy.

For $n=\infty$, both the Ni $d_{x^2-y^2}$ band and La $d_{xy}$ bands have stronger dispersion along the $z$ direction. 
For $n=2,3,4,5$, the La $d_{xy}$ bands exhibit substantial interlayer hopping but weak $k_z$ dispersion. Instead, the interlayer coupling gives rise to standing-wave states along the stacking direction, effectively confining the electronic states within individual unit cells. 

In \cref{fig:fs}, the Ni-derived sheets for $n=2,3,4,5$ are nearly cylindrical, and La-derived electron pockets appear at the in-plane zone corners for $n=4$ and $n=5$. LaNiO$_2$ has an additional La-derived electron pocket around $\Gamma$.

For $n=4,5,\infty$, the additional electron pockets give rise to self-doping of the NiO$_2$ layers. We determine the NiO$_2$ electron count from the occupied momentum-space volumes $V_{d_{x^2-y^2}@\mathrm{Ni}}$ of the bands with predominantly Ni $d_{x^2-y^2}$ character. We then define the layer-averaged hole concentration relative to half filling as
\begin{align}
p_{\mathrm{NiO}_2}
=1-\frac{2}{N_{\mathrm{Ni}}}
\frac{V_{d_{x^2-y^2}@\mathrm{Ni}}}{V_{\mathrm{BZ}}},
\end{align}
where $N_{\mathrm{Ni}}$ is the number of Ni atoms per unit cell, the factor of two accounts for spin degeneracy, and $V_{\mathrm{BZ}}$ is the volume of the corresponding first Brillouin zone. Note that, due to the self-doping effect, the hole concentration calculated here is larger than the nominal value for $n=4,5,\infty$.

We further extract orbital on-site energies from the Wannier tight-binding model. These energies are not gauge invariant and depend on the Wannierization procedure. However, we expect their qualitative trends to remain robust across reasonable choices of Wannier orbitals. 
We average the on-site energies over sites with the same atomic species and orbital character, denoting the resulting average by $\overline{E}_\alpha$, where $\alpha$ labels both the atomic species and orbital character. 
 Taking the average Ni $d_{x^2-y^2}$ on-site energy as the reference for each compound, we define
\begin{align}
\Delta E_\alpha
= \overline{E}_\alpha-\overline{E}_{d_{x^2-y^2}@\mathrm{Ni}}.
\end{align}
The results are summarized in \cref{tab:cef_result}, where $p_\sigma$ denotes the oxygen $p$ orbital oriented along the in-plane Ni--O bond.

\begin{table}[htbp]
  \centering
  \begin{tabular}{l|c|c|c|c|c}
    \hline
    Layer number
    & $\Delta E_{d_{z^2}@\mathrm{Ni}}$ [eV]
    & $\Delta E_{d_{xz}@\mathrm{Ni}},\,\Delta E_{d_{yz}@\mathrm{Ni}}$ [eV]
    & $\Delta E_{d_{xy}@\mathrm{Ni}}$ [eV]
    & $\Delta E_{p_\sigma@\mathrm{O}}$ [eV]
    & $\Delta E_{d_{xy}@\mathrm{La}}$ [eV] \\
    \hline
    $n=\infty$ & -0.009 & -0.637 & -0.815 & -4.004 & 4.223 \\
    $n=5$      & +0.106 & -0.483 & -0.798 & -3.676 & 4.437 \\
    $n=4$      & +0.102 & -0.471 & -0.793 & -3.620 & 4.456 \\
    $n=3$      & +0.153 & -0.413 & -0.792 & -3.484 & 4.587 \\
    $n=2$      & +0.224 & -0.307 & -0.784 & -3.208 & 4.890 \\
    \hline
  \end{tabular}
  \caption{For each compound, $\Delta E_\alpha$ is the average on-site energy of orbital $\alpha$ relative to the average on-site energy of the Ni $d_{x^2-y^2}$ orbitals, where $p_\sigma$ denotes the planar oxygen $p$ orbital oriented along the in-plane Ni--O bond.}
  \label{tab:cef_result}
\end{table}

\Cref{tab:cef_result} summarizes the overall trends from $n=2$ to $n=\infty$. As $n$ increases, the O $p_\sigma$ on-site energy decreases relative to the Ni $d_{x^2-y^2}$ reference, increasing the energy separation between these orbitals. Meanwhile, the La $d_{xy}$ on-site energy also decreases, consistent with the downward shift of the corresponding bands as shown in \cref{fig:full_disp}. 
As $n$ increases, the on-site energies of the Ni $d_{xz}$, $d_{yz}$, and $d_{xy}$ orbitals decrease relative to the Ni $d_{x^2-y^2}$ reference, and the Ni $d_{z^2}$ on-site energy follows the same overall trend. For $n=2,3,4,5$, the Ni $d_{z^2}$ on-site energy lies above that of Ni $d_{x^2-y^2}$, contrary to the conventional crystal-field ordering expected for square-planar coordination. 
Particular care is needed when interpreting the Ni $d_{z^2}$ on-site energy, which is sensitive to the choice of Wannier basis.
In the present construction, the unconventional behavior can be attributed to the additional interstitial $s$ orbital. 
This interstitial $s$ orbital is spatially close to the Ni sites and hybridizes strongly with the Ni $d_{z^2}$ states. 
The inclusion of the interstitial $s$ orbital can therefore modify the spatial character of the resulting Ni $d_{z^2}$ Wannier orbitals, making their on-site energies less directly comparable to those expected from an atomic crystal-field picture. 
By contrast, when the interstitial $s$ orbital is excluded from the Wannier construction, the Ni $d_{z^2}$ on-site energy indeed remains below that of Ni $d_{x^2-y^2}$ and decreases with increasing $n$, following the trend of the other Ni $d$ orbitals. This sensitivity reflects the basis dependence of the on-site energies rather than a change in the underlying electronic structure. Provided that both Wannier models accurately reproduce the target bands, the low-energy dispersions remain unchanged within the accuracy of the Wannier interpolation.

\subsection{Comparison with five-layer cuprates}
\label{sec:five_layer_cuprates}
\begin{figure}[!htbp]
 \centering
 \includegraphics[width=0.84\linewidth]{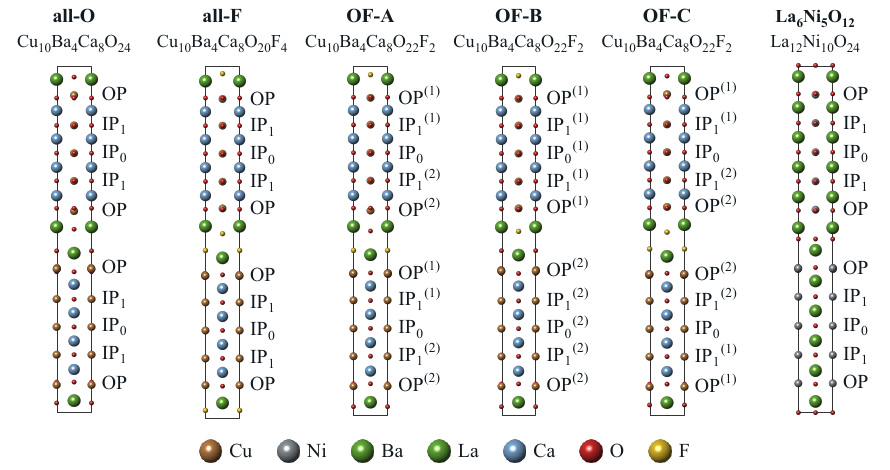}
 \caption{Conventional cells of the five cuprate structures and La$_6$Ni$_5$O$_{12}$ viewed along $a$. OP, IP$_1$, and IP$_0$ denote the outer, inner, and central planes. Superscripts label inequivalent planes of the same type.}
 \label{fig:five_layer_structures}
\end{figure}

We now compare La$_6$Ni$_5$O$_{12}$ with the five-layer cuprates Ba$_2$Ca$_4$Cu$_5$O$_{10}$(F$_x$O$_{1-x}$)$_2$~\cite{Iyo2001OxyfluorideCuprates,Shimizu2012FiveLayerCuprates,Kunisada2020FermiPockets}.
Here $x$ is the fraction of the four apical ligand sites in the conventional cell occupied by F.
We consider $x=0$ (all-O), $x=1$ (all-F), and $x=1/2$ (two F and two O). \Cref{fig:five_layer_structures} shows the six conventional cells, with the three mixed O/F arrangements labeled OF-A, OF-B, and OF-C.

\begin{figure}[!htbp]
 \centering
 \includegraphics[width=0.79\linewidth]{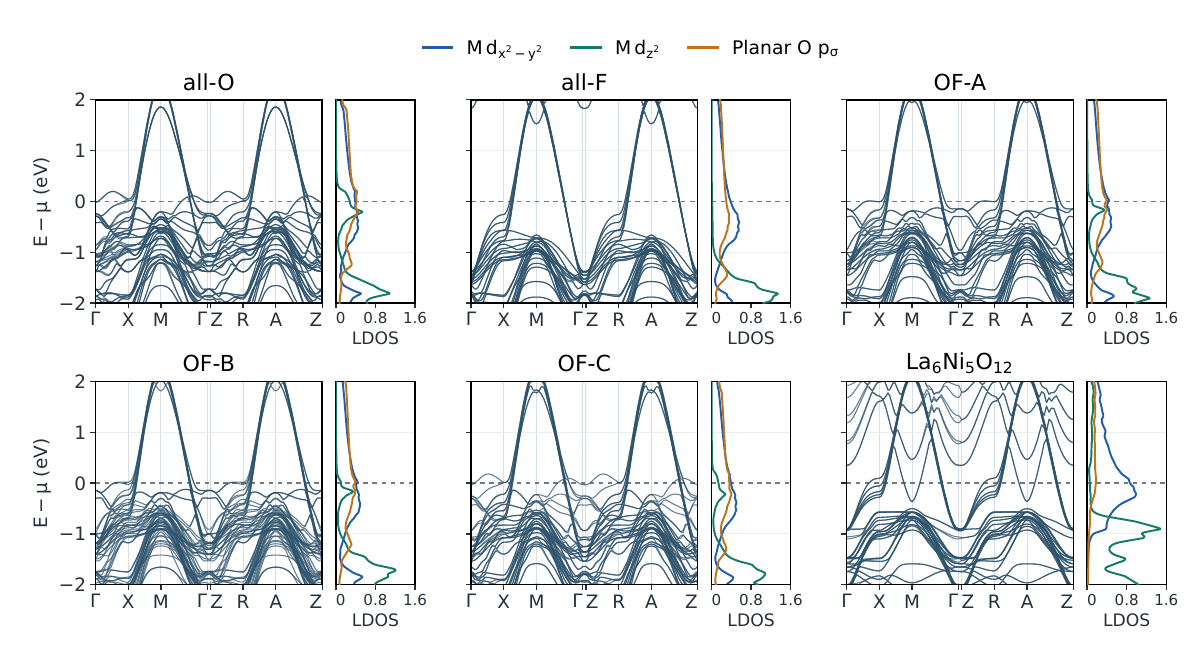}
 \caption{DFT bands (left) and orbital-resolved LDOS (right) of the five-layer cuprates and La$_6$Ni$_5$O$_{12}$. Each pair shares an energy axis covering $\pm2$~eV about the chemical potential. The symbol $M$ denotes Cu or Ni. The LDOS is summed over both spins and normalized per transition-metal site. We use a $96\times96\times32$ mesh and a Lorentzian half width of $0.04$~eV. The all-F panel uses the chemical potential for 234 electrons in its Wannier model.}
 \label{fig:five_layer_dp_bands}
\end{figure}

\begin{figure}[!htbp]
 \centering
 \includegraphics[width=0.79\linewidth]{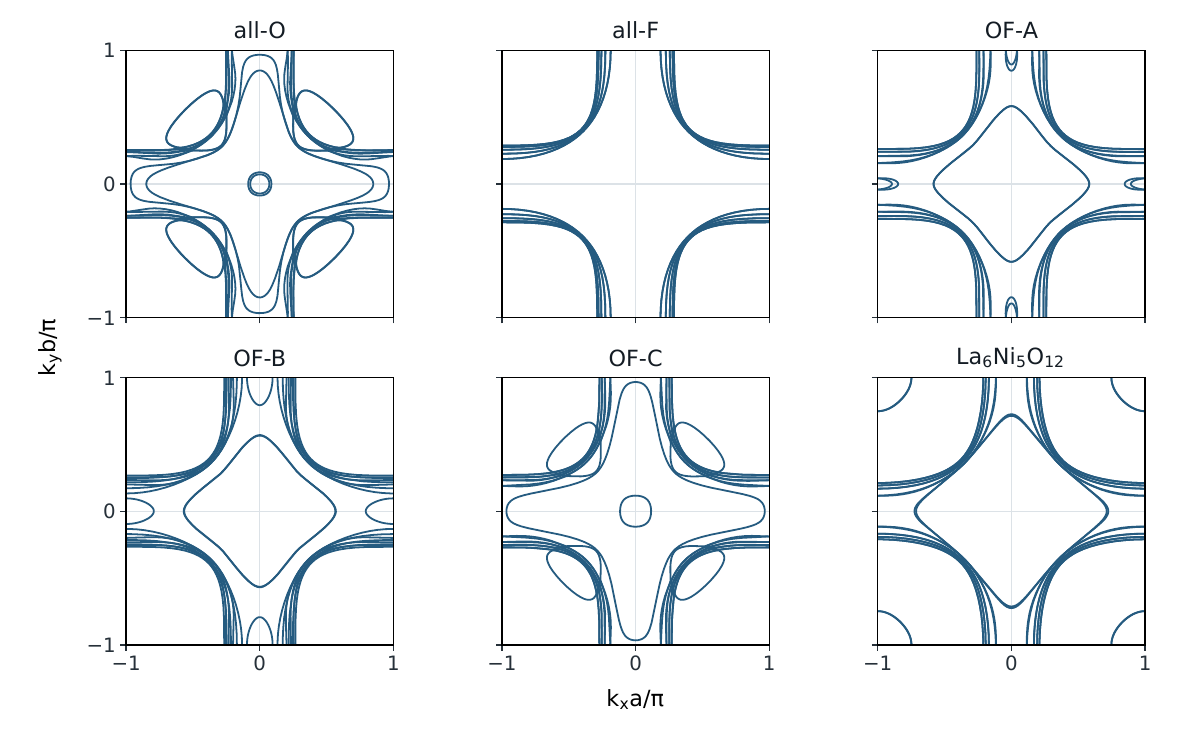}
 \caption{Fermi contours at $k_z=0$ for the five-layer cuprates and La$_6$Ni$_5$O$_{12}$. The nickelate panel uses the full 274-orbital Wannier model and includes the La-derived electron pockets at the in-plane zone corners. The all-F panel corresponds to 234 electrons in its Wannier model.}
 \label{fig:five_layer_dp_fermi}
\end{figure}

The DFT band structures and the corresponding orbital-resolved LDOS are shown in \cref{fig:five_layer_dp_bands}. The $k_z=0$ Fermi contours are shown in \cref{fig:five_layer_dp_fermi}.
In the five-layer cuprates, the alkaline-earth $d$ bands lie well above the Fermi level and therefore do not form electron pockets. 
In the all-F structure of the five-layer cuprate, which corresponds to the undoped limit of the cuprates, all $d_{x^2-y^2}$-dominated Fermi-surface sheets have similar shapes. However, in La$_6$Ni$_5$O$_{12}$, one of these sheets forms a closed, approximately square contour centered at $\Gamma$.
Replacing F with O chemically dopes the cuprates and brings additional O-derived bands closer to the Fermi level, leading to a more complex Fermi surface in the DFT calculations.

At the Fermi energy, the planar O $p_\sigma$ LDOS is $0.30$--$0.42$ states per eV per transition-metal site in the cuprate models and $0.18$ in La$_6$Ni$_5$O$_{12}$, whereas the corresponding $M$ $d_{x^2-y^2}$ LDOS is $0.38$--$0.43$ in the cuprates and $0.87$ in La$_6$Ni$_5$O$_{12}$. The resulting ratio of planar O $p_\sigma$ to $M$ $d_{x^2-y^2}$ LDOS at the Fermi energy is $0.78$--$1.06$ in the five-layer cuprates, compared with $0.20$ in La$_6$Ni$_5$O$_{12}$, indicating substantially stronger in-plane $p$--$d$ hybridization in the cuprates.

Finally, we compare the occupations of the Ni (or Cu) $d_{x^2-y^2}$ orbitals and the planar oxygen $p_\sigma$ orbitals, denoted by $n_{d_{x^2-y^2}}$ and $n_{p_\sigma}$, respectively. 
For each compound, we also extract the layer-resolved on-site energy difference between the O $p_\sigma$ and Cu (or Ni) $d_{x^2-y^2}$ orbitals, defined as
\begin{equation}
\Delta E_{p_\sigma,\alpha}
= E_{p_\sigma,\alpha}-E_{d_{x^2-y^2},\alpha},
\label{eq:five_layer_delta_pd}
\end{equation}
where $E_{p_\sigma,\alpha}$ and $E_{d_{x^2-y^2},\alpha}$ denote the on-site energies of the O $p_\sigma$ and Cu (or Ni) $d_{x^2-y^2}$ orbitals in layer $\alpha$, respectively. 
The occupations and values of $|\Delta E_{p_\sigma,\alpha}|$ are summarized in \cref{tab:five_layer_dp_comparison}. 
We find that the planar oxygen occupation $n_{p_\sigma}$ ranges from 1.735 to 1.741 in La$_6$Ni$_5$O$_{12}$, compared with 1.708--1.717 in the two-hole-doped all-F case which shares the same nominal $3d^{8.8}$ filling with La$_6$Ni$_5$O$_{12}$. 
The lower $n_{p_\sigma}$ indicates that the cuprates have more holes in the planar oxygen $p_\sigma$ orbitals at the DFT level. 
This is consistent with the smaller on-site energy separation $|\Delta E_{p_\sigma,\alpha}|$ in the cuprates (0.99--1.70~eV) compared with La$_6$Ni$_5$O$_{12}$ (3.59--3.77~eV).
Qualitatively, a smaller $|\Delta E_{p_\sigma,\alpha}|$ is expected to enhance the superexchange coupling $J$, which may contribute to a higher superconducting transition temperature.

\begin{table}[htbp]
 \centering
 \small
 \setlength{\tabcolsep}{9pt}
 \begin{tabular}{llrrr}
 \hline\hline
 System & Layer & $n_{d_{x^2-y^2}}$ & $n_{p_\sigma}$ & $|\Delta E_{p_\sigma,\alpha}|$ (eV)\\
 \hline
La$_6$Ni$_5$O$_{12}$ & OP & $1.101$ & $1.741$ & $3.585$\\
  & IP$_1$ & $1.107$ & $1.735$ & $3.719$\\
  & IP$_0$ & $1.119$ & $1.739$ & $3.773$\\
 \hline
 all-O & OP & $1.520$ & $1.664$ & $0.989$\\
  & IP$_1$ & $1.464$ & $1.714$ & $1.516$\\
  & IP$_0$ & $1.470$ & $1.721$ & $1.567$\\
 \hline
 all-F & OP & $1.525$ & $1.755$ & $1.700$\\
  & IP$_1$ & $1.520$ & $1.749$ & $1.664$\\
  & IP$_0$ & $1.517$ & $1.748$ & $1.665$\\
 \hline
 all-F (doping two holes) & OP & $1.420$ & $1.717$ & $1.700$\\
  & IP$_1$ & $1.413$ & $1.709$ & $1.664$\\
  & IP$_0$ & $1.408$ & $1.708$ & $1.665$\\
 \hline
 OF-A & OP$^{(1)}$ & $1.467$ & $1.714$ & $1.498$\\
  & IP$_1^{(1)}$ & $1.495$ & $1.729$ & $1.558$\\
  & IP$_0$ & $1.483$ & $1.727$ & $1.594$\\
  & IP$_1^{(2)}$ & $1.467$ & $1.716$ & $1.539$\\
  & OP$^{(2)}$ & $1.462$ & $1.667$ & $1.129$\\
 \hline
 OF-B & OP$^{(1)}$ & $1.468$ & $1.715$ & $1.503$\\
  & IP$_1^{(1)}$ & $1.496$ & $1.730$ & $1.571$\\
  & IP$_0^{(1)}$ & $1.493$ & $1.733$ & $1.611$\\
  & OP$^{(2)}$ & $1.461$ & $1.666$ & $1.126$\\
  & IP$_1^{(2)}$ & $1.465$ & $1.715$ & $1.527$\\
  & IP$_0^{(2)}$ & $1.473$ & $1.722$ & $1.577$\\
 \hline
 OF-C & OP$^{(1)}$ & $1.527$ & $1.670$ & $0.996$\\
  & IP$_1^{(1)}$ & $1.474$ & $1.720$ & $1.536$\\
  & IP$_0$ & $1.491$ & $1.733$ & $1.609$\\
  & IP$_1^{(2)}$ & $1.504$ & $1.739$ & $1.635$\\
  & OP$^{(2)}$ & $1.504$ & $1.746$ & $1.690$\\
 \hline
 \hline
 \end{tabular}
 \caption{Occupations of the Ni or Cu $d_{x^2-y^2}$ orbitals and the planar oxygen $p_\sigma$ orbitals, together with the 
 absolute value of the on-site energy difference ($|\Delta E_{p_\sigma,\alpha}|$). 
 Here, all-F ($x=1$) corresponds to the undoped parent cuprate with nominal $3d^9$ filling, while all-F (doping two holes) with nominal $3d^{8.8}$ filling shifts the chemical potential rigidly to introduce two holes per conventional cell, matching the nominal hole doping of the $x=1/2$ mixed O/F cuprates and La$_6$Ni$_5$O$_{12}$.
 }
 \label{tab:five_layer_dp_comparison}
\end{table}

\subsection{Simplified five-orbital model}
\label{sec:simp_model}

We also construct a simplified five-orbital model for La$_6$Ni$_5$O$_{12}$ by retaining one Ni $d_{x^2-y^2}$ Wannier orbital on each of the five NiO$_2$ layers. 
We further consider the two-dimensional limit, neglecting hopping between different five-layer blocks along the $z$ direction. Each in-plane unit cell therefore contains five orbitals. 
The Hamiltonian can be approximately written as 
\begin{align}
 H_0 &=
 \sum_{\alpha\beta,\RR,\RR',\sigma} c_{\RR,\alpha,\sigma}^{\dagger} t_{\RR-\RR',\alpha\beta} c_{\RR',\beta,\sigma} = 
 \sum_{\alpha\beta,\kk,\sigma}
 c_{\kk,\alpha,\sigma}^{\dagger}H_{0,\kk,\alpha\beta}c_{\kk,\beta,\sigma},\nonumber\\
 H_{0,\kk,\alpha\beta}
 &=\bigl[E_\alpha+2t_{1,\alpha}(\cos k_x+\cos k_y)
 +4t_{2,\alpha}\cos k_x\cos k_y
 +2t_{3,\alpha}(\cos 2k_x+\cos 2k_y)\bigr]\delta_{\alpha\beta}
 \nonumber\\
 &\quad+t_{z,\alpha\beta}+4t'_{z,\alpha\beta}\cos k_x\cos k_y.
 \label{eq:five_orbital_h0}
\end{align}
$E_\alpha$ is the on-site energy of layer $\alpha$, while $t_{1,\alpha}$, $t_{2,\alpha}$, and $t_{3,\alpha}$ describe the nearest-neighbor, next-nearest-neighbor, and next-next-nearest-neighbor hopping within layer $\alpha$, respectively.
$t_{z,\alpha\beta}$ describes interlayer hopping between sites with the same in-plane coordinates. $t'_{z,\alpha\beta}$ describes interlayer hopping with diagonal in-plane displacements $(\pm1,\pm1)$, mediated by virtual hopping through La orbitals. 
The parameter values are given in \cref{tab:five_orbital_parameters}.
All omitted hopping amplitudes are smaller than $10$ meV in absolute value. 

\begin{table}[htbp]
 \centering
 \begin{tabular}{c|rrrr}
 \hline\hline
$\alpha$ & $E_\alpha$[meV] & $t_{1,\alpha}$[meV] & $t_{2,\alpha}$[meV] & $t_{3,\alpha}$[meV]\\
 \hline
 $1,5$ & $445.134$ & $-366.919$ & $94.422$ & $-47.187$\\
 $2,4$ & $402.394$ & $-363.058$ & $93.958$ & $-44.075$\\
 $3$   & $388.209$ & $-365.545$ & $95.477$ & $-44.715$\\
 \hline\hline
 \end{tabular}
 \qquad
 \begin{tabular}{c|rr}
 \hline\hline
 $(\alpha,\beta)$ & $t_{z,\alpha\beta}$[meV] & $t'_{z,\alpha\beta}$[meV]\\
 \hline
 $(1,2),(4,5)$ & $-43.604$ & $11.582$\\
 $(2,3),(3,4)$ & $-47.297$ & $11.679$\\
 $(2,4)$       & $13.621$ & $0$\\
 \hline\hline
 \end{tabular}
 \caption{Parameters of the five-orbital model. }
 \label{tab:five_orbital_parameters}
\end{table}

The intralayer hopping amplitudes depend only weakly on the layer index. The layer averages, $t_i=\frac{1}{5}\sum_\alpha t_{i,\alpha}$, are
\begin{equation}
    t_1 \simeq -365\,\mathrm{meV},
    \quad t_2 \simeq 94\,\mathrm{meV}, \quad  t_3 \simeq -45\,\mathrm{meV}, 
 \quad \frac{t_2}{|t_1|}=0.259,\quad \frac{t_3}{|t_1|}=-0.124.
\end{equation}
For comparison, using the same five-orbital Wannier construction for the all-F five-layer cuprate Ba$_2$Ca$_4$Cu$_5$O$_{10}$F$_2$ yields layer-averaged hoppings $|t_1|\simeq 448$~meV ($430$--$461$~meV across layers), $t_2/|t_1|\simeq 0.203$ ($0.188$--$0.227$), and $t_3/|t_1|\simeq -0.202$ ($-0.208$ to $-0.194$). Thus, compared with this five-layer cuprate, the present nickelate model has an approximately $18\%$ smaller nearest-neighbor hopping magnitude, a somewhat larger relative next-nearest-neighbor hopping, and a smaller relative third-neighbor hopping magnitude.

Besides the in-plane hopping, the layer-dependent on-site energies and interlayer hybridization split the five bands and produce distinct Fermi-surface sheets.
The largest on-site energy difference is $E_1-E_3=56.925$ meV, while the dominant vertical interlayer hoppings have magnitudes of $43.604$--$47.297$ meV.
The diagonal interlayer hopping is smaller, about $11.6$ meV per bond, but contributes coherently through the momentum-dependent form factor.

\subsection{Band structure of the La$_6$Ni$_5$O$_{16}$ precursor}
\label{sec:precursor_6516}
\begin{figure}[!htbp]
 \centering
 \includegraphics[width=\linewidth]{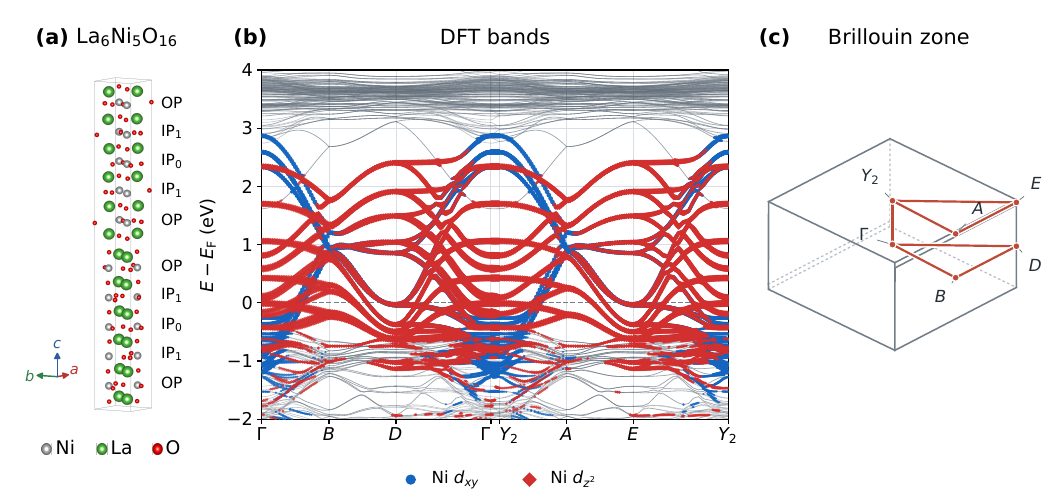}
 \caption{Crystal structure and DFT band structure of the La$_6$Ni$_5$O$_{16}$ precursor.
 (a) Two-block monoclinic supercell containing two five-layer units of corner-sharing NiO$_6$ octahedra, with inequivalent layers labeled as OP, IP$_1$, and IP$_0$.
 (b) Orbital-projected DFT band structure along two high-symmetry loops, $\Gamma$--$B$--$D$--$\Gamma$ and $Y_2$--$A$--$E$--$Y_2$. Blue circles and red diamonds denote the Ni $d_{xy}$ (corresponding to the local in-plane $d_{x^2-y^2}$-like $e_g$ orbital in the $45^\circ$-rotated supercell) and Ni $d_{z^2}$ weights, respectively.
 (c) First Brillouin zone showing the high-symmetry points and paths used in (b).}
 \label{fig:precursor_6516}
\end{figure}

Experimentally, the five-layer square-planar nickelate La$_6$Ni$_5$O$_{12}$
is obtained by topotactic reduction of the Ruddlesden--Popper precursor
La$_6$Ni$_5$O$_{16}$~\cite{Shi2026La6512}. This process removes apical
oxygen from the NiO$_6$ octahedra, yielding square-planar NiO$_2$ layers.
To compare the electronic structures before and after reduction, we also
perform DFT calculations for La$_6$Ni$_5$O$_{16}$ in a two-block monoclinic supercell with tilted NiO$_6$ octahedra.
The crystal structure, orbital-projected band dispersion, and corresponding Brillouin zone are shown in \cref{fig:precursor_6516}.
In contrast to the reduced compound La$_6$Ni$_5$O$_{12}$, the inner apical oxygen ions in La$_6$Ni$_5$O$_{16}$ mediate strong interlayer hopping between the Ni $d_{z^2}$ orbitals, splitting them into multilayer subbands that span the Fermi level. Consequently, both the Ni $d_{z^2}$ and in-plane $e_g$ states (labeled Ni $d_{xy}$ in the $45^\circ$-rotated global frame of the supercell) cross the Fermi energy and contribute substantially to the low-energy electronic structure. Additionally, the $\gamma$ band, which is closely correlated with superconductivity in Ruddlesden--Popper nickelates~\cite{Nie2026Superstructures}, lies below the Fermi level, consistent with the absence of superconductivity in La$_6$Ni$_5$O$_{16}$.

\section{Electronic correlations}
\label{sec:dmft_weights}

We use DMFT to study electronic correlations.
We take the full Wannier model derived from DFT as the noninteracting Hamiltonian $H_0(\mathbf{k})$.
We include local Hubbard--Kanamori type interactions within the Ni $3d$ and La $5d$ shells.
The interacting term is taken to be 
\begin{equation}
\label{eq:dmft_lattice_interaction}
\begin{aligned}
H_{\mathrm{int}}
={}&\frac12\sum_{\mathbf{R},A}\sum_{\alpha,\beta=1}^{5}
\sum_{\sigma,\sigma'\in\{\uparrow,\downarrow\}}
\left(U_{\alpha\beta}^{(A)}
-\delta_{\sigma\sigma'}J_{\alpha\beta}^{(A)}\right)
n_{\mathbf{R},A\alpha\sigma}
n_{\mathbf{R},A\beta\sigma'}
\\
&-\sum_{\mathbf{R},A}\sum_{\substack{\alpha,\beta=1\\\alpha\ne\beta}}^{5}
J_{\alpha\beta}^{(A)}
c^\dagger_{\mathbf{R},A\alpha\uparrow}
c_{\mathbf{R},A\alpha\downarrow}
c^\dagger_{\mathbf{R},A\beta\downarrow}
c_{\mathbf{R},A\beta\uparrow}
\\
&+\sum_{\mathbf{R},A}\sum_{\substack{\alpha,\beta=1\\\alpha\ne\beta}}^{5}
P_{\alpha\beta}^{(A)}
c^\dagger_{\mathbf{R},A\alpha\uparrow}
c^\dagger_{\mathbf{R},A\alpha\downarrow}
c_{\mathbf{R},A\beta\downarrow}
c_{\mathbf{R},A\beta\uparrow}.
\end{aligned}
\end{equation}
Here, $A$ labels the 10 Ni atoms and 12 La atoms within each conventional unit cell.
The operator $c_{\mathbf{R},A\alpha\sigma}^{\dagger}$ creates an electron in orbital $\alpha=1,\ldots,5$ with spin $\sigma$ on atom $A$ in unit cell $\mathbf{R}$.
The corresponding number operator is $n_{\mathbf{R},A\alpha\sigma}=c_{\mathbf{R},A\alpha\sigma}^{\dagger}c_{\mathbf{R},A\alpha\sigma}$.
The matrices $U_{\alpha\beta}^{(A)}$, $J_{\alpha\beta}^{(A)}$, and $P_{\alpha\beta}^{(A)}$ give the density--density, Hund exchange, and pair-hopping interaction strengths, respectively.
We obtain these parameters from static constrained random phase approximation (cRPA) calculations and list them in \cref{tab:dmft_crpa_direct,tab:dmft_crpa_exchange}.

\begin{table}[!htbp]
  \centering
  \small
  \setlength{\tabcolsep}{7pt}
  \renewcommand{\arraystretch}{1.14}
  \begin{ruledtabular}
  \begin{tabular}{cc*{6}{r}}
    \multicolumn{2}{c}{Orbital basis} & \multicolumn{3}{c}{Ni $3d$} & \multicolumn{3}{c}{La $5d$} \\
    \cline{3-5}\cline{6-8}
    $\alpha$ & $\beta$ & \multicolumn{1}{c}{OP} & \multicolumn{1}{c}{IP$_1$} & \multicolumn{1}{c}{IP$_0$}
    & \multicolumn{1}{c}{Interblock} & \multicolumn{1}{c}{OP--IP$_1$} & \multicolumn{1}{c}{IP$_1$--IP$_0$} \\
    \hline
    $d_{x^2-y^2}$ & $d_{x^2-y^2}$ & 5.9447 & 6.0514 & 5.9402 & 3.3201 & 3.0533 & 3.0062 \\
    $d_{z^2}$ & $d_{z^2}$ & 5.6138 & 5.7783 & 5.6080 & 2.5509 & 2.7364 & 2.8754 \\
    $d_{xy}$ & $d_{xy}$ & 5.8399 & 5.8982 & 5.7833 & 2.7137 & 2.7868 & 2.7892 \\
    $d_{xz}/d_{yz}$ & $d_{xz}/d_{yz}$ & 5.6827 & 5.7368 & 5.5861 & 2.8077 & 3.1314 & 3.1151 \\
    \hline
    $d_{x^2-y^2}$ & $d_{z^2}$ & 3.6232 & 3.7343 & 3.5971 & 2.3203 & 2.1906 & 2.2417 \\
    $d_{x^2-y^2}$ & $d_{xy}$ & 4.8148 & 4.8976 & 4.7852 & 2.5369 & 2.4656 & 2.4407 \\
    $d_{x^2-y^2}$ & $d_{xz}/d_{yz}$ & 3.9381 & 4.0153 & 3.8878 & 2.4176 & 2.3870 & 2.3484 \\
    $d_{z^2}$ & $d_{xy}$ & 3.6162 & 3.7118 & 3.5749 & 2.1666 & 2.1159 & 2.1762 \\
    $d_{z^2}$ & $d_{xz}/d_{yz}$ & 4.3500 & 4.4494 & 4.2908 & 2.2697 & 2.4319 & 2.4898 \\
    $d_{xy}$ & $d_{xz}/d_{yz}$ & 3.9298 & 3.9907 & 3.8629 & 2.2390 & 2.3433 & 2.3312 \\
    $d_{xz}$ & $d_{yz}$ & 3.8710 & 3.9331 & 3.7896 & 2.3312 & 2.5509 & 2.5300 \\
  \end{tabular}
   \caption{Direct density--density interactions $U_{\alpha\beta}^{(A)}$ (in eV) obtained from cRPA.}
   \label{tab:dmft_crpa_direct}
  \end{ruledtabular}
\end{table}

\begin{table}[!htbp]
  \centering
  \small
  \setlength{\tabcolsep}{7pt}
  \renewcommand{\arraystretch}{1.14}
  \begin{ruledtabular}
  \begin{tabular}{cc*{6}{r}}
    \multicolumn{2}{c}{Orbital basis} & \multicolumn{3}{c}{Ni $3d$} & \multicolumn{3}{c}{La $5d$} \\
    \cline{3-5}\cline{6-8}
    $\alpha$ & $\beta$ & \multicolumn{1}{c}{OP} & \multicolumn{1}{c}{IP$_1$} & \multicolumn{1}{c}{IP$_0$}
    & \multicolumn{1}{c}{Interblock} & \multicolumn{1}{c}{OP--IP$_1$} & \multicolumn{1}{c}{IP$_1$--IP$_0$} \\
    \hline
    $d_{x^2-y^2}$ & $d_{z^2}$ & 1.0750 & 1.0860 & 1.0801 & 0.3771 & 0.3632 & 0.3988 \\
    $d_{x^2-y^2}$ & $d_{xy}$ & 0.5356 & 0.5352 & 0.5348 & 0.2126 & 0.2247 & 0.2283 \\
    $d_{x^2-y^2}$ & $d_{xz}/d_{yz}$ & 0.9473 & 0.9477 & 0.9460 & 0.2960 & 0.2873 & 0.2862 \\
    $d_{z^2}$ & $d_{xy}$ & 1.0233 & 1.0399 & 1.0350 & 0.4189 & 0.3384 & 0.3682 \\
    $d_{z^2}$ & $d_{xz}/d_{yz}$ & 0.6524 & 0.6560 & 0.6555 & 0.2153 & 0.2408 & 0.2531 \\
    $d_{xy}$ & $d_{xz}/d_{yz}$ & 0.9239 & 0.9205 & 0.9185 & 0.3367 & 0.3468 & 0.3560 \\
    $d_{xz}$ & $d_{yz}$ & 0.8934 & 0.8929 & 0.8897 & 0.3666 & 0.4034 & 0.4084 \\
  \end{tabular}
   \caption{Hund exchange $J_{\alpha\beta}^{(A)}$ and pair hopping $P_{\alpha\beta}^{(A)}= J_{\alpha\beta}^{(A)}$ (in eV) obtained from cRPA.}
   \label{tab:dmft_crpa_exchange}
  \end{ruledtabular}
\end{table}

At each DMFT iteration, we solve a separate effective impurity model for each symmetry-inequivalent Ni and La atom, treating all five $d$ orbitals on each atom as correlated. This gives the local impurity self-energy $\Sigma_{\mathrm{imp}}^{(A)}(i\omega_n)$.
Since DFT already accounts for part of the electronic interactions, we subtract a double-counting potential using the expression in Refs.~\cite{Anisimov1993NiO,RyeeHan2018}. The same form of the double-counting potential is implemented in TRIQS/DFTTools~\cite{Aichhorn2016DFTTools}. For atom $A$, this potential is
\begin{equation}
\label{eq:dmft_cfll_potential}
V_{\mathrm{DC}}^{(A)}
=\left[
U_{\mathrm F}^{(A)}\left(N_A^{(0)}-\frac12\right)
-J_{\mathrm F}^{(A)}\left(\frac{N_A^{(0)}}{2}-\frac12\right)
\right]\mathbb{I}_5,
\end{equation}
where the average direct interaction $U_{\mathrm F}^{(A)}$, effective Hund exchange $J_{\mathrm F}^{(A)}$, and occupation $N_A^{(0)}$ from DFT calculations are defined as 
\begin{align}
\label{eq:dmft_cfll_shell_averages}
&U_{\mathrm F}^{(A)}
=\frac{1}{25}\sum_{\alpha,\beta=1}^{5}U_{\alpha\beta}^{(A)},
\quad 
J_{\mathrm F}^{(A)}
=U_{\mathrm F}^{(A)}
-\frac{1}{20}\sum_{\substack{\alpha,\beta=1\\\alpha\ne\beta}}^{5}
\left(U_{\alpha\beta}^{(A)}-J_{\alpha\beta}^{(A)}\right),\quad N_A^{(0)}
=\sum_{\alpha=1}^{5}\sum_{\sigma\in\{\uparrow,\downarrow\}}
\left\langle n_{\mathbf{R},A\alpha\sigma}\right\rangle_{H_0}.
\end{align}
The local self-energy after double-counting subtraction is
\begin{equation}
\Sigma_{\mathrm{corr}}^{(A)}(i\omega_n)
=\Sigma_{\mathrm{imp}}^{(A)}(i\omega_n)-V_{\mathrm{DC}}^{(A)}.
\end{equation}
The full self-energy is block diagonal, with one local block for each correlated Ni or La atom and zero entries for the remaining orbitals. We use the resulting self-energy to update the lattice Green's function and the impurity baths until self-consistency is reached. 

In practice, we solve the impurity models using the hybridization expansion of continuous-time quantum Monte Carlo~\cite{Werner2006CTHYB,Gull2011CTQMC}, as implemented in TRIQS/CT-HYB~\cite{Seth2016CTHYB}.
We perform the lattice momentum integration on a $24\times24\times3$ mesh and keep the total filling fixed by adjusting the chemical potential.
We obtain the real-frequency self-energy using maximum entropy analytic continuation~\cite{Wang2009SelfEnergy}.

\subsection{Self-energy, quasiparticle weights and occupations}
\begin{figure}[!htbp]
  \centering
  \includegraphics[width=0.78\linewidth]{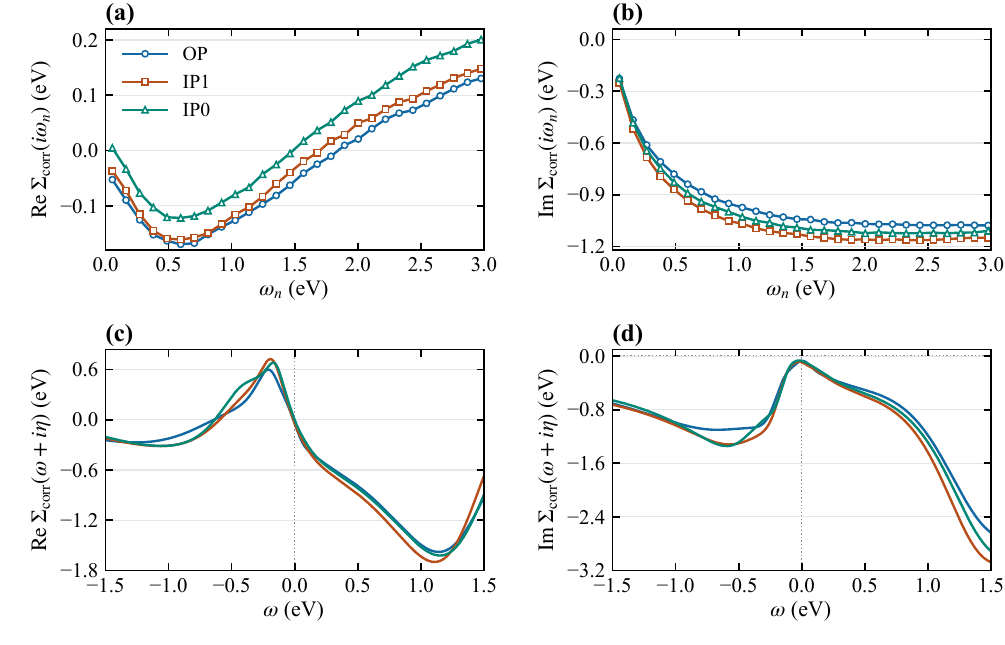}
    \caption{Ni $d_{x^2-y^2}$ self-energies of the three inequivalent layers at $T=200$~K. OP, IP$_1$, and IP$_0$ denote the outer, inner, and central layers. (a), (b) Real and imaginary parts of the Matsubara-frequency self-energy $\Sigma_{\mathrm{corr}}(i\omega_n)$. (c), (d) Real and imaginary parts of the real-frequency self-energy $\Sigma_{\mathrm{corr}}(\omega+i\eta)$ with $\eta = 10\,\mathrm{meV}$.
    }
  \label{fig:la_dmft_selfenergy}
\end{figure}

We present the self-energy in both Matsubara frequency and real frequency of Ni $d_{x^2-y^2}$ orbitals at 200 K in \cref{fig:la_dmft_selfenergy}. 
We further extract the quasiparticle weight via 
\begin{equation}
\label{eq:dmft_Z_iw0}
Z_{\alpha}=\left[1-\frac{\operatorname{Im}\bigl[\Sigma_{\mathrm{corr}}^{(A_\alpha)}(i\omega_0)\bigr]_{\beta\beta}}{\omega_0}\right]^{-1},
\qquad \omega_0=\pi k_{\mathrm B}T.
\end{equation}
Here $\beta$ denotes the Ni $d_{x^2-y^2}$ orbital on site $A_\alpha$, giving $Z_\alpha=0.192$, $0.178$, and $0.194$ for OP, IP$_1$, and IP$_0$, respectively.
The Ni $d_{x^2-y^2}$ states exhibit substantial low-energy renormalization in all three layers, with small but nonnegligible differences among them.

Besides Ni $d_{x^2-y^2}$, we show the site-averaged Matsubara self-energies $-\operatorname{Im}\overline{\Sigma}_{\mathrm{corr}}(i\omega_n)$ of all Ni $3d$ and La $5d$ orbitals at $r_U=1$ and $T=200$~K in \cref{fig:la_dmft_all_d_selfenergy}.
The other Ni $3d$ orbitals are much less correlated ($Z=0.380$--$0.751$ for $d_{z^2}$ and $0.753$--$0.849$ for $t_{2g}$), while all La $5d$ orbitals remain nearly uncorrelated ($Z\simeq 0.99$).
\par\smallskip
\noindent\begin{minipage}{\linewidth}
\makeatletter
\def\@captype{figure}
\makeatother
  \centering
  \includegraphics[width=0.54\linewidth]{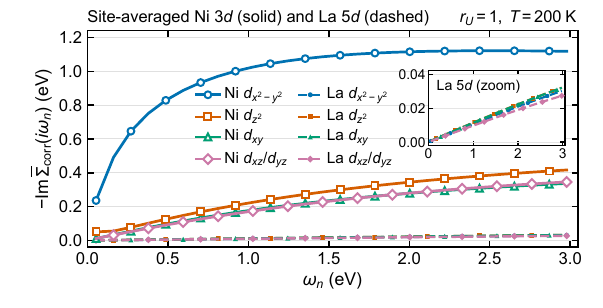}
  \caption{Site-averaged $-\operatorname{Im}\overline{\Sigma}_{\mathrm{corr}}(i\omega_n)$ for all Ni $3d$ (solid) and La $5d$ (dashed) orbitals at $r_U=1$ and $T=200$~K. The inset shows a magnified view of the La $5d$ curves.}
  \label{fig:la_dmft_all_d_selfenergy}
\end{minipage}

In \cref{tab:la_dmft_occupations}, we present the orbital occupations and compare the DMFT results with the corresponding DFT values. We define $\Delta n = n_{\mathrm{DMFT}} - n_{\mathrm{DFT}}$ as the change in occupation for each orbital. Relative to DFT, DMFT slightly reduces the Ni $d_{x^2-y^2}$, La $5d$, and interstitial $s$ occupations while increasing the O $2p$ and remaining Ni $3d$ occupations; within each NiO$_2$ layer, the reduction in Ni $d_{x^2-y^2}$ is almost compensated by the increase in the two planar O $p_\sigma$ orbitals, leaving the combined occupation $n_{d_{x^2-y^2}}+2n_{p_\sigma}$ nearly unchanged ($+0.024$, $+0.021$, and $-0.010$ for OP, IP$_1$, and IP$_0$). The orbital occupations depend on the choice of Wannier orbitals, so the numerical values may vary with different Wannier constructions.
We expect the qualitative trends to persist across reasonable choices of the Wannier basis.

\par\smallskip
\noindent\begin{minipage}{\linewidth}
\makeatletter
\def\@captype{table}
\makeatother
  \caption{Orbital occupations summed over both spins.
   The full conventional cell is shown along $a$. OP, IP$_1$, and IP$_0$ denote the outer, inner, and central $\mathrm{NiO_2}$ layers. IB marks La and O sites between adjacent blocks. Open diamonds mark the Wannier $s$ centers, $s_1$ and $s_2$, at $0.0419c$ and $0.1248c$ from the central layer. For in-plane O, $p_\sigma$ and $p_\pi$ lie parallel and perpendicular to the Ni--O bond within the plane, respectively.}
  \label{tab:la_dmft_occupations}
  \centering
  \normalsize
  \renewcommand{\arraystretch}{0.92}
  \setlength{\tabcolsep}{2pt}
\begin{minipage}[c]{0.246\linewidth}
\centering
\includegraphics[width=\linewidth,height=0.50\textheight,keepaspectratio]{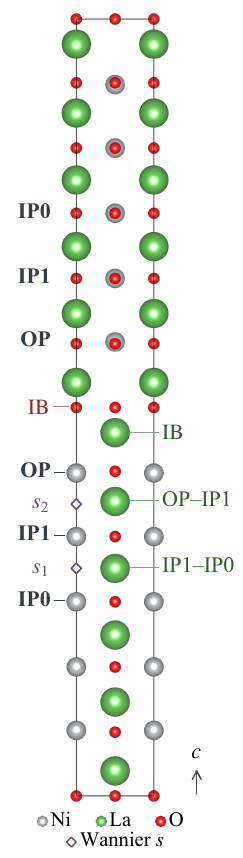}
\end{minipage}%
\hfill
\begin{minipage}[c]{0.360\linewidth}
\vspace{0pt}
\begin{tabular*}{\linewidth}{@{\extracolsep{\fill}}ccccc@{}}
\hline
  Site & Orbital & DFT & DMFT & $\Delta n$ \\
\hline
  \multicolumn{5}{@{}c@{}}{\textbf{Ni $3d$}} \\
  OP & $d_{x^2-y^2}$ & 1.101 & 1.039 & -0.061 \\
   & $d_{z^2}$ & 1.662 & 1.712 & +0.050 \\
   & $d_{xy}$ & 1.967 & 1.977 & +0.010 \\
   & $d_{xz}$ & 1.934 & 1.951 & +0.017 \\
   & $d_{yz}$ & 1.934 & 1.951 & +0.017 \\
\noalign{\vskip 2pt}
  IP$_1$ & $d_{x^2-y^2}$ & 1.107 & 1.040 & -0.067 \\
   & $d_{z^2}$ & 1.556 & 1.575 & +0.019 \\
   & $d_{xy}$ & 1.968 & 1.978 & +0.011 \\
   & $d_{xz}$ & 1.936 & 1.955 & +0.019 \\
   & $d_{yz}$ & 1.936 & 1.955 & +0.019 \\
\noalign{\vskip 2pt}
  IP$_0$ & $d_{x^2-y^2}$ & 1.119 & 1.025 & -0.094 \\
   & $d_{z^2}$ & 1.551 & 1.597 & +0.046 \\
   & $d_{xy}$ & 1.967 & 1.977 & +0.010 \\
   & $d_{xz}$ & 1.934 & 1.954 & +0.019 \\
   & $d_{yz}$ & 1.934 & 1.954 & +0.020 \\
\noalign{\vskip 5pt}
  \multicolumn{5}{@{}c@{}}{\textbf{La $5d$}} \\
  Interblock & $d_{xy}$ & 0.180 & 0.152 & -0.028 \\
   & $d_{x^2-y^2}$ & 0.186 & 0.170 & -0.016 \\
   & $d_{z^2}$ & 0.153 & 0.135 & -0.019 \\
   & $d_{xz}$ & 0.211 & 0.193 & -0.018 \\
   & $d_{yz}$ & 0.211 & 0.194 & -0.017 \\
\noalign{\vskip 5pt}
  \multicolumn{5}{@{}c@{}}{\textbf{Interstitial $s$}} \\
  $s_1$ & $s$ & 0.596 & 0.558 & -0.038 \\
  $s_2$ & $s$ & 0.623 & 0.580 & -0.043 \\
\hline
\end{tabular*}
\end{minipage}%
\hfill
\begin{minipage}[c]{0.360\linewidth}
\vspace{0pt}
\begin{tabular*}{\linewidth}{@{\extracolsep{\fill}}ccccc@{}}
\hline
  Site & Orbital & DFT & DMFT & $\Delta n$ \\
\hline
  \multicolumn{5}{@{}c@{}}{\textbf{La $5d$ (continued)}} \\
  OP--IP$_1$ & $d_{xy}$ & 0.219 & 0.175 & -0.044 \\
   & $d_{x^2-y^2}$ & 0.169 & 0.154 & -0.015 \\
   & $d_{z^2}$ & 0.137 & 0.119 & -0.018 \\
   & $d_{xz}$ & 0.185 & 0.169 & -0.015 \\
   & $d_{yz}$ & 0.185 & 0.169 & -0.015 \\
\noalign{\vskip 4.76pt}
  IP$_1$--IP$_0$ & $d_{xy}$ & 0.210 & 0.167 & -0.043 \\
   & $d_{x^2-y^2}$ & 0.166 & 0.151 & -0.014 \\
   & $d_{z^2}$ & 0.137 & 0.117 & -0.020 \\
   & $d_{xz}$ & 0.183 & 0.168 & -0.015 \\
   & $d_{yz}$ & 0.183 & 0.168 & -0.015 \\
\noalign{\vskip 8.56pt}
  \multicolumn{5}{@{}c@{}}{\textbf{O $2p$}} \\
  OP & $p_\sigma$ & 1.741 & 1.784 & +0.043 \\
   & $p_\pi$ & 1.830 & 1.843 & +0.012 \\
   & $p_z$ & 1.829 & 1.841 & +0.012 \\
\noalign{\vskip 4.76pt}
  IP$_1$ & $p_\sigma$ & 1.735 & 1.779 & +0.044 \\
   & $p_\pi$ & 1.823 & 1.836 & +0.013 \\
   & $p_z$ & 1.817 & 1.828 & +0.011 \\
\noalign{\vskip 4.76pt}
  IP$_0$ & $p_\sigma$ & 1.739 & 1.781 & +0.042 \\
   & $p_\pi$ & 1.822 & 1.835 & +0.013 \\
   & $p_z$ & 1.817 & 1.828 & +0.011 \\
\noalign{\vskip 4.76pt}
  Interblock & $p_x$ & 1.739 & 1.754 & +0.015 \\
   & $p_y$ & 1.739 & 1.754 & +0.015 \\
   & $p_z$ & 1.749 & 1.765 & +0.016 \\
\hline
\end{tabular*}
\end{minipage}
\end{minipage}
\par\addvspace{\intextsep}

\subsection{DMFT spectral functions}
\label{sec:dmft_spectra}
Using the real-frequency self-energy, we calculate the orbital-resolved spectral functions and show them over different energy windows in \cref{fig:la_dmft_spectra_zoom,fig:la_dmft_spectra_wide}.
For each orbital group $\ell$, we sum the diagonal spectral weights of the Green's function, $A_\ell(\mathbf{k},\omega)=-\pi^{-1}\operatorname{Im}\sum_{\alpha\in\ell}G_{\alpha\alpha}(\mathbf{k},\omega+i\eta)$. 
The Ni and La projections sum the specified orbitals over all Ni or La atoms in the conventional cell. The O $p$ projection includes the $p_x$, $p_y$, and $p_z$ orbitals of all oxygen atoms. We plot the spectral weight per spin along high-symmetry lines.

Compared with the DFT dispersion, the Ni $d_{x^2-y^2}$ bands exhibit substantial renormalization and spectral broadening. 
However, correlation effects are weak in the dispersive bands that form the small pocket near $M$. 

\begin{figure}[!htbp]
  \centering
  \includegraphics[width=0.95\linewidth]{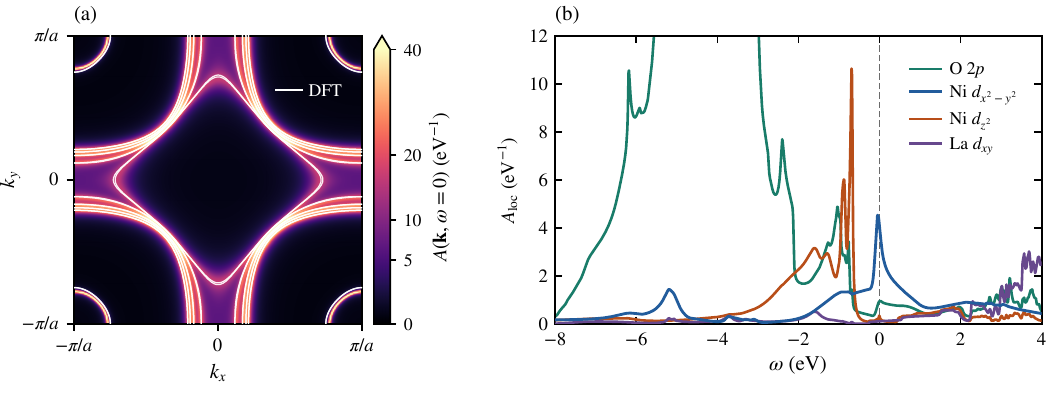}
  \caption{DMFT Fermi-level spectral weight and local spectral functions at $T = 200~\mathrm{K}$. (a) Momentum-resolved DMFT total spectral weight per spin at the Fermi level, $A(\mathbf{k},\omega=0)$, on the $k_z=0$ plane with broadening $\eta = 2~\mathrm{meV}$ (color map, matching Fig.~1(c) of the main text), overlaid with the DFT Fermi-surface contours (white lines). (b) Orbital-resolved local spectral functions $A_{\mathrm{loc}}(\omega)$ from DMFT with broadening $\eta = 10~\mathrm{meV}$, plotted per spin and per conventional cell; the vertical dashed line marks the Fermi level ($\omega = 0$), and the vertical axis is capped at $12~\mathrm{states\,eV^{-1}\,cell^{-1}\,spin^{-1}}$ to highlight the low-energy Ni $3d$ and La $5d$ features.}
  \label{fig:la_dmft_ldos_wide}
\end{figure}

\begin{figure}[!htbp]
  \centering
    \vspace{0pt}
    \includegraphics[width=0.72\linewidth]{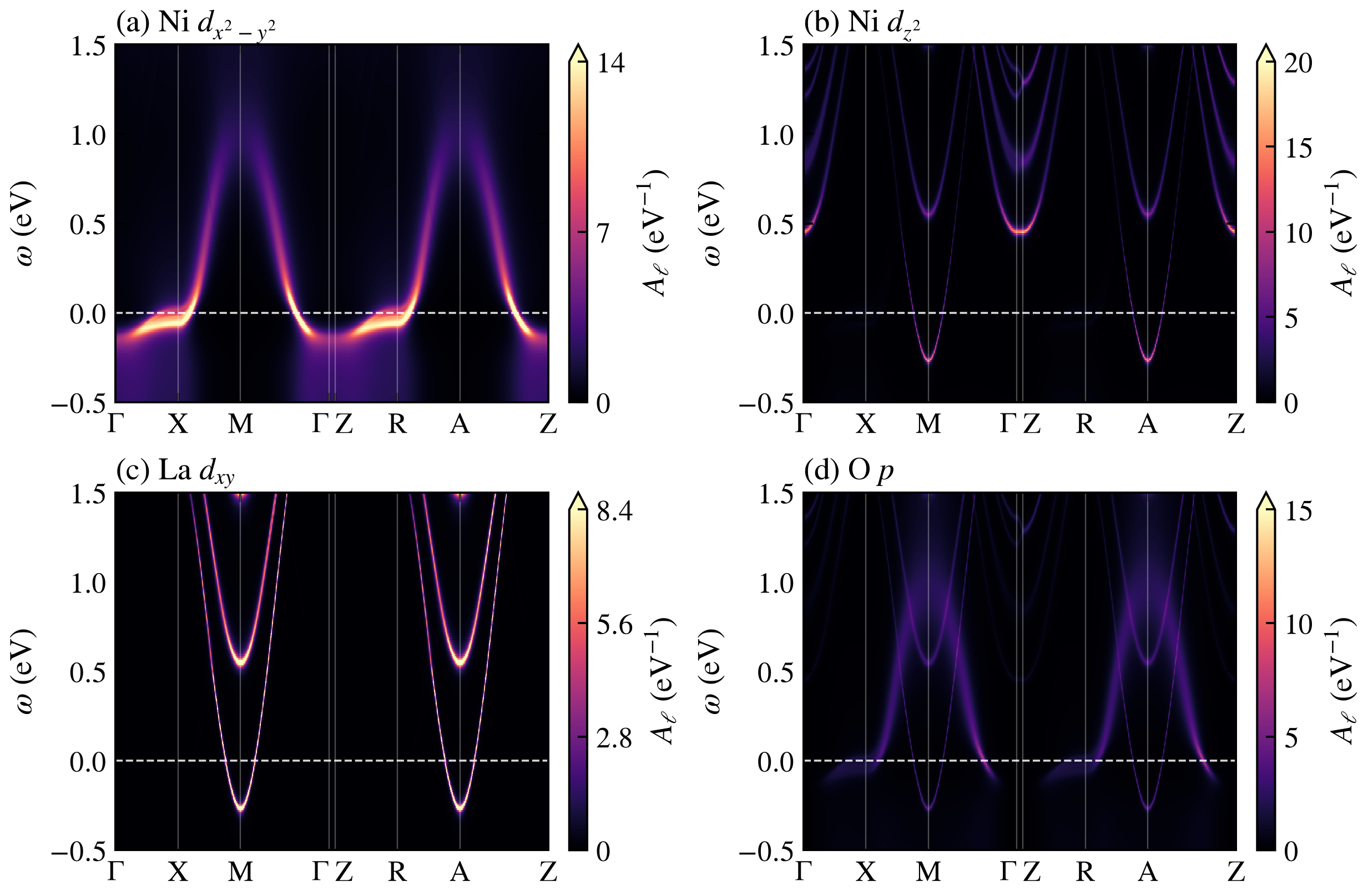}
    \caption{Orbital-resolved spectral functions within $[-0.5,1.5]$ eV of Ni $d_{x^2-y^2}$ (a), Ni $d_{z^2}$ (b), La $d_{xy}$ (c), and O $p$ (d).}
    \label{fig:la_dmft_spectra_zoom}
\end{figure}

\begin{figure}[!htbp]
    \centering
    \vspace{0pt}
    \includegraphics[width=0.72\linewidth]{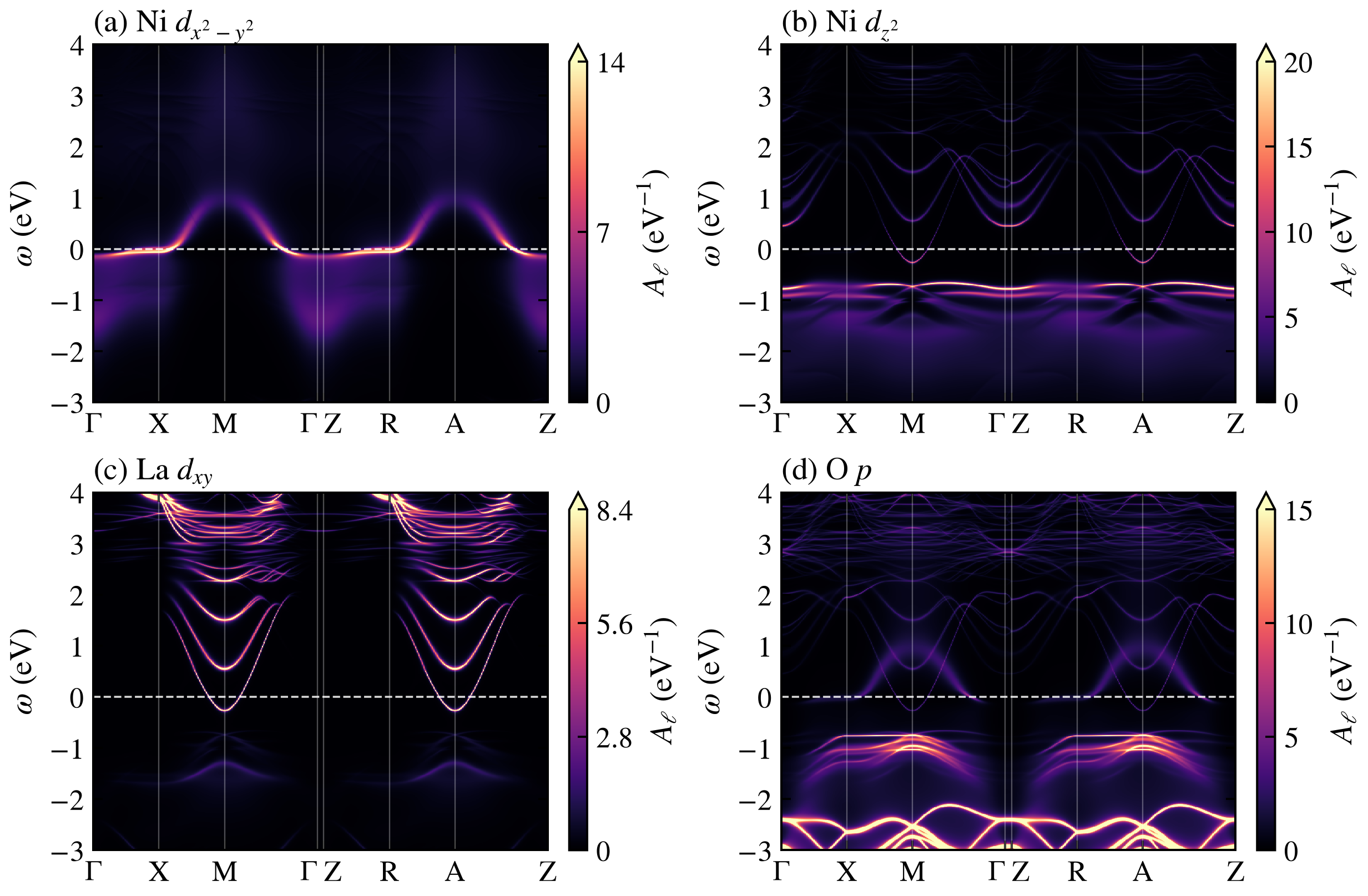}
    \caption{Orbital-resolved spectral functions within $[-3,4]$ eV of Ni $d_{x^2-y^2}$ (a), Ni $d_{z^2}$ (b), La $d_{xy}$ (c), and O $p$ (d).}
    \label{fig:la_dmft_spectra_wide}
\end{figure}

We also show the orbital-resolved local spectral functions $A_{\mathrm{loc}}(\omega)$ in \cref{fig:la_dmft_ldos_wide}(b), where we observe a narrow Ni $d_{x^2-y^2}$ peak near the Fermi energy and a prominent Ni $d_{z^2}$ peak near $-0.7$ eV.

However, for the Ni $d_{x^2-y^2}$ bands, we find no clear evidence of Hubbard-band formation in either $A_{\mathrm{loc}}(\omega)$ or $A_\ell(\mathbf{k},\omega)$. 
We also observe appreciable O $p$ spectral weight in the predominantly Ni $d_{x^2-y^2}$ bands, indicating substantial hybridization between the Ni $d_{x^2-y^2}$ and O $p$ orbitals.
From \cref{fig:la_dmft_ldos_wide}(b), we find that the O $p$ contribution to $A_{\mathrm{loc}}(0)$ is approximately $23\%$ of the Ni $d_{x^2-y^2}$ contribution.

Finally, we show the momentum-resolved spectral weight at the Fermi energy and compare it with the DFT Fermi surfaces at $k_z=0$ in \cref{fig:la_dmft_ldos_wide}(a).
The DMFT spectra show correlation-induced broadening, while the Fermi-surface topology remains qualitatively similar to that obtained from DFT.

\FloatBarrier

\subsection{Dependence on interaction strength}
\label{sec:dmft_interaction_scan}
\begin{figure}[!htbp]
  \centering
  \includegraphics[width=0.90\linewidth]{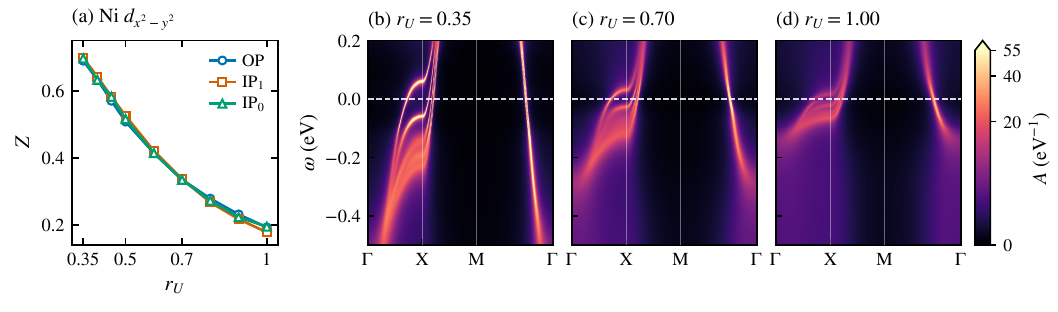}
  \caption{Interaction-strength dependence of the Ni $d_{x^2-y^2}$ quasiparticle weights and projected spectra at $T = 200~\mathrm{K}$. (a) Quasiparticle weights $Z_\alpha$ versus $r_U$ for the three inequivalent layers (OP, IP$_1$, and IP$_0$); vertical bars indicate the range over the last five DMFT iterations. (b)--(d) Ni $d_{x^2-y^2}$ projected spectral functions along $\Gamma$--X--M--$\Gamma$ for $r_U = 0.35$, $0.70$, and $1.00$, shown with a common energy window and color scale (per spin and per conventional cell, with broadening $\eta = 2~\mathrm{meV}$). Dashed lines mark the Fermi level ($\omega = 0$).}
  \label{fig:dmft_u_scan_ni}
\end{figure}

\begin{figure}[!htbp]
  \centering
  \includegraphics[width=0.84\linewidth]{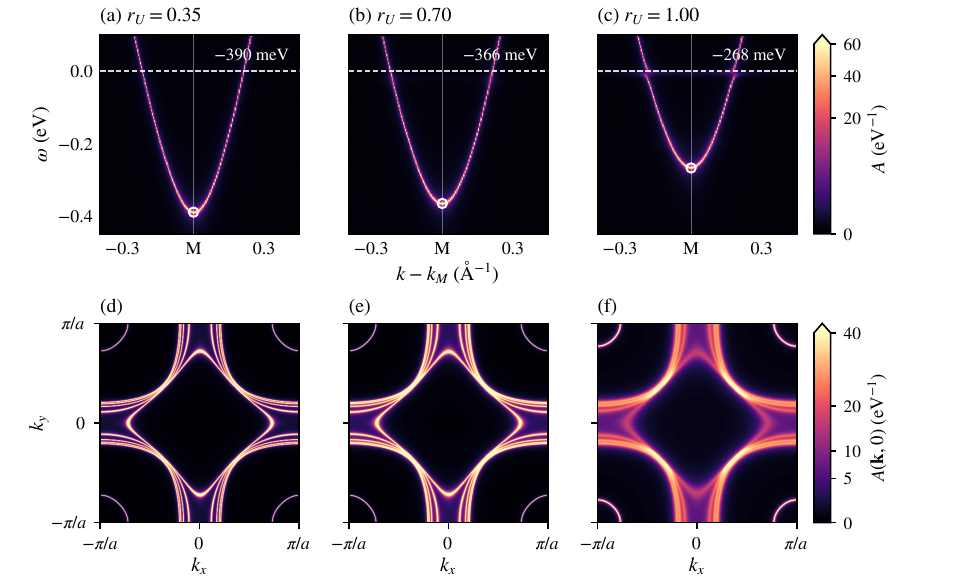}
  \caption{Effect of the local interaction strength on the La-derived pocket and the $k_z=0$ Fermi surface. (a)--(c) La $5d$ projected spectra along X--M--$\Gamma$ for $r_U=0.35$, $0.70$, and $1.00$. The horizontal axis gives the signed distance along the path from $M$, and open circles mark the spectral peaks at the pocket bottom. (d)--(f) Momentum-resolved DMFT total spectral weight at the Fermi level, $A(\mathbf{k},0)$, on the $k_z=0$ plane for the same values of $r_U$. The spectral weight is given per spin and per conventional cell, with a real-frequency broadening of $\eta=2$ meV.
  }
  \label{fig:dmft_u_scan_pocket}
\end{figure}

\begin{figure}[!htbp]
  \centering
  \includegraphics[width=0.86\linewidth]{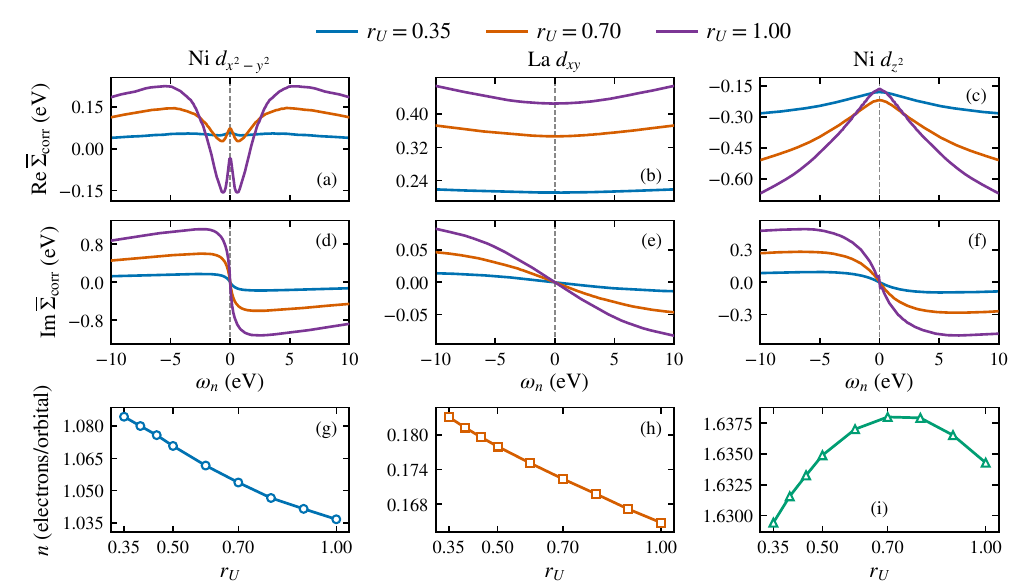}
    \caption{(a)--(f) Matsubara self-energies $\overline{\Sigma}_{\mathrm{corr}}(i\omega_n)$ at $r_U = 0.35$, $0.70$, and $1.00$ for the Ni $d_{x^2-y^2}$, La $d_{xy}$, and Ni $d_{z^2}$ orbitals (columns left to right). For each orbital $\alpha$, the bar denotes the average over all atoms of the corresponding species in the conventional cell, $\overline{\Sigma}_{\mathrm{corr}}(i\omega_n) = N_X^{-1}\sum_{A\in X}[\Sigma_{\mathrm{corr}}^{(A)}(i\omega_n)]_{\alpha\alpha}$ ($X=\mathrm{Ni}$ with $N_{\mathrm{Ni}}=10$, $X=\mathrm{La}$ with $N_{\mathrm{La}}=12$). (g)--(i) Spin-summed orbital occupations $n$ versus $r_U$ for the same orbitals, averaged in the same way.
    }
  \label{fig:dmft_u_scan_selfenergy}
\end{figure}

We introduce an overall scaling factor $r_U$ and multiply all interaction terms considered in the DMFT calculations by this factor, including the density--density, Hund exchange, and pair-hopping terms. 
We perform DMFT calculations over $r_U \in [0.35, 1.0]$ to investigate how electronic correlations evolve with interaction strength.
As expected, the Ni $d_{x^2-y^2}$ quasiparticle weight $Z_\alpha$ increases as the interaction strength decreases on all three inequivalent layers, as shown in \cref{fig:dmft_u_scan_ni}(a).
Consistent with weaker correlations, the Ni $d_{x^2-y^2}$ bands become sharper in the spectral functions as the interaction strength is reduced, as shown in \cref{fig:dmft_u_scan_ni}(b)--(d).
The dispersive bands with predominantly La $5d$ character near $M$ also shift downward as the interaction strength decreases (with the pocket bottom moving from $-268$ to $-390~\mathrm{meV}$), as shown in \cref{fig:dmft_u_scan_pocket}.
We also show how the self-energies and orbital occupations evolve with interaction strength in \cref{fig:dmft_u_scan_selfenergy}.
In summary, although the quasiparticle renormalization and the depth of the La $5d$ pocket evolve smoothly with $r_U$, the low-energy electronic structure and Fermi-surface topology remain qualitatively unchanged over $r_U \in [0.35, 1.0]$.

\clearpage

\section{Magnetic fluctuations and superconducting instabilities in fRG}
\label{sec:frg_settings}

We perform zero-temperature, static one-loop truncated-unity functional renormalization group (TU-fRG) calculations using \texttt{divERGe}~\cite{metzner2012functional,LICHTENSTEIN2017100,SciPostPhysCodeb.26} to determine the competing ordering instabilities of La$_6$Ni$_5$O$_{12}$.

\subsection{Model}
\label{sec:frg_model}
In our fRG calculations, we employ the full tight-binding model and track the flow of the interaction vertex within the Ni $d_{x^2-y^2}$ orbital subspace. The initial interaction parameters are obtained from cRPA calculations on a $7\times7\times3$ grid, with the Ni $d_{x^2-y^2}$ orbitals defining the correlated subspace. We retain only density--density interactions, as all other interaction matrix elements have magnitudes below $1.41\,\mathrm{meV}$. The interaction Hamiltonian takes the form
\begin{equation}
H_{\mathrm{int}}
=\sum_{\RR,\alpha}U_{\alpha\alpha}(\mathbf{0})\,
n_{\RR\alpha\uparrow}n_{\RR\alpha\downarrow}
+\frac{1}{2}
\sum_{(\RR,\alpha)\ne(\RR',\beta)}
U_{\alpha\beta}(\RR-\RR')\,
n_{\RR\alpha}n_{\RR'\beta}.
\label{eq:frg_hint_rs}
\end{equation}
Here, $c_{\RR\alpha\sigma}$ is the annihilation operator of the Ni $d_{x^2-y^2}$ orbital with spin $\sigma$ in layer $\alpha$ of cell $\RR$. The corresponding density operators are
$n_{\RR\alpha\sigma}=c^\dagger_{\RR\alpha\sigma}c_{\RR\alpha\sigma}$
and $n_{\RR\alpha}=\sum_\sigma n_{\RR\alpha\sigma}$. 
The on-site Hubbard interactions, $U_{\alpha} = U_{\alpha\alpha}(\mathbf{0})$, are $U_{\mathrm{OP}}=4.386\,\mathrm{eV}$, $U_{\mathrm{IP}_1}=4.177\,\mathrm{eV}$, and $U_{\mathrm{IP}_0}=4.000\,\mathrm{eV}$ for the outer, inner, and central layers, respectively. The nonlocal density--density interactions have magnitudes below $0.50\,\mathrm{eV}$. Because the target subspace here contains only the Ni $d_{x^2-y^2}$ orbitals, the screening channels excluded in cRPA differ from those used for the DMFT interaction parameters in \cref{tab:dmft_crpa_direct}, leading to different interaction values.
We also note that the momentum-space interaction matrix, $U_{\alpha\beta}(\qq)$, shows a single negative eigenvalue ($-15.17\,\mathrm{eV}$) at $\qq=\mathbf{0}$, with the corresponding eigenvector nearly aligned with the uniform total-charge vector $\mathbf e=(1,\ldots,1)^{\mathsf T}/\sqrt{10}$.
This negative eigenvalue is a finite-mesh artifact of the periodic $\qq=\mathbf 0,\mathbf G=\mathbf 0$ Coulomb-singularity (Gygi--Baldereschi/Ewald) head correction~\cite{Gygi1986,Freysoldt2007}. Because the conventional cell is elongated along the $c$ direction with $c/a\approx 10.09$, the $7\times7\times3$ Born--von Karman supercell exceeds the critical aspect ratio at which that numerical head weight turns negative.
Since the uniform total-charge mode couples only to the conserved total electron number (canceled by the neutralizing ionic background), we restore positive semidefiniteness at $\qq=\mathbf 0$ via the minimal nonnegative rank-one shift
$
U_{\alpha\beta}(\qq=\mathbf{0})
\rightarrow U_{\alpha\beta}(\qq=\mathbf{0})
+\gamma_0 e_\alpha e_\beta^*,
$
where $\gamma_0 = -\bigl(\mathbf e^\dagger [U(\qq=\mathbf{0})]^{-1}\mathbf e\bigr)^{-1} \approx 15.20\,\mathrm{eV}$.
This regularization modifies each three-dimensional real-space matrix element by only $\approx 10.3\,\mathrm{meV}$ (corresponding to $\approx 31\,\mathrm{meV}$ in the effective two-dimensional $q_z=0$ on-site interactions).

\subsection{fRG setup}
\label{sec:frg_tu_flow}
In the fRG flow, we work with the single-particle Green's function projected onto the Ni $d_{x^2-y^2}$ orbital subspace, 
\ba
[G_0^{\mathrm{Ni}}(\kk,\tau)]_{\alpha\beta}
=-\langle T_\tau c_{\kk,\alpha\sigma}(\tau)
c_{\kk,\beta\sigma}^\dagger(0)\rangle_0.
\ea
We introduce a sharp Matsubara-frequency cutoff,
\ba
G_0^{\mathrm{Ni},\Lambda}(\kk,i\omega)
=\Theta(|\omega|-\Lambda)\,G_0^{\mathrm{Ni}}(\kk,i\omega),
\ea
where $\Lambda$ is the running energy scale. 

We now discuss the interaction vertex. At scale $\Lambda$, the SU(2)-invariant static effective interaction is written as
\begin{align}
  \label{eq:int_vert_lambda}
\mathcal{H}_{\mathrm{int}}^\Lambda
={}&\frac{1}{2N}
\sum_{\kk_1,\kk_2,\kk_3,\kk_4}
\sum_{\alpha,\beta,\gamma,\delta}
\sum_{\sigma,\sigma'}
V^\Lambda_{\alpha\beta;\gamma\delta}
(\kk_1,\kk_2,\kk_3) 
c^\dagger_{\kk_1,\alpha\sigma}
c^\dagger_{\kk_2,\beta\sigma'}
c_{\kk_4,\delta\sigma'}
c_{\kk_3,\gamma\sigma}
\delta_{\kk_1+\kk_2,\kk_3+\kk_4},
\end{align}
where $N$ is the number of unit cells. 
Within the truncated-unity scheme, we introduce the form factors
\begin{equation}
\phi_r^{\alpha\beta}(\kk)
=\delta_{\alpha,\alpha_r}\delta_{\beta,\beta_r}
e^{-i\kk\cdot\RR_r},
\end{equation}
where $r$ specifies an ordered orbital pair $(\alpha_r,\beta_r)$ and a lattice translation $\RR_r$.
We decompose the interaction vertex into particle--particle ($P$), crossed particle--hole ($C$), and direct particle--hole ($D$) channels, and expand their remaining momentum and orbital dependence in this form-factor basis. Within the truncated representation, the vertex takes the form
\begin{align}
V^\Lambda_{\alpha\beta;\gamma\delta}
(\kk_1,\kk_2,\kk_3)
= \sum_{r',r}\Bigl\{&
P^\Lambda_{r'r}(\qq_P)
\phi_{r'}^{\gamma\delta}(\kk_3)
\bigl[\phi_r^{\alpha\beta}(\kk_1)\bigr]^*
+
C^\Lambda_{r'r}(\qq_C)
\phi_{r'}^{\gamma\beta}(\kk_3)
\bigl[\phi_r^{\alpha\delta}(\kk_1)\bigr]^*
+
D^\Lambda_{r'r}(\qq_D)
\phi_{r'}^{\delta\beta}(\kk_4)
\bigl[\phi_r^{\alpha\gamma}(\kk_1)\bigr]^*
\Bigr\},
\label{eq:frg_channel_decomposition}
\end{align}
where the total momentum of the particle--particle channel and the transfer momenta of the two particle--hole channels are
\begin{align}
\qq_P = \kk_1+\kk_2 = \kk_3+\kk_4,\quad 
\qq_C = \kk_1-\kk_4 = \kk_3-\kk_2,\quad 
\qq_D = \kk_1-\kk_3 = \kk_4-\kk_2.
\label{eq:frg_channel_momenta}
\end{align}
Here, $P^\Lambda_{r'r}(\qq_P)$, $C^\Lambda_{r'r}(\qq_C)$, and $D^\Lambda_{r'r}(\qq_D)$ are the interaction matrix elements in the particle--particle, crossed particle--hole, and direct particle--hole channels, respectively, expressed in the form-factor basis labeled by $r'$ and $r$.
In practice, we discretize the transfer or total momentum $\qq$ on a $64\times64$ mesh. We retain all intralayer form factors with $|\RR_r|\le 3a\approx 11.86\,\text{\AA}$, together with form factors describing nearest-neighbor interlayer bonds.
This yields a total of 306 form factors. We initiate the fRG flow at $\Lambda_0=50\,\mathrm{eV}$ and progressively lower $\Lambda$. The initial interaction is obtained from cRPA (\cref{eq:frg_hint_rs}) with the regularization discussed in \cref{sec:frg_model}, and enters solely the $D$ channel via the on-site form factors $r_\alpha$ corresponding to the orbital pair $(\alpha,\alpha)$ and $\RR=\mathbf{0}$:
\begin{equation}
 D^{\Lambda_0}_{r_\alpha r_\beta}(\qq) = U_{\alpha\beta}(\qq),
 \qquad
 P^{\Lambda_0}_{r'r}(\qq) = C^{\Lambda_0}_{r'r}(\qq) = 0,
 \label{eq:frg_initial_channels}
\end{equation}
with all other initial matrix elements of $D^{\Lambda_0}(\qq)$ equal to zero.

\subsection{Susceptibilities and definition of $\eta_{\max}$}
\label{sec:frg_eta_definition} 

We now discuss the calculation of the static susceptibilities at zero temperature.
We first define the bare particle--hole and particle--particle
susceptibilities projected onto the form-factor basis 
\begin{align}
[\chi_{0,\mathrm{ph}}(\qq)]_{r'r}
={}&\frac{1}{N}
\sum_{\kk,\kk'}
\sum_{\alpha,\beta,\gamma,\delta}
\bigl[\phi_{r'}^{\gamma\delta}(\kk')\bigr]^*
\phi_r^{\alpha\beta}(\kk)
\int_{-\infty}^{\infty} d\tau 
\Bigl\langle T_\tau
c^\dagger_{\kk',\gamma\sigma}(\tau)
c_{\kk'-\qq,\delta\sigma}(\tau)
c^\dagger_{\kk-\qq,\beta\sigma}(0)
c_{\kk,\alpha\sigma}(0)
\Bigr\rangle_{0,\mathrm{conn}},
\label{eq:frg_ph_operator}\\
[\chi_{0,\mathrm{pp}}(\qq)]_{r'r}
={}&\frac{1}{N}
\sum_{\kk,\kk'}
\sum_{\alpha,\beta,\gamma,\delta}
\bigl[\phi_{r'}^{\gamma\delta}(\kk')\bigr]^*
\phi_r^{\alpha\beta}(\kk)
\int_{-\infty}^{\infty} d\tau 
\Bigl\langle T_\tau
c^\dagger_{\kk',\gamma\uparrow}(\tau)
c^\dagger_{\qq-\kk',\delta\downarrow}(\tau)
c_{\qq-\kk,\beta\downarrow}(0)
c_{\kk,\alpha\uparrow}(0)
\Bigr\rangle_{0}.
\label{eq:frg_pp_operator}
\end{align}
Here $\langle\cdots\rangle_0$ denotes an expectation value taken with respect to the
noninteracting normal state (for a fixed spin $\sigma$ in \cref{eq:frg_ph_operator}), and the subscript $\mathrm{conn}$
indicates subtraction of the disconnected contributions. 
Applying Wick's theorem and replacing the bare propagator by the cutoff-regulated Green's function $G_0^{\mathrm{Ni},\Lambda}$ gives
\begin{equation}
\begin{aligned}
[\chi_{0,\mathrm{ph}}^\Lambda(\qq)]_{r'r}
={}&-\frac{1}{N}
\sum_{\kk}\int_{-\infty}^{\infty}\frac{d\omega}{2\pi}\,
e^{i\kk\cdot(\RR_{r'}-\RR_r)}
\bigl[G_0^{\mathrm{Ni},\Lambda}(\kk,i\omega)\bigr]
_{\alpha_r\alpha_{r'}}
\bigl[G_0^{\mathrm{Ni},\Lambda}(\kk-\qq,i\omega)\bigr]
_{\beta_{r'}\beta_r},
\\
[\chi_{0,\mathrm{pp}}^\Lambda(\qq)]_{r'r}
={}&+\frac{1}{N}
\sum_{\kk}\int_{-\infty}^{\infty}\frac{d\omega}{2\pi}\,
e^{i\kk\cdot(\RR_{r'}-\RR_r)}
\bigl[G_0^{\mathrm{Ni},\Lambda}(\kk,i\omega)\bigr]
_{\alpha_r\alpha_{r'}}
\bigl[G_0^{\mathrm{Ni},\Lambda}(\qq-\kk,-i\omega)\bigr]
_{\beta_r\beta_{r'}}.
\end{aligned}
\label{eq:frg_fermi_bubble}
\end{equation}
Here $(\alpha_r,\beta_r)$ is the ordered orbital pair associated
with form factor $r$.
The interaction vertices in the three channels are obtained from the full vertex at scale $\Lambda$ [\cref{eq:int_vert_lambda}] via
\begin{align}
[\widetilde P^\Lambda(\qq)]_{r'r}
={}&\frac{1}{N^2}
\sum_{\kk,\kk'}
\sum_{\alpha,\beta,\gamma,\delta}
\bigl[\phi_{r'}^{\gamma\delta}(\kk')\bigr]^*
V^\Lambda_{\alpha\beta;\gamma\delta}
(\kk,\qq-\kk,\kk')
\phi_r^{\alpha\beta}(\kk),
\nonumber\\
[\widetilde C^\Lambda(\qq)]_{r'r}
={}&\frac{1}{N^2}
\sum_{\kk,\kk'}
\sum_{\alpha,\beta,\gamma,\delta}
\bigl[\phi_{r'}^{\gamma\beta}(\kk')\bigr]^*
V^\Lambda_{\alpha\beta;\gamma\delta}
(\kk,\kk'-\qq,\kk')
\phi_r^{\alpha\delta}(\kk),
\nonumber\\
[\widetilde D^\Lambda(\qq)]_{r'r}
={}&\frac{1}{N^2}
\sum_{\kk,\kk'}
\sum_{\alpha,\beta,\gamma,\delta}
\bigl[\phi_{r'}^{\delta\beta}(\kk')\bigr]^*
V^\Lambda_{\alpha\beta;\gamma\delta}
(\kk,\kk'-\qq,\kk-\qq)
\phi_r^{\alpha\gamma}(\kk).
\label{eq:frg_projections}
\end{align}

Combining \cref{eq:frg_projections,eq:frg_fermi_bubble}, we are able to construct the susceptibilities in spin, charge and superconducting channels. 
We define the form-factor-resolved particle--hole and
opposite-spin pairing operators as 
\begin{align}
\rho_{r\sigma}(\qq)
&=\frac{1}{\sqrt{N}}
\sum_{\kk,\alpha,\beta}
\phi_r^{\alpha\beta}(\kk)\,
c^\dagger_{\kk-\qq,\beta\sigma}
c_{\kk,\alpha\sigma},
\\
\Delta_r(\qq)
&=\frac{1}{\sqrt{N}}
\sum_{\kk,\alpha,\beta}
\phi_r^{\alpha\beta}(\kk)\,
c_{\qq-\kk,\beta\downarrow}
c_{\kk,\alpha\uparrow}.
\end{align}
The corresponding charge and longitudinal-spin operators are
\begin{equation}
\rho_{r,\mathrm{ch}}(\qq)
=\rho_{r\uparrow}(\qq)+\rho_{r\downarrow}(\qq),
\qquad
S_r^z(\qq)
=\frac{1}{2}
\bigl[\rho_{r\uparrow}(\qq)-\rho_{r\downarrow}(\qq)\bigr].
\end{equation}
The static pairing, spin, and charge susceptibilities are
defined by
\begin{align}
[\chi_{\mathrm p}(\qq)]_{r'r}
&=\int_{-\infty}^{\infty} d\tau\,
\bigl\langle T_\tau
\Delta_{r'}^\dagger(\qq,\tau)
\Delta_r(\qq,0)
\bigr\rangle_{\mathrm{conn}},
\\
[\chi_{\mathrm s}(\qq)]_{r'r}
&=\int_{-\infty}^{\infty} d\tau\,
\bigl\langle T_\tau
[S_{r'}^z(\qq,\tau)]^\dagger
S_r^z(\qq,0)
\bigr\rangle_{\mathrm{conn}},
\\
[\chi_{\mathrm{ch}}(\qq)]_{r'r}
&=\int_{-\infty}^{\infty} d\tau\,
\bigl\langle T_\tau
\rho_{r',\mathrm{ch}}^\dagger(\qq,\tau)
\rho_{r,\mathrm{ch}}(\qq,0)
\bigr\rangle_{\mathrm{conn}}.
\label{eq:frg_susceptibility_operators}
\end{align}
Here the connected correlator is defined by
$\langle A B\rangle_{\mathrm{conn}}
=\langle A B\rangle-\langle A\rangle\langle B\rangle$. 
SU(2) spin-rotation symmetry ensures that the transverse and longitudinal spin susceptibilities are equal, so it is sufficient to consider the longitudinal spin susceptibility.

Within the fRG framework, the interacting
susceptibilities at scale $\Lambda$ are given by
\begin{align}
\chi^\Lambda_\nu(\qq)
=s_\nu\Bigl[
B^\Lambda_\nu(\qq)
-B^\Lambda_\nu(\qq)v^\Lambda_\nu(\qq)B^\Lambda_\nu(\qq)
\Bigr],
\end{align}
where $\nu\in\{\mathrm p,\mathrm s,\mathrm{ch}\}$ labels the
pairing, spin, and charge channels, respectively.
The normalization factors are
$s_{\mathrm p}=1$, $s_{\mathrm s}=1/2$, and $s_{\mathrm{ch}}=2$.
The bare bubble matrices are defined as
\begin{equation}
B^\Lambda_{\mathrm p}(\qq)
=\chi^\Lambda_{0,\mathrm{pp}}(\qq),
\qquad
B^\Lambda_{\mathrm s}(\qq)
=B^\Lambda_{\mathrm{ch}}(\qq)
=\chi^\Lambda_{0,\mathrm{ph}}(\qq). 
\end{equation} 
The corresponding interaction vertices are
\begin{equation}
\begin{aligned}
v^\Lambda_{\mathrm p}(\qq)
&=\widetilde P^\Lambda(\qq), \quad 
v^\Lambda_{\mathrm s}(\qq)
=-\widetilde C^\Lambda(\qq),\quad 
v^\Lambda_{\mathrm{ch}}(\qq)
=2\widetilde D^\Lambda(\qq)-\widetilde C^\Lambda(\qq).
\end{aligned}
\end{equation} 
To track the instabilities in different channels, we perform
a Cholesky decomposition of the bare bubble matrices,
\ba
B^\Lambda_\nu(\qq)
=W^\Lambda_\nu(\qq)
[W^\Lambda_\nu(\qq)]^\dagger.
\ea
The interacting susceptibility can then be written as
\ba
\chi^\Lambda_\nu(\qq)
=s_\nu W^\Lambda_\nu(\qq)
\bigl[\mathbf{I}+K^\Lambda_\nu(\qq)\bigr]
[W^\Lambda_\nu(\qq)]^\dagger,
\ea 
where the dimensionless interaction kernel is
\ba
K^\Lambda_\nu(\qq)
=-[W^\Lambda_\nu(\qq)]^\dagger
v^\Lambda_\nu(\qq)
W^\Lambda_\nu(\qq).
\ea
We track the largest algebraic eigenvalue of
$K^\Lambda_\nu(\qq)$, denoted by $\lambda_{\max}
\bigl[K^\Lambda_\nu(\qq)\bigr]$, maximized over momentum,
\ba
\eta_{\max,\nu}^\Lambda
=\max_{\qq}\lambda_{\max}
\bigl[K^\Lambda_\nu(\qq)\bigr].
\ea
The divergent growth of $\eta_{\max,\nu}^\Lambda$ signals an ordering instability in the corresponding channel, while the associated eigenvector characterizes the momentum and orbital structure of the leading response mode. 
The evolution of $\eta_{\max,\nu}^\Lambda$ has been shown in Fig.~3 of the main text.

\subsection{Magnetic fluctuations, superconducting instability, and interaction dependence}
\label{sec:frg_results}

We now discuss the results from the fRG flow. 
As $\Lambda$ decreases from $\Lambda_0=50\,\mathrm{eV}$, spin ($C$) fluctuations are initially enhanced [\cref{fig:frg}(a)]. 
Upon further lowering $\Lambda$, these spin fluctuations generate an effective attraction in the particle--particle ($P$) channel, causing the pairing enhancement $\eta_{\max}$ to grow rapidly. The flow stops at $\Lambda_c\approx 9.90\,\mathrm{meV}$ when a matrix element of $P$, $C$, or $D$ first exceeds $200\,\mathrm{eV}$ in magnitude.

\begin{figure}[!hb]
 \centering
 \includegraphics[width=0.88\linewidth]{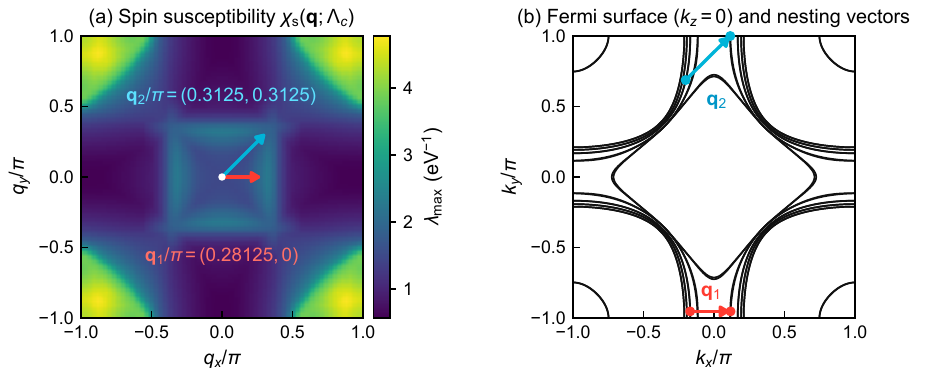}
 \caption{(a) Largest eigenvalue $\lambda_{\max}$ of the static spin-susceptibility matrix $\chi_{\mathrm s}^{\Lambda_c}(\qq)$ at each in-plane momentum $\qq$. Dominant peaks occur at $\qq^*=(\pm 0.875\pi,\pm 0.875\pi)$, accompanied by a weaker square-shaped ridge around $\Gamma$. The red and cyan arrows mark the representative ridge vectors $\qq_1/\pi=(0.28125,0)$ and $\qq_2/\pi=(0.3125,0.3125)$. (b) Noninteracting Fermi surface at $k_z=0$ (solid black curves). The corresponding nesting vectors $\qq_1$ (red) and $\qq_2$ (cyan) connect nearly parallel interband Fermi-surface segments.}
 \label{fig:frg_square_nesting}
\end{figure}

We first examine the spin fluctuations. \Cref{fig:frg_square_nesting}(a) shows the largest eigenvalue $\lambda_{\max}$ of the static spin-susceptibility matrix $\chi_{\mathrm s}^{\Lambda_c}(\qq)$ across the in-plane Brillouin zone at the stopping scale $\Lambda_c$. The dominant peaks occur at $\qq^*=(\pm0.875\pi,\pm0.875\pi)$, close to $(\pm\pi,\pm\pi)$, indicating predominantly antiferromagnetic in-plane correlations. 
At $\qq^*$, the dominant spin response arises from on-site spin
fluctuations. Projecting the static spin susceptibility at $\Lambda_c$
onto the on-site form factors
$\phi_r^{\alpha\beta}(\kk)=\delta_{\alpha,r}\delta_{\beta,r}$,
with $r=1,\ldots,5$, gives
\begin{align}
\left.\chi_{\mathrm s}^{\Lambda_c}(\qq^*)\right|_{\mathrm{on\text{-}site}}
=
\begin{pmatrix}
+1.720 & -0.247 & -0.103 & -0.011 & +0.032 \\
-0.247 & +1.684 & -0.258 & -0.126 & -0.011 \\
-0.103 & -0.258 & +1.537 & -0.258 & -0.103 \\
-0.011 & -0.126 & -0.258 & +1.684 & -0.247 \\
+0.032 & -0.011 & -0.103 & -0.247 & +1.720
\end{pmatrix}
\,\mathrm{eV}^{-1}.
\end{align}
The rows and columns follow the layer order
$(\mathrm{OP},\mathrm{IP}_1,\mathrm{IP}_0,\mathrm{IP}_1,\mathrm{OP})$.
The negative matrix elements between adjacent layers indicate
antiferromagnetic interlayer spin correlations at $\qq^*$. 
At this 
momentum, the leading eigenmode of the full spin-susceptibility
matrix has eigenvalue $\lambda_1=4.78\,\mathrm{eV}^{-1}$ and a
normalized on-site layer profile
$(+1.00,-0.39,-0.15,-0.39,+1.00)$. The mode is even under the
mirror symmetry $M_z$. The subleading mode has eigenvalue
$\lambda_2=4.65\,\mathrm{eV}^{-1}$ and a normalized on-site layer
profile $(+1.00,-0.81,0,+0.81,-1.00)$. This mode is odd under
$M_z$ and has vanishing amplitude on the central layer.

In addition, a weaker square-shaped ridge surrounds $\Gamma$, passing through $\qq_1/\pi=(0.28125,0)$ and $\qq_2/\pi=(0.3125,0.3125)$. As shown in \cref{fig:frg_square_nesting}(b), this ridge originates from nearly parallel Fermi-surface segments connected by the corresponding nesting vectors.

\FloatBarrier

The leading superconducting instability at $\Lambda_c$ occurs at zero total momentum ($\qq=\mathbf 0$) in the spin-singlet sector and transforms as the $B_{1g}$ irreducible representation of the tetragonal $D_{4h}$ ($4/mmm$) point group. Its pairing matrix is diagonal in the active Ni $d_{x^2-y^2}$ basis and is dominated by intralayer nearest-neighbor bonds with opposite signs along $x$ and $y$, yielding a nodal $d_{x^2-y^2}$-wave pairing field approximated by
\begin{equation}
 \sum_{\kk,\alpha,\sigma}
  \sigma\,\Delta_\alpha(\cos k_x-\cos k_y)\,
  c^\dagger_{\kk\alpha\sigma}c^\dagger_{-\kk\alpha,-\sigma}
 +\mathrm{H.c.},
 \label{eq:frg_dwavepairing}
\end{equation}
where $\alpha$ labels the five NiO$_2$ layers in each block and $\Delta_\alpha$ is the layer-resolved pairing amplitude. The pairing amplitudes share a common phase across all five layers, with $|\Delta_{\mathrm{OP}}|:|\Delta_{\mathrm{IP}_1}|:|\Delta_{\mathrm{IP}_0}|\approx 1.00:0.96:0.78$ for the cRPA interaction assignment. 
The stronger pairing on the outer layers in the fRG results is attributed to the layer-dependent on-site interactions obtained from cRPA, with $U_{\mathrm{OP}}=4.386\,\mathrm{eV} > U_{\mathrm{IP}_1}=4.177\,\mathrm{eV} > U_{\mathrm{IP}_0}=4.000\,\mathrm{eV}$. 
To examine how the layer dependence of the bare on-site interactions affects pairing, we repeat the fRG calculation with
$U_{\mathrm{OP}}=U_{\mathrm{IP}_1}=U_{\mathrm{IP}_0}=4.00\,\mathrm{eV}$,
while keeping the band structure and nonlocal interactions fixed.
The leading instability still has $B_{1g}$ $d$-wave symmetry.
The pairing amplitude is now largest on the central layer (IP$_0$), followed by the inner (IP$_1$) and outer (OP) layers, with a layer-resolved ratio of $|\Delta_{\mathrm{OP}}|:|\Delta_{\mathrm{IP}_1}|:|\Delta_{\mathrm{IP}_0}|\approx 0.73:0.94:1.00$.

\begin{figure}[!htbp]
 \centering
 \includegraphics[width=0.46\linewidth]{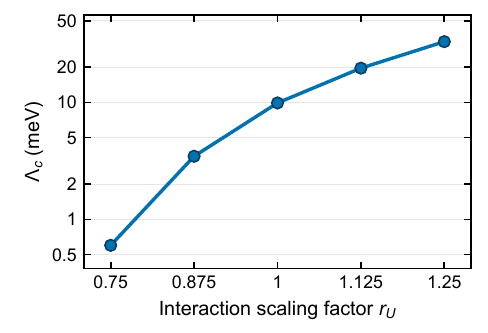}
 \caption{Critical scale $\Lambda_c$ at which the $d$-wave superconducting instability emerges versus the overall interaction scaling factor $r_U$.}
 \label{fig:frg_global_scale}
\end{figure}

Finally, to examine how the pairing instability depends on interaction strength, we scale the cRPA interactions by a common factor $r_U$ and perform fRG calculations over the range $r_U\in[0.75,1.25]$. 
At every value of $r_U$ considered, the leading instability is spin-singlet $d$-wave pairing with zero total momentum. The critical scale $\Lambda_c$ increases monotonically with $r_U$, as shown in \cref{fig:frg_global_scale}.

\section{$t$--$J$ model}
\label{sec:tj_model}
\begin{table}[htbp]
 \centering
 \begin{tabular}{c|ccccc}
 \hline\hline
 Layer $\alpha$ & $1$ (OP) & $2$ (IP$_1$) & $3$ (IP$_0$) & $4$ (IP$_1$) & $5$ (OP) \\
 \hline
 $n_\alpha$ & $0.758170$ & $0.794392$ & $0.816142$ & $0.794392$ & $0.758170$  \\
 $p_\alpha=1-n_\alpha$ & $0.241830$ & $0.205608$ & $0.183858$ & $0.205608$ & $0.241830$ \\
 \hline\hline
 \end{tabular}
 \caption{Noninteracting electron and hole occupations of the simplified five-orbital model at the reference filling $\delta=0$.}
 \label{tab:five_orbital_filling}
\end{table}

We next consider the strong-coupling limit by mapping the simplified five-orbital model onto an effective $t$--$J$ model. The filling of each layer is given in \cref{tab:five_orbital_filling}. 
Each Ni $d_{x^2-y^2}$ orbital is hole doped relative to single occupancy, with a layer-averaged hole concentration of $p=0.215747$.  
In the strong-coupling limit, we eliminate the high-energy states with double occupancy to obtain the effective Hamiltonian
\begin{align}
 H_{tJ}&=PH_0P+H_J,\nonumber\\
 H_J&=\frac{1}{2} \sum_{\RR,\RR',\alpha\beta} J_{\RR-\RR',\alpha\beta}
 \left(\bm S_{\RR,\alpha}\cdot\bm S_{\RR',\beta}
 -\frac14n_{\RR,\alpha}n_{\RR',\beta}\right).
 \label{eq:five_orbital_tj}
\end{align}
Here $P$ projects onto the subspace without double occupancy. The spin and density operators are defined as 
\begin{equation}
 \bm S_{\RR,\alpha}=\frac12
 \begin{pmatrix}c_{\RR,\alpha,\uparrow}^{\dagger}&c_{\RR,\alpha,\downarrow}^{\dagger}\end{pmatrix}
 \bm\sigma
 \begin{pmatrix}c_{\RR,\alpha,\uparrow}\\c_{\RR,\alpha,\downarrow}\end{pmatrix},
 \qquad
 n_{\RR,\alpha}=\sum_\sigma
 c_{\RR,\alpha,\sigma}^{\dagger}c_{\RR,\alpha,\sigma},
\end{equation}
where $\bm\sigma$ denotes the Pauli matrices. 
The exchange coupling is given by the Schrieffer--Wolff transformation~\cite{PhysRevB.37.9753}, 
\begin{align}
J_{\RR-\RR',\alpha\beta}
&=2\left|t_{\RR-\RR',\alpha\beta}\right|^2
\left[
\frac{1}{U_\alpha+E_\alpha-E_\beta}
+\frac{1}{U_\beta+E_\beta-E_\alpha}
\right].
\label{eq:layer_exchange}
\end{align}
where $U_\alpha$ is the on-site Hubbard repulsion and $E_\alpha$ is the on-site energy of orbital $\alpha$. 
We take the on-site Hubbard repulsion from the cRPA calculations, $U_{\mathrm{OP}}=4.386\,\mathrm{eV}$, $U_{\mathrm{IP}_1}=4.177\,\mathrm{eV}$, and $U_{\mathrm{IP}_0}=4.000\,\mathrm{eV}$ for the outer, inner, and central layers, respectively.

We investigate superconductivity in the $t$--$J$ model using a slave-boson mean-field approach~\cite{RevModPhys.78.17}. 
We introduce a slave boson $b_{\RR,\alpha}$ and a fermionic spinon $f_{\RR,\alpha,\sigma}$ and write the projected electron operator as
\begin{equation}
 c_{\RR,\alpha,\sigma}=b_{\RR,\alpha}^{\dagger}f_{\RR,\alpha,\sigma},
\end{equation}
subject to the local constraint
\begin{equation}
 b_{\RR,\alpha}^{\dagger}b_{\RR,\alpha}
 +\sum_\sigma f_{\RR,\alpha,\sigma}^{\dagger}f_{\RR,\alpha,\sigma}=1.
\end{equation}

At the mean-field level, we assume that the slave bosons condense and choose a gauge in which their condensate amplitudes are real and nonnegative,
\begin{equation}
 \langle b_{\RR,\alpha}\rangle=\sqrt{z_\alpha}.
\end{equation}
Here $z_\alpha=|\langle b_{\RR,\alpha}\rangle|^2$ denotes the slave-boson condensate density, which gives the coherent electron weight at this mean-field level. It is distinct from the DMFT quasiparticle weight $Z$ discussed above.
We decouple the exchange interaction in the spin-singlet pairing and bond channels,
\begin{align}
 &J_{\RR-\RR',\alpha\beta}
 \left(\bm S_{\RR,\alpha}\cdot\bm S_{\RR',\beta}
 -\frac14n_{\RR,\alpha}n_{\RR',\beta}\right)\nonumber\\
\quad\longrightarrow  &-\frac38J_{\RR-\RR',\alpha\beta}
 \bigl((\Delta^f_{\RR\alpha,\RR'\beta})^{*}\widehat\Delta^f_{\RR\alpha,\RR'\beta}
 +\mathrm{H.c.}\bigr)\nonumber\\
 &-\frac38J_{\RR-\RR',\alpha\beta}
 \bigl(\chi_{\RR\alpha,\RR'\beta}^{*}\widehat\chi_{\RR\alpha,\RR'\beta}
 +\mathrm{H.c.}\bigr)\nonumber\\
 &+\frac38J_{\RR-\RR',\alpha\beta}
 \bigl(|\Delta^f_{\RR\alpha,\RR'\beta}|^2+|\chi_{\RR\alpha,\RR'\beta}|^2\bigr)\nonumber\\
 &-\frac14J_{\RR-\RR',\alpha\beta}(1-z_\alpha)(1-z_\beta),
 \label{eq:pair_decoupling}
\end{align}
where the pairing and bond fields are defined by
\begin{align}
 \widehat\Delta^f_{\RR\alpha,\RR'\beta}
 &=f_{\RR',\beta,\downarrow}f_{\RR,\alpha,\uparrow}
   -f_{\RR',\beta,\uparrow}f_{\RR,\alpha,\downarrow},\nonumber\\
 \Delta^f_{\RR\alpha,\RR'\beta}
 &=\langle\widehat\Delta^f_{\RR\alpha,\RR'\beta}\rangle,\nonumber\\
 \widehat\chi_{\RR\alpha,\RR'\beta}
 &=\sum_\sigma f_{\RR,\alpha,\sigma}^{\dagger}f_{\RR',\beta,\sigma},\nonumber\\
 \chi_{\RR\alpha,\RR'\beta}
 &=\langle\widehat\chi_{\RR\alpha,\RR'\beta}\rangle.
\end{align}

The resulting quadratic mean-field Hamiltonian is
\begin{align}
 H_{\mathrm{MF}}
 &=\sum_{\RR,\alpha,\sigma}(E_\alpha-\mu+\lambda_\alpha)
 f_{\RR,\alpha,\sigma}^{\dagger}f_{\RR,\alpha,\sigma}\nonumber\\
 &\quad+\sum_{\substack{\RR,\RR',\alpha\beta,\sigma\\(\RR,\alpha)\ne(\RR',\beta)}}
 \bigl(\sqrt{z_\alpha z_\beta}\,t_{\RR-\RR',\alpha\beta}
 -\tfrac38J_{\RR-\RR',\alpha\beta}\chi_{\RR\alpha,\RR'\beta}^{*}\bigr)
 f_{\RR,\alpha,\sigma}^{\dagger}f_{\RR',\beta,\sigma}\nonumber\\
 &\quad-\frac{3}{16}\sum_{\RR,\RR',\alpha\beta}J_{\RR-\RR',\alpha\beta}
 \left((\Delta^f_{\RR\alpha,\RR'\beta})^{*}\widehat\Delta^f_{\RR\alpha,\RR'\beta}
 +\mathrm{H.c.}\right).
 \label{eq:sb_mf_hamiltonian}
\end{align}
Here $\lambda_\alpha$ is the Lagrange multiplier that enforces the local constraint on layer $\alpha$.

We solve the mean-field equations at $T=1\,\mathrm{K}$ starting from three pairing configurations. 
The first two have $d$-wave and extended $s$-wave symmetry, respectively, with the same pairing phase on all layers. 
Their intralayer form factors are $\cos k_x-\cos k_y$ and $\cos k_x+\cos k_y$, respectively. The third has $d$-wave symmetry with a relative phase of $\pi$ between neighboring layers. 

\begin{figure*}[t]
 \centering
 \includegraphics[width=\textwidth]{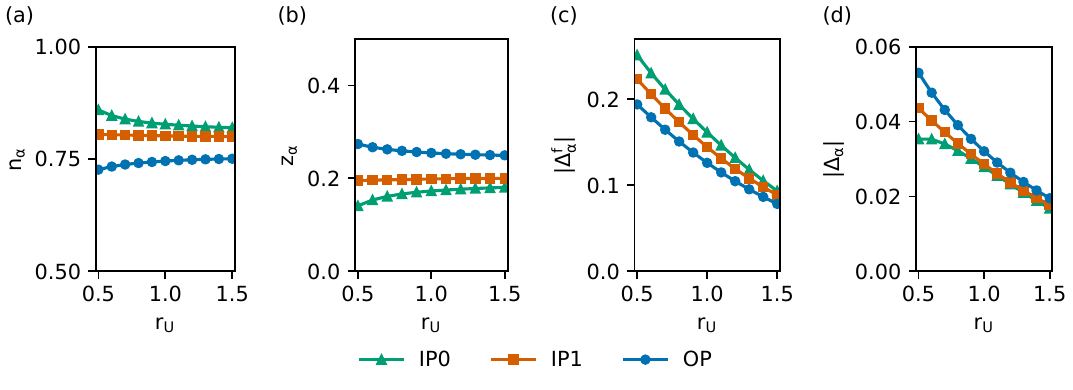}
 \caption{Layer occupation $n_\alpha$ (a), slave-boson condensate density $z_\alpha$ (b), spinon $d$-wave bond pairing amplitude $|\Delta^f_\alpha|$ (c), and electron $d$-wave bond pairing amplitude $|\Delta_\alpha|=z_\alpha|\Delta^f_\alpha|$ (d) as functions of the interaction scale $r_U$. }
 \label{fig:sb_phase_diagram}
\end{figure*}

We introduce an overall scale factor $r_U$ for the on-site Hubbard repulsions, with $r_U=1$ corresponding to the cRPA values. At every $r_U$ considered, the $d$-wave solution with a common phase across the layers has the lowest free energy among the solutions tested. 
\Cref{fig:sb_phase_diagram} shows the layer occupations, coherent weights $z_\alpha$, and spinon pairing amplitudes $|\Delta^f_\alpha|$ as functions of $r_U$. At fixed $r_U$, the hole concentration decreases from the outer layers toward the central layer. The central layer is closest to half filling and has the smallest coherent weight and the largest spinon pairing amplitude throughout the scan. At $r_U=1$, the resulting electron pairing amplitudes $|\Delta_\alpha|=z_\alpha|\Delta^f_\alpha|$ satisfy $|\Delta_{\mathrm{OP}}|:|\Delta_{\mathrm{IP}_1}|:|\Delta_{\mathrm{IP}_0}|\approx 1.00:0.89:0.87$.

\begin{figure*}[t]
 \centering
 \includegraphics[width=\textwidth]{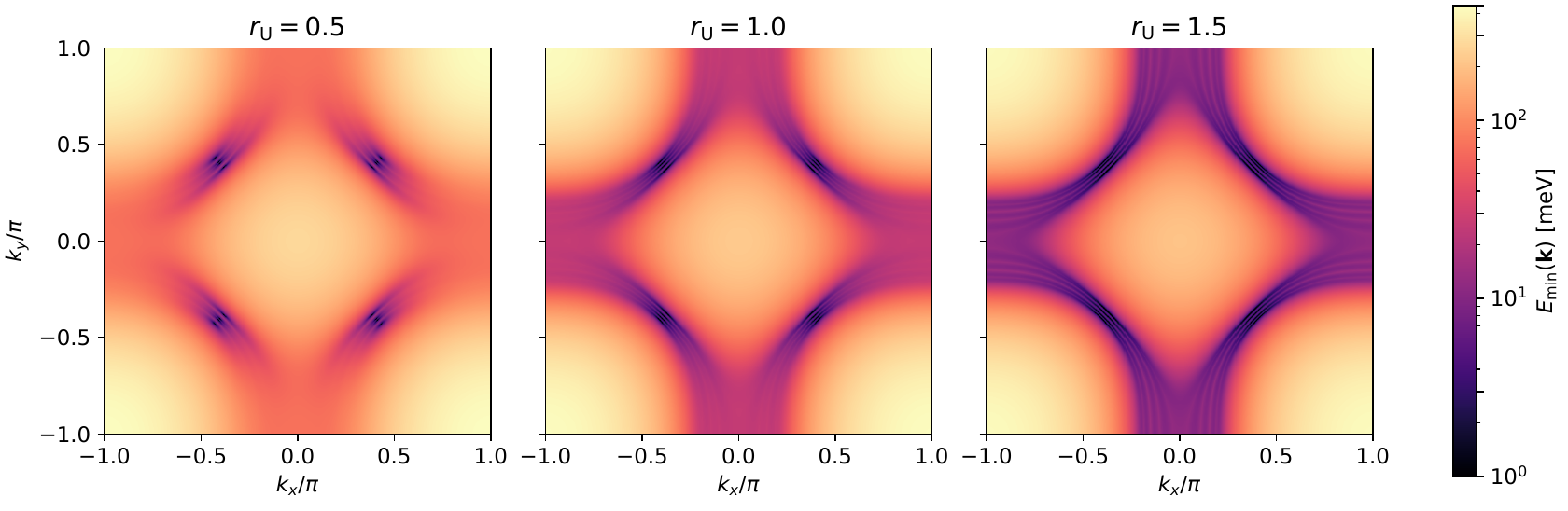}
 \caption{Lowest positive Bogoliubov--de Gennes excitation energy $E_{\min}(\kk)$ for $r_U=0.5$, $1.0$, and $1.5$. The colorbar is truncated at $1\,\mathrm{meV}$. }
 \label{fig:bdg_minimum_map}
\end{figure*}

We also show the minimum single-particle excitation gap at each momentum, where nodal structures appear along the $k_x = \pm k_y$ lines as shown in \cref{fig:bdg_minimum_map}.

\begin{figure*}[t]
 \centering
 \includegraphics[width=\textwidth]{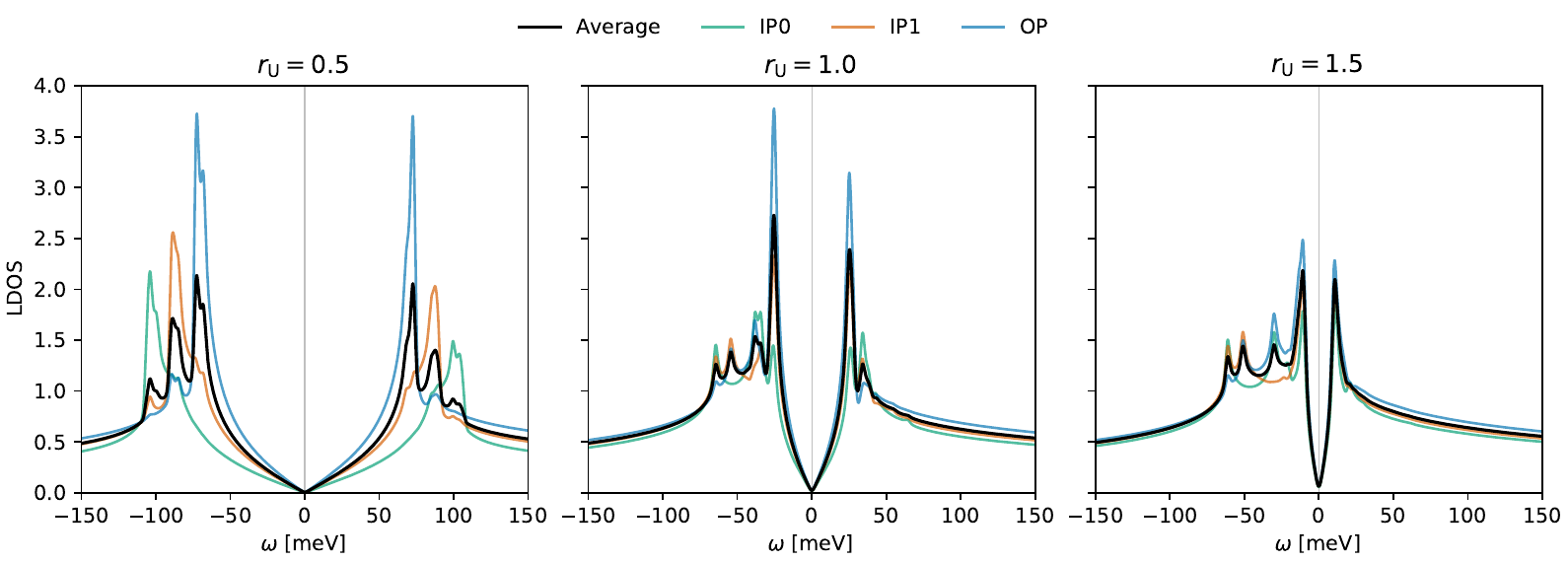}
 \caption{LDOS in the superconducting phase for $r_U=0.5$, $1.0$, and $1.5$.}
 \label{fig:sc_electron_ldos}
\end{figure*}

Finally, we evaluate the spectral function. The Green's function of conduction electrons reads 
\begin{align}
 [G_\sigma(\kk,\tau)]_{\alpha\gamma}
 &=-\bigl\langle T_\tau c_{\kk,\alpha,\sigma}(\tau)
 c_{\kk,\gamma,\sigma}^{\dagger}(0)\bigr\rangle\approx -\sqrt{z_\alpha z_\gamma}
 \bigl\langle T_\tau f_{\kk,\alpha,\sigma}(\tau)
 f_{\kk,\gamma,\sigma}^{\dagger}(0)\bigr\rangle.
\end{align}
We obtain the spinon Green's function by diagonalizing the mean-field Hamiltonian in \cref{eq:sb_mf_hamiltonian}.
The spectral function of layer $\alpha$ reads 
\begin{equation}
 A_{\alpha\sigma}(\kk,\omega)=
 -\frac{1}{\pi}\operatorname{Im}[G_\sigma(\kk,\omega+i0^+ )]_{\alpha\alpha}.
 \label{eq:sc_spectral_function}
\end{equation}
The resulting LDOS of layer $\alpha$ and the layer-averaged LDOS read 
\ba 
\label{eq:LDOS}
\rho_\alpha(\omega)=\frac{1}{N}\sum_{\kk,\sigma}A_{\alpha\sigma}(\kk,\omega),\quad \rho(\omega) = \frac{1}{5}\sum_\alpha \rho_\alpha(\omega).
\ea  
\Cref{fig:sc_electron_ldos} shows the LDOS obtained with Gaussian broadening of $1\,\mathrm{meV}$.

%% file: references.bib
@article{Li2019,
  title = {Superconductivity in an infinite-layer nickelate},
  author = {Li, Danfeng and Lee, Kyuho and Wang, Bai Yang and Osada, Motoki and Crossley, Samuel and Lee, Hye Ryoung and Cui, Yi and Hikita, Yasuyuki and Hwang, Harold Y.},
  journal = {Nature},
  volume = {572},
  pages = {624--627},
  year = {2019},
  doi = {10.1038/s41586-019-1496-5}
}

@article{Pan2022,
  title = {Superconductivity in a quintuple-layer square-planar nickelate},
  author = {Pan, Grace A. and {Ferenc Segedin}, Dan and LaBollita, Harrison and Song, Qi and Nica, Emilian M. and Goodge, Berit H. and Pierce, Andrew T. and Doyle, Spencer and Novakov, Steve and {C\'ordova Carrizales}, Denisse and N'Diaye, Alpha T. and Shafer, Padraic and Paik, Hanjong and Heron, John T. and Mason, Jarad A. and Yacoby, Amir and Kourkoutis, Lena F. and Erten, Onur and Brooks, Charles M. and Botana, Antia S. and Mundy, Julia A.},
  journal = {Nature Materials},
  volume = {21},
  pages = {160--164},
  year = {2022},
  doi = {10.1038/s41563-021-01142-9}
}

@article{Sun2023,
  title = {Signatures of superconductivity near 80 {K} in a nickelate under high pressure},
  author = {Sun, Hualei and Huo, Mengwu and Hu, Xunwu and Li, Jingyuan and Liu, Zengjia and Han, Yifeng and Tang, Lingyun and Mao, Zhongquan and Yang, Pengtao and Wang, Bosen and Cheng, Jinguang and Yao, Dao-Xin and Zhang, Guang-Ming and Wang, Meng},
  journal = {Nature},
  volume = {621},
  pages = {493--498},
  year = {2023},
  doi = {10.1038/s41586-023-06408-7}
}

@article{Karp2020,
  title = {Many-Body Electronic Structure of {NdNiO}$_2$ and {CaCuO}$_2$},
  author = {Karp, Jonathan and Botana, Antia S. and Norman, Michael R. and Park, Hyowon and Zingl, Manuel and Millis, Andrew},
  journal = {Phys. Rev. X},
  volume = {10},
  pages = {021061},
  year = {2020},
  doi = {10.1103/PhysRevX.10.021061}
}

@article{Worm2022,
  title = {Correlations tune the electronic structure of pentalayer nickelates into the superconducting regime},
  author = {Worm, Paul and Si, Liang and Kitatani, Motoharu and Arita, Ryotaro and Tomczak, Jan M. and Held, Karsten},
  journal = {Phys. Rev. Materials},
  volume = {6},
  pages = {L091801},
  year = {2022},
  doi = {10.1103/PhysRevMaterials.6.L091801}
}

@article{metzner2012functional,
  title={Functional renormalization group approach to correlated fermion systems},
  author={Metzner, Walter and Salmhofer, Manfred and Honerkamp, Carsten and Meden, Volker and Sch{\"o}nhammer, Kurt},
  journal={Reviews of Modern Physics},
  volume={84},
  number={1},
  pages={299--352},
  year={2012},
  publisher={APS}
}

@article{RevModPhys.78.17,
  title = {Doping a {Mott} insulator: Physics of high-temperature superconductivity},
  author = {Lee, Patrick A. and Nagaosa, Naoto and Wen, Xiao-Gang},
  journal = {Rev. Mod. Phys.},
  volume = {78},
  issue = {1},
  pages = {17--85},
  year = {2006},
  doi = {10.1103/RevModPhys.78.17},
  url = {https://link.aps.org/doi/10.1103/RevModPhys.78.17}
}

@article{PhysRevB.38.5142,
  title = {Superexchange mechanism and $d$-wave superconductivity},
  author = {Kotliar, Gabriel and Liu, Jialin},
  journal = {Phys. Rev. B},
  volume = {38},
  issue = {7},
  pages = {5142--5145},
  year = {1988},
  doi = {10.1103/PhysRevB.38.5142},
  url = {https://link.aps.org/doi/10.1103/PhysRevB.38.5142}
}

@article{PhysRev.149.491,
  title = {Relation between the {Anderson} and {Kondo} Hamiltonians},
  author = {Schrieffer, J. R. and Wolff, P. A.},
  journal = {Phys. Rev.},
  volume = {149},
  issue = {2},
  pages = {491--492},
  year = {1966},
  doi = {10.1103/PhysRev.149.491},
  url = {https://link.aps.org/doi/10.1103/PhysRev.149.491}
}

@article{PhysRevB.37.9753,
  title = {$\frac{t}{U}$ expansion for the {Hubbard} model},
  author = {MacDonald, A. H. and Girvin, S. M. and Yoshioka, D.},
  journal = {Phys. Rev. B},
  volume = {37},
  issue = {16},
  pages = {9753--9756},
  year = {1988},
  doi = {10.1103/PhysRevB.37.9753},
  url = {https://link.aps.org/doi/10.1103/PhysRevB.37.9753}
}

@article{SciPostPhysCodeb.26,
	title = {{divERGe implements various Exact Renormalization Group examples}},
	pages = {26},
	author = {Profe, Jonas and Kennes, Dante M. and Klebl, Lennart},
	journal = {SciPost Phys. Codebases},
	year = {2024},
	publisher = {SciPost},
	doi = {10.21468/SciPostPhysCodeb.26},
	url = {https://scipost.org/10.21468/SciPostPhysCodeb.26}
}

@article{LICHTENSTEIN2017100,
  title = {High-performance functional Renormalization Group calculations for interacting fermions},
  journal = {Computer Physics Communications},
  volume = {213},
  pages = {100--110},
  year = {2017},
  issn = {0010-4655},
  doi = {10.1016/j.cpc.2016.12.013},
  url = {https://www.sciencedirect.com/science/article/pii/S0010465516303927},
  author = {J. Lichtenstein and D. {S{\'a}nchez de la Pe{\~n}a} and D. Rohe and E. {Di Napoli} and C. Honerkamp and S. A. Maier}
}

@article{Aichhorn2016DFTTools,
  author = {Aichhorn, Markus and Pourovskii, Leonid and Seth, Priyanka and Vildosola, Veronica and Zingl, Manuel and Peil, Oleg E. and Deng, Xiaoyu and Mravlje, Jernej and Kraberger, Gernot J. and Martins, Cyril and Ferrero, Michel and Parcollet, Olivier},
  title = {{TRIQS/DFTTools}: A {TRIQS} application for ab initio calculations of correlated materials},
  journal = {Comput. Phys. Commun.},
  volume = {204},
  pages = {200--208},
  year = {2016},
  doi = {10.1016/j.cpc.2016.03.014}
}

@article{Anisimov1993NiO,
  author = {Anisimov, V. I. and Solovyev, I. V. and Korotin, M. A. and Czy{\.z}yk, M. T. and Sawatzky, G. A.},
  title = {Density-functional theory and {NiO} photoemission spectra},
  journal = {Phys. Rev. B},
  volume = {48},
  pages = {16929--16934},
  year = {1993},
  doi = {10.1103/PhysRevB.48.16929}
}

@article{RyeeHan2018,
  author = {Ryee, Siheon and Han, Myung Joon},
  title = {The effect of double counting, spin density, and {Hund} interaction in the different {DFT+$U$} functionals},
  journal = {Scientific Reports},
  volume = {8},
  pages = {9559},
  year = {2018},
  doi = {10.1038/s41598-018-27731-4}
}

@article{Seth2016CTHYB,
  author = {Seth, Priyanka and Krivenko, Igor and Ferrero, Michel and Parcollet, Olivier},
  title = {{TRIQS/CTHYB}: A continuous-time quantum {Monte Carlo} hybridisation expansion solver for quantum impurity problems},
  journal = {Comput. Phys. Commun.},
  volume = {200},
  pages = {274--284},
  year = {2016},
  doi = {10.1016/j.cpc.2015.10.023}
}

@article{Shimizu2012FiveLayerCuprates,
  title = {High-temperature superconductivity and antiferromagnetism in multilayer cuprates: {$^{63}$Cu} and {$^{19}$F} {NMR} on five-layer {Ba$_2$Ca$_4$Cu$_5$O$_{10}$(F,O)$_2$}},
  author = {Shimizu, Sunao and Tabata, Shin-ichiro and Iwai, Shiho and Mukuda, Hidekazu and Kitaoka, Yoshio and Shirage, Parasharam M. and Kito, Hijiri and Iyo, Akira},
  journal = {Phys. Rev. B},
  volume = {85},
  pages = {024528},
  year = {2012},
  doi = {10.1103/PhysRevB.85.024528}
}

@article{Iyo2001OxyfluorideCuprates,
  title = {High-pressure synthesis and properties of {Ba$_2$Ca$_{n-1}$Cu$_n$O$_{2n}$(O,F)$_2$} ($n=2$--$5$) superconductors},
  author = {Iyo, A. and Tanaka, Y. and Tokumoto, M. and Ihara, H.},
  journal = {Physica C},
  volume = {366},
  pages = {43--50},
  year = {2001},
  doi = {10.1016/S0921-4534(01)00783-3}
}

@article{Kunisada2020FermiPockets,
  title = {Observation of small {Fermi} pockets protected by clean {CuO$_2$} sheets of a high-{$T_c$} superconductor},
  author = {Kunisada, So and Isono, Shunsuke and Kohama, Yoshimitsu and Sakai, Shiro and Bareille, C{\'e}dric and Sakuragi, Shunsuke and Noguchi, Ryo and Kurokawa, Kifu and Kuroda, Kenta and Ishida, Yukiaki and Adachi, Shintaro and Sekine, Ryotaro and Kim, Timur K. and Cacho, Cephise and Shin, Shik and Tohyama, Takami and Tokiwa, Kazuyasu and Kondo, Takeshi},
  journal = {Science},
  volume = {369},
  pages = {833--838},
  year = {2020},
  doi = {10.1126/science.aay7311}
}

@article{Gygi1986,
  title = {Self-consistent {Hartree-Fock} and screened-exchange calculations in solids: Application to silicon},
  author = {Gygi, F. and Baldereschi, A.},
  journal = {Phys. Rev. B},
  volume = {34},
  pages = {4405--4408},
  year = {1986},
  doi = {10.1103/PhysRevB.34.4405}
}

@article{Freysoldt2007,
  title = {Dielectric anisotropy in the {$GW$} space-time method},
  author = {Freysoldt, C. and Eggert, P. and Rinke, P. and Schindlmayr, A. and Godby, R. W. and Scheffler, M.},
  journal = {Comput. Phys. Commun.},
  volume = {176},
  pages = {1--13},
  year = {2007},
  doi = {10.1016/j.cpc.2006.07.018}
}

@misc{SM,
  note = {See the Supplemental Material at the end of this manuscript for details of the crystal structure, electronic band structure and comparison with five-layer cuprates, simplified five-orbital model, DMFT calculations, fRG calculations, and slave-boson mean-field treatment of the $t$--$J$ model.}
}

@article{Nie2026Superstructures,
  title = {Superconductivity and electronic structures of nickelate thin film superstructures},
  author = {Nie, Zihao and Li, Yueying and Lv, Wei and Xu, Lizhi and Jiang, Zhicheng and Fu, Peng and Zhou, Guangdi and Song, Wenhua and Chen, Yaqi and Wang, Heng and Huang, Haoliang and Lin, Junhao and Jia, Jin-Feng and Shen, Dawei and Li, Peng and Xue, Qi-Kun and Chen, Zhuoyu},
  journal = {Nature},
  volume = {652},
  pages = {628--634},
  year = {2026},
  doi = {10.1038/s41586-026-10352-7}
}

@article{Osada2020,
  title = {A superconducting praseodymium nickelate with infinite layer structure},
  author = {Osada, Motoki and Wang, Bai Yang and Goodge, Berit H. and Lee, Kyuho and Yoon, Hyeok and Sakuma, Keita and Li, Danfeng and Miura, Masashi and Kourkoutis, Lena F. and Hwang, Harold Y.},
  journal = {Nano Lett.},
  volume = {20},
  pages = {5735--5740},
  year = {2020},
  doi = {10.1021/acs.nanolett.0c01392}
}

@article{Osada2021,
  title = {Nickelate superconductivity without rare-earth magnetism: ({La},{Sr}){NiO}$_2$},
  author = {Osada, Motoki and Wang, Bai Yang and Goodge, Berit H. and Harvey, Shannon P. and Lee, Kyuho and Li, Danfeng and Kourkoutis, Lena F. and Hwang, Harold Y.},
  journal = {Adv. Mater.},
  volume = {33},
  pages = {2104083},
  year = {2021},
  doi = {10.1002/adma.202104083}
}

@article{Zeng2022,
  title = {Superconductivity in infinite-layer nickelate {La}$_{1-x}${Ca}$_x${NiO}$_2$ thin films},
  author = {Zeng, Shengwei and Li, Changjian and Chow, Lin Er and Cao, Yu and Zhang, Zhaoting and Tang, Chi Sin and Yin, Xinmao and Lim, Zhi Shiuh and Hu, Junxiong and Yang, Ping and Ariando, Ariando},
  journal = {Sci. Adv.},
  volume = {8},
  pages = {eabl9927},
  year = {2022},
  doi = {10.1126/sciadv.abl9927}
}

@article{Chow2025,
  title = {Bulk superconductivity near 40~{K} in hole-doped {SmNiO}$_2$ at ambient pressure},
  author = {Chow, S. Lin Er and Luo, Zhaoyang and Ariando, A.},
  journal = {Nature},
  volume = {642},
  pages = {58--63},
  year = {2025},
  doi = {10.1038/s41586-025-08893-4}
}

@article{Hou2023,
  title = {Emergence of high-temperature superconducting phase in pressurized {La}$_3${Ni}$_2${O}$_7$ crystals},
  author = {Hou, Jun and Yang, Peng-Tao and Liu, Zi-Yi and Li, Jing-Yuan and Shan, Peng-Fei and Ma, Liang and Wang, Gang and Wang, Ning-Ning and Guo, Hai-Zhong and Sun, Jian-Ping and Uwatoko, Yoshiya and Wang, Meng and Zhang, Guang-Ming and Wang, Bo-Sen and Cheng, Jin-Guang},
  journal = {Chin. Phys. Lett.},
  volume = {40},
  pages = {117302},
  year = {2023},
  doi = {10.1088/0256-307X/40/11/117302}
}

@article{Zhang2024ZeroR,
  title = {High-temperature superconductivity with zero-resistance and strange-metal behaviour in {La}$_3${Ni}$_2${O}$_{7-\delta}$},
  author = {Zhang, Yanan and Su, Dajun and Huang, Yanen and Shan, Zhaoyang and Sun, Hualei and Huo, Mengwu and Ye, Kaixin and Zhang, Jiawen and Yang, Zihan and Xu, Yongkang and Su, Yi and Li, Rui and Smidman, Michael and Wang, Meng and Jiao, Lin and Yuan, Huiqiu},
  journal = {Nature Physics},
  volume = {20},
  pages = {1269--1273},
  year = {2024},
  doi = {10.1038/s41567-024-02515-y}
}

@article{Wang2024La2Pr,
  title = {Bulk high-temperature superconductivity in pressurized tetragonal {La}$_2${PrNi}$_2${O}$_7$},
  author = {Wang, Ningning and Wang, Gang and Shen, Xiaoling and Hou, Jun and Luo, Jun and Ma, Xiaoping and Yang, Huaixin and Shi, Lifen and Dou, Jie and Feng, Jie and Yang, Jie and Shi, Yunqing and Ren, Zhian and Ma, Hanming and Yang, Pengtao and Liu, Ziyi and Liu, Yue and Zhang, Hua and Dong, Xiaoli and Wang, Yuxin and Jiang, Kun and Hu, Jiangping and Nagasaki, Shoko and Kitagawa, Kentaro and Calder, Stuart and Yan, Jiaqiang and Sun, Jianping and Wang, Bosen and Zhou, Rui and Uwatoko, Yoshiya and Cheng, Jinguang},
  journal = {Nature},
  volume = {634},
  pages = {579--584},
  year = {2024},
  doi = {10.1038/s41586-024-07996-8}
}

@article{Li2026LaSm327,
  title = {Bulk superconductivity up to 96~{K} in pressurized nickelate single crystals},
  author = {Li, Feiyu and Xing, Zhenfang and Peng, Di and Dou, Jie and Guo, Ning and Ma, Liang and Zhang, Yulin and Wang, Lingzhen and Luo, Jun and Yang, Jie and Zhang, Jian and Chang, Tieyan and Chen, Yu-Sheng and Cai, Weizhao and Cheng, Jinguang and Wang, Yuzhu and Liu, Yuxin and Luo, Tao and Hirao, Naohisa and Matsuoka, Takahiro and Kadobayashi, Hirokazu and Zeng, Zhidan and Zheng, Qiang and Zhou, Rui and Zeng, Qiaoshi and Tao, Xutang and Zhang, Junjie},
  journal = {Nature},
  volume = {649},
  pages = {871--878},
  year = {2026},
  doi = {10.1038/s41586-025-09954-4}
}

@article{Zhu2024Trilayer,
  title = {Superconductivity in pressurized trilayer {La}$_4${Ni}$_3${O}$_{10-\delta}$ single crystals},
  author = {Zhu, Yinghao and Peng, Di and Zhang, Enkang and Pan, Bingying and Chen, Xu and Chen, Lixing and Ren, Huifen and Liu, Feiyang and Hao, Yiqing and Li, Nana and Xing, Zhenfang and Lan, Fujun and Han, Jiyuan and Wang, Junjie and Jia, Donghan and Wo, Hongliang and Gu, Yiqing and Gu, Yimeng and Ji, Li and Wang, Wenbin and Gou, Huiyang and Shen, Yao and Ying, Tianping and Chen, Xiaolong and Yang, Wenge and Cao, Huibo and Zheng, Changlin and Zeng, Qiaoshi and Guo, Jian-Gang and Zhao, Jun},
  journal = {Nature},
  volume = {631},
  pages = {531--536},
  year = {2024},
  doi = {10.1038/s41586-024-07553-3}
}

@article{Li2024Trilayer,
  title = {Signature of superconductivity in pressurized {La}$_4${Ni}$_3${O}$_{10}$},
  author = {Li, Qing and Zhang, Ying-Jie and Xiang, Zhe-Ning and Zhang, Yuhang and Zhu, Xiyu and Wen, Hai-Hu},
  journal = {Chin. Phys. Lett.},
  volume = {41},
  pages = {017401},
  year = {2024},
  doi = {10.1088/0256-307X/41/1/017401}
}

@article{Zhang2025Trilayer,
  title = {Superconductivity in trilayer nickelate {La}$_4${Ni}$_3${O}$_{10}$ under pressure},
  author = {Zhang, Mingxin and Pei, Cuiying and Peng, Di and Du, Xian and Hu, Weixiong and Cao, Yantao and Wang, Qi and Wu, Juefei and Li, Yidian and Liu, Huanyu and Wen, Chenhaoping and Song, Jing and Zhao, Yi and Li, Changhua and Cao, Weizheng and Zhu, Shihao and Zhang, Qing and Yu, Na and Cheng, Peihong and Zhang, Lili and Li, Zhiwei and Zhao, Jinkui and Chen, Yulin and Jin, Changqing and Guo, Hanjie and Wu, Congjun and Yang, Fan and Zeng, Qiaoshi and Yan, Shichao and Yang, Lexian and Qi, Yanpeng},
  journal = {Phys. Rev. X},
  volume = {15},
  pages = {021005},
  year = {2025},
  doi = {10.1103/PhysRevX.15.021005}
}

@article{Shi2025La5311,
  title = {Pressure-induced superconductivity in hybrid {R}uddlesden--{P}opper {La}$_5${Ni}$_3${O}$_{11}$ single crystals},
  author = {Shi, Mengzhu and Peng, Di and Fan, Kaibao and Xing, Zhenfang and Yang, Shaohua and Wang, Yuzhu and Li, Houpu and Wu, Rongqi and Du, Mei and Ge, Binghui and Zeng, Zhidan and Zeng, Qiaoshi and Ying, Jianjun and Wu, Tao and Chen, Xianhui},
  journal = {Nature Physics},
  volume = {21},
  pages = {1780--1786},
  year = {2025},
  doi = {10.1038/s41567-025-03023-3}
}

@article{Ko2025,
  title = {Signatures of ambient pressure superconductivity in thin film {La}$_3${Ni}$_2${O}$_7$},
  author = {Ko, Eun Kyo and Yu, Yijun and Liu, Yidi and Bhatt, Lopa and Li, Jiarui and Thampy, Vivek and Kuo, Cheng-Tai and Wang, Bai Yang and Lee, Yonghun and Lee, Kyuho and Lee, Jun-Sik and Goodge, Berit H. and Muller, David A. and Hwang, Harold Y.},
  journal = {Nature},
  volume = {638},
  pages = {935--940},
  year = {2025},
  doi = {10.1038/s41586-024-08525-3}
}

@article{Zhou2025,
  title = {Ambient-pressure superconductivity onset above 40~{K} in ({La},{Pr})$_3${Ni}$_2${O}$_7$ films},
  author = {Zhou, Guangdi and Lv, Wei and Wang, Heng and Nie, Zihao and Chen, Yaqi and Li, Yueying and Huang, Haoliang and Chen, Wei-Qiang and Sun, Yu-Jie and Xue, Qi-Kun and Chen, Zhuoyu},
  journal = {Nature},
  volume = {640},
  pages = {641--646},
  year = {2025},
  doi = {10.1038/s41586-025-08755-z}
}

@misc{Shi2026La6512,
  title = {Bulk superconductivity in quintuple-layer square-planar nickelate {La}$_6${Ni}$_5${O}$_{12}$},
  author = {Shi, Mengzhu and Du, Mei and Li, Hongyu and Wang, Zhiwei and Wang, Zhengjie and Xiang, Ziji and Wu, Tao and Chen, Xianhui},
  year = {2026},
  eprint = {2610.20249},
  archivePrefix = {arXiv},
  primaryClass = {cond-mat.supr-con}
}

@misc{Wang2026La6512,
  title = {{$d$}-wave superconductivity in quintuple-layer bulk superconductor {La}$_6${Ni}$_5${O}$_{12}$},
  author = {Wang, Zhan and Wang, Yuxin and Jin, Hui-Ke and Jiang, Kun and Hu, Jiangping},
  year = {2026},
  eprint = {2610.22212},
  archivePrefix = {arXiv},
  primaryClass = {cond-mat.supr-con}
}

@misc{Shao2026La6512,
  title = {Momentum-dependent phonon effects on spin-fluctuation $d$-wave pairing in bulk {La}$_6${Ni}$_5${O}$_{12}$},
  author = {Shao, Dexi and Pan, Zhiming and Zhang, Ming and Li, Yupeng and Lu, Chen},
  year = {2026},
  eprint = {2611.11453},
  archivePrefix = {arXiv},
  primaryClass = {cond-mat.str-el}
}

@article{Georges1996,
  author = {Georges, Antoine and Kotliar, Gabriel and Krauth, Werner and Rozenberg, Marcelo J.},
  title = {{Dynamical mean-field theory of strongly correlated fermion systems and the limit of infinite dimensions}},
  journal = {Rev. Mod. Phys.},
  year = {1996},
  volume = {68},
  pages = {13--125},
  doi = {10.1103/revmodphys.68.13},
  url = {https://doi.org/10.1103/revmodphys.68.13}
}

@article{Kotliar2006,
  author = {Kotliar, G. and Savrasov, S. Y. and Haule, K. and Oudovenko, V. S. and Parcollet, O. and Marianetti, C. A.},
  title = {{Electronic structure calculations with dynamical mean-field theory}},
  journal = {Rev. Mod. Phys.},
  year = {2006},
  volume = {78},
  pages = {865--951},
  doi = {10.1103/revmodphys.78.865},
  url = {https://doi.org/10.1103/revmodphys.78.865}
}

@article{cRPA2004,
  author = {Aryasetiawan, F. and Imada, M. and Georges, A. and Kotliar, G. and Biermann, S. and Lichtenstein, A. I.},
  title = {{Frequency-dependent local interactions and low-energy effective models from electronic structure calculations}},
  journal = {Phys. Rev. B},
  year = {2004},
  volume = {70},
  pages = {195104},
  doi = {10.1103/physrevb.70.195104},
  url = {https://doi.org/10.1103/physrevb.70.195104}
}

@article{Nomura2019,
  title = {Formation of a two-dimensional single-component correlated electron system and band engineering in the nickelate superconductor {NdNiO}$_2$},
  author = {Nomura, Yusuke and Hirayama, Motoaki and Tadano, Terumasa and Yoshimoto, Yoshihide and Nakamura, Kazuma and Arita, Ryotaro},
  journal = {Phys. Rev. B},
  volume = {100},
  pages = {205138},
  year = {2019},
  doi = {10.1103/PhysRevB.100.205138}
}

@article{Gu2020,
  title = {A substantial hybridization between correlated {Ni}-$d$ orbital and itinerant electrons in infinite-layer nickelates},
  author = {Gu, Yuhao and Zhu, Sichen and Wang, Xiaoxuan and Hu, Jiangping and Chen, Hanghui},
  journal = {Commun. Phys.},
  volume = {3},
  pages = {84},
  year = {2020},
  doi = {10.1038/s42005-020-0347-x}
}

@article{Adhikary2020,
  title = {Orbital-selective superconductivity in a two-band model of infinite-layer nickelates},
  author = {Adhikary, Priyo and Bandyopadhyay, Subhadeep and Das, Tanmoy and Dasgupta, Indra and Saha-Dasgupta, Tanusri},
  journal = {Phys. Rev. B},
  volume = {102},
  pages = {100501(R)},
  year = {2020},
  doi = {10.1103/PhysRevB.102.100501}
}

@article{Petocchi2020,
  title = {Normal state of {Nd}$_{1-x}${Sr}$_x${NiO}$_2$ from self-consistent {$GW+\mathrm{EDMFT}$}},
  author = {Petocchi, Francesco and Christiansson, Viktor and Nilsson, Fredrik and Aryasetiawan, Ferdi and Werner, Philipp},
  journal = {Phys. Rev. X},
  volume = {10},
  pages = {041047},
  year = {2020},
  doi = {10.1103/PhysRevX.10.041047}
}

@article{Foyevtsova2023,
  title = {Distinct electridelike nature of infinite-layer nickelates and the resulting theoretical challenges to calculate their electronic structure},
  author = {Foyevtsova, Kateryna and Elfimov, Ilya and Sawatzky, George A.},
  journal = {Phys. Rev. B},
  volume = {108},
  pages = {205124},
  year = {2023},
  doi = {10.1103/PhysRevB.108.205124}
}

@article{Zhang2026Interstitial,
  title = {Reconciling models for infinite-layer nickelate superconductors: Role of interstitial-$s$ band or {$A$}-pocket},
  author = {Zhang, Ao and Deng, Chao and Verhoff, Leonard M. and Jiang, Mi and Yang, Run and Shi, Zhixiang and Held, Karsten and Si, Liang},
  journal = {Chin. Phys. Lett.},
  volume = {43},
  pages = {120709},
  year = {2026},
  doi = {10.1088/0256-307X/43/12/120709}
}

@article{Peng2026Interstitial,
  title = {Role of interstitial $s$ orbital in a model of infinite-layer nickelates},
  author = {Peng, Yan and Peng, Rui and Jiang, Mi},
  journal = {Phys. Rev. B},
  volume = {114},
  pages = {105110},
  year = {2026},
  doi = {10.1103/j7n2-vhkt}
}

@misc{Zhou2025Interstitial,
  title = {Origin of local magnetic exchange interaction in infinite-layer nickelates},
  author = {Zhou, Yanbing and Zhao, Dan and Zeng, Boyun and Xia, Chengliang and Wang, Yu and Chen, Hanghui and Wu, Tao and Chen, Xianhui},
  year = {2025},
  eprint = {2505.09476},
  archivePrefix = {arXiv},
  primaryClass = {cond-mat.supr-con}
}

@article{Li2025Electride,
  title = {Observation of electridelike $s$ states coexisting with correlated $d$ electrons in {NdNiO}$_2$},
  author = {Li, Chihao and Chen, Yutong and Ding, Xiang and Zhuang, Yezhao and Guo, Nan and Chen, Zhihui and Fan, Yu and Ye, Jiahao and An, Zhitong and Sangphet, Suppanut and Tang, Shenglin and Wang, Xiaoxiao and Huang, Hai and Xu, Haichao and Feng, Donglai and Peng, Rui},
  journal = {Phys. Rev. Lett.},
  volume = {135},
  pages = {116501},
  year = {2025},
  doi = {10.1103/tptb-8hb4}
}

@article{Plienbumrung2022,
  title = {Screening in a two-band model for superconducting infinite-layer nickelate},
  author = {Plienbumrung, Tharathep and Daghofer, Maria and Schmid, Michael and Ole\'s, Andrzej M.},
  journal = {Phys. Rev. B},
  volume = {106},
  pages = {134504},
  year = {2022},
  doi = {10.1103/PhysRevB.106.134504}
}

@article{Ding2023Hydrogen,
  title = {Critical role of hydrogen for superconductivity in nickelates},
  author = {Ding, Xiang and Tam, Charles C. and Sui, Xuelei and Zhao, Yan and Xu, Minghui and Choi, Jaewon and Leng, Huaqian and Zhang, Ji and Wu, Mei and Xiao, Haiyan and Zu, Xiaotao and Garcia-Fernandez, Mirian and Agrestini, Stefano and Wu, Xiaoqiang and Wang, Qingyuan and Gao, Peng and Li, Sean and Huang, Bing and Zhou, Ke-Jin and Qiao, Liang},
  journal = {Nature},
  volume = {615},
  pages = {50--55},
  year = {2023},
  doi = {10.1038/s41586-022-05657-2}
}

@article{Chen2023ChargeOrder,
  title = {An electronic origin of charge order in infinite-layer nickelates},
  author = {Chen, Hanghui and Yang, Yi-feng and Zhang, Guang-Ming and Liu, Hongquan},
  journal = {Nature Communications},
  volume = {14},
  pages = {5477},
  year = {2023},
  doi = {10.1038/s41467-023-41236-3}
}

@article{Meier2024,
  title = {Preempted phonon-mediated superconductivity in the infinite-layer nickelates},
  author = {Meier, Q. N. and de Vaulx, J. B. and Bernardini, F. and Botana, A. S. and Blase, X. and Olevano, V. and Cano, A.},
  journal = {Phys. Rev. B},
  volume = {109},
  pages = {184505},
  year = {2024},
  doi = {10.1103/PhysRevB.109.184505}
}

@article{Li2024Louie,
  title = {Two-gap superconductivity and the decisive role of rare-earth $d$ electrons in infinite-layer nickelates},
  author = {Li, Zhenglu and Louie, Steven G.},
  journal = {Phys. Rev. Lett.},
  volume = {133},
  pages = {126401},
  year = {2024},
  doi = {10.1103/PhysRevLett.133.126401}
}

@article{Verhoff2025,
  title = {Surfaces and interfaces of infinite-layer nickelates studied by dynamical mean-field theory},
  author = {Verhoff, Leonard M. and Si, Liang and Held, Karsten},
  journal = {Phys. Rev. B},
  volume = {112},
  pages = {195122},
  year = {2025},
  doi = {10.1103/v47l-zwnn}
}

@article{Botana2020PRX,
  title = {Similarities and differences between {LaNiO}$_2$ and {CaCuO}$_2$ and implications for superconductivity},
  author = {Botana, Antia S. and Norman, Michael R.},
  journal = {Phys. Rev. X},
  volume = {10},
  pages = {011024},
  year = {2020},
  doi = {10.1103/PhysRevX.10.011024}
}

@article{Wu2020PRB,
  title = {Robust $d_{x^2-y^2}$-wave superconductivity of infinite-layer nickelates},
  author = {Wu, Xianxin and Di Sante, Domenico and Schwemmer, Tilman and Hanke, Werner and Hwang, Harold Y. and Raghu, Srinivas and Thomale, Ronny},
  journal = {Phys. Rev. B},
  volume = {101},
  pages = {060504(R)},
  year = {2020},
  doi = {10.1103/PhysRevB.101.060504}
}

@article{Kitatani2020npj,
  title = {Nickelate superconductors---a renaissance of the one-band {H}ubbard model},
  author = {Kitatani, Motoharu and Si, Liang and Janson, Oleg and Arita, Ryotaro and Zhong, Zhicheng and Held, Karsten},
  journal = {npj Quantum Materials},
  volume = {5},
  pages = {59},
  year = {2020},
  doi = {10.1038/s41535-020-00260-y}
}

@article{LaBollita2022FiveLayer,
  title = {Correlated electronic structure of a quintuple-layer nickelate},
  author = {LaBollita, Harrison and Botana, Antia S.},
  journal = {Phys. Rev. B},
  volume = {105},
  pages = {085118},
  year = {2022},
  doi = {10.1103/PhysRevB.105.085118}
}

@article{Luo2023PRL,
  title = {Bilayer two-orbital model of {La}$_3${Ni}$_2${O}$_7$ under pressure},
  author = {Luo, Zhihui and Hu, Xunwu and Wang, Meng and W\'u, W\'ei and Yao, Dao-Xin},
  journal = {Phys. Rev. Lett.},
  volume = {131},
  pages = {126001},
  year = {2023},
  doi = {10.1103/PhysRevLett.131.126001}
}

@article{Yang2023FRG327,
  title = {Possible $s_\pm$-wave superconductivity in {La}$_3${Ni}$_2${O}$_7$},
  author = {Yang, Qing-Geng and Wang, Da and Wang, Qiang-Hua},
  journal = {Phys. Rev. B},
  volume = {108},
  pages = {L140505},
  year = {2023},
  doi = {10.1103/PhysRevB.108.L140505}
}

@article{Zhang2023Dagotto,
  title = {Electronic structure, dimer physics, orbital-selective behavior, and magnetic tendencies in the bilayer nickelate superconductor {La}$_3${Ni}$_2${O}$_7$ under pressure},
  author = {Zhang, Yang and Lin, Ling-Fang and Moreo, Adriana and Dagotto, Elbio},
  journal = {Phys. Rev. B},
  volume = {108},
  pages = {L180510},
  year = {2023},
  doi = {10.1103/PhysRevB.108.L180510}
}

@article{Yang2023TwoComp,
  title = {Interlayer valence bonds and two-component theory for high-${T}_c$ superconductivity of {La}$_3${Ni}$_2${O}$_7$ under pressure},
  author = {Yang, Yi-feng and Zhang, Guang-Ming and Zhang, Fu-Chun},
  journal = {Phys. Rev. B},
  volume = {108},
  pages = {L201108},
  year = {2023},
  doi = {10.1103/PhysRevB.108.L201108}
}

@article{Lechermann2023La327,
  title = {Electronic correlations and superconducting instability in {La}$_3${Ni}$_2${O}$_7$ under high pressure},
  author = {Lechermann, Frank and Gondolf, Jannik and B\"otzel, Steffen and Eremin, Ilya M.},
  journal = {Phys. Rev. B},
  volume = {108},
  pages = {L201121},
  year = {2023},
  doi = {10.1103/PhysRevB.108.L201121}
}

@article{Qu2024PRL,
  title = {Bilayer {$t$-$J$-$J_\perp$} model and magnetically mediated pairing in the pressurized nickelate {La}$_3${Ni}$_2${O}$_7$},
  author = {Qu, Xing-Zhou and Qu, Dai-Wei and Chen, Jialin and Wu, Congjun and Yang, Fan and Li, Wei and Su, Gang},
  journal = {Phys. Rev. Lett.},
  volume = {132},
  pages = {036502},
  year = {2024},
  doi = {10.1103/PhysRevLett.132.036502}
}

@article{Sakakibara2024La327,
  title = {Possible high-${T}_c$ superconductivity in {La}$_3${Ni}$_2${O}$_7$ under high pressure through manifestation of a nearly half-filled bilayer {H}ubbard model},
  author = {Sakakibara, Hirofumi and Kitamine, Naoya and Ochi, Masayuki and Kuroki, Kazuhiko},
  journal = {Phys. Rev. Lett.},
  volume = {132},
  pages = {106002},
  year = {2024},
  doi = {10.1103/PhysRevLett.132.106002}
}

@article{Lu2024La327,
  title = {Interlayer-coupling-driven high-temperature superconductivity in {La}$_3${Ni}$_2${O}$_7$ under pressure},
  author = {Lu, Chen and Pan, Zhiming and Yang, Fan and Wu, Congjun},
  journal = {Phys. Rev. Lett.},
  volume = {132},
  pages = {146002},
  year = {2024},
  doi = {10.1103/PhysRevLett.132.146002}
}

@article{Zhang2024Weng,
  title = {Strong pairing originated from an emergent {$Z_2$} {B}erry phase in {La}$_3${Ni}$_2${O}$_7$},
  author = {Zhang, Jing-Xuan and Zhang, Hao-Kai and You, Yi-Zhuang and Weng, Zheng-Yu},
  journal = {Phys. Rev. Lett.},
  volume = {133},
  pages = {126501},
  year = {2024},
  doi = {10.1103/PhysRevLett.133.126501}
}

@article{Sakakibara2024La4310,
  title = {Theoretical analysis on the possibility of superconductivity in the trilayer {R}uddlesden-{P}opper nickelate {La}$_4${Ni}$_3${O}$_{10}$ under pressure and its experimental examination: Comparison with {La}$_3${Ni}$_2${O}$_7$},
  author = {Sakakibara, Hirofumi and Ochi, Masayuki and Nagata, H. and Ueki, Y. and Sakurai, H. and Matsumoto, R. and Terashima, K. and Hirose, K. and Ohta, H. and Kato, M. and Takano, Y. and Kuroki, Kazuhiko},
  journal = {Phys. Rev. B},
  volume = {109},
  pages = {144511},
  year = {2024},
  doi = {10.1103/PhysRevB.109.144511}
}

@article{LaBollita2024La4310,
  title = {Electronic structure and magnetic tendencies of trilayer {La}$_4${Ni}$_3${O}$_{10}$ under pressure: Structural transition, molecular orbitals, and layer differentiation},
  author = {LaBollita, Harrison and Kapeghian, Jesse and Norman, Michael R. and Botana, Antia S.},
  journal = {Phys. Rev. B},
  volume = {109},
  pages = {195151},
  year = {2024},
  doi = {10.1103/PhysRevB.109.195151}
}

@article{Yang2024FRG4310,
  title = {Effective model and $s_\pm$-wave superconductivity in trilayer nickelate {La}$_4${Ni}$_3${O}$_{10}$},
  author = {Yang, Qing-Geng and Jiang, Kai-Yue and Wang, Da and Lu, Hong-Yan and Wang, Qiang-Hua},
  journal = {Phys. Rev. B},
  volume = {109},
  pages = {L220506},
  year = {2024},
  doi = {10.1103/PhysRevB.109.L220506}
}

@article{Wang2024CPLReview,
  title = {Normal and superconducting properties of {La}$_3${Ni}$_2${O}$_7$},
  author = {Wang, Meng and Wen, Hai-Hu and Wu, Tao and Yao, Dao-Xin and Xiang, Tao},
  journal = {Chin. Phys. Lett.},
  volume = {41},
  pages = {077402},
  year = {2024},
  doi = {10.1088/0256-307X/41/7/077402}
}

@article{Gu2025Wu327,
  title = {Effective model and pairing tendency in the bilayer {N}i-based superconductor {La}$_3${Ni}$_2${O}$_7$},
  author = {Gu, Yuhao and Le, Congcong and Yang, Zhesen and Wu, Xianxin and Hu, Jiangping},
  journal = {Phys. Rev. B},
  volume = {111},
  pages = {174506},
  year = {2025},
  doi = {10.1103/PhysRevB.111.174506}
}

@article{Yue2025NSR,
  title = {Correlated electronic structures and unconventional superconductivity in bilayer nickelate heterostructures},
  author = {Yue, Changming and Miao, Jian-Jian and Huang, Haoliang and Hua, Yichen and Li, Peng and Li, Yueying and Zhou, Guang-Di and Lv, Wei and Yang, Qi-Shuo and Yang, Fan and Sun, Hong-Yi and Sun, Yu-Jie and Lin, Jun-Hao and Xue, Qi-Kun and Chen, Zhuo-Yu and Chen, Wei-Qiang},
  journal = {Natl. Sci. Rev.},
  volume = {12},
  pages = {nwaf253},
  year = {2025},
  doi = {10.1093/nsr/nwaf253}
}

@article{Wang2025NSR,
  title = {Recent progress in nickelate superconductors},
  author = {Wang, Yuxin and Jiang, Kun and Ying, Jianjun and Wu, Tao and Cheng, Jinguang and Hu, Jiangping and Chen, Xianhui},
  journal = {Natl. Sci. Rev.},
  volume = {12},
  pages = {nwaf373},
  year = {2025},
  doi = {10.1093/nsr/nwaf373}
}

@article{Puphal2026NRP,
  title = {Superconductivity in infinite-layer and {R}uddlesden--{P}opper nickelates},
  author = {Puphal, Pascal and Sch\"afer, Thomas and Keimer, Bernhard and Hepting, Matthias},
  journal = {Nature Reviews Physics},
  volume = {8},
  pages = {70--85},
  year = {2026},
  doi = {10.1038/s42254-025-00898-2}
}

@article{Shen2023La327,
  title = {Effective bi-layer model {Hamiltonian} and density-matrix renormalization group study for the high-{$T_c$} superconductivity in {La}$_3${Ni}$_2${O}$_7$ under high pressure},
  author = {Shen, Yang and Qin, Mingpu and Zhang, Guang-Ming},
  journal = {Chin. Phys. Lett.},
  volume = {40},
  pages = {127401},
  year = {2023},
  doi = {10.1088/0256-307X/40/12/127401}
}

@article{Liao2023La327,
  title = {Electron correlations and superconductivity in {La}$_3${Ni}$_2${O}$_7$ under pressure tuning},
  author = {Liao, Zhiguang and Chen, Lei and Duan, Guijing and Wang, Yiming and Liu, Changle and Yu, Rong and Si, Qimiao},
  journal = {Phys. Rev. B},
  volume = {108},
  pages = {214522},
  year = {2023},
  doi = {10.1103/PhysRevB.108.214522}
}

@article{Liu2023La327,
  title = {{$s^{\pm}$}-wave pairing and the destructive role of apical-oxygen deficiencies in {La}$_3${Ni}$_2${O}$_7$ under pressure},
  author = {Liu, Yu-Bo and Mei, Jia-Wei and Ye, Fei and Chen, Wei-Qiang and Yang, Fan},
  journal = {Phys. Rev. Lett.},
  volume = {131},
  pages = {236002},
  year = {2023},
  doi = {10.1103/PhysRevLett.131.236002}
}

@article{Ouyang2024La327,
  title = {{Hund} electronic correlation in {La}$_3${Ni}$_2${O}$_7$ under high pressure},
  author = {Ouyang, Zhenfeng and Wang, Jia-Ming and Wang, Jing-Xuan and He, Rong-Qiang and Huang, Li and Lu, Zhong-Yi},
  journal = {Phys. Rev. B},
  volume = {109},
  pages = {115114},
  year = {2024},
  doi = {10.1103/PhysRevB.109.115114}
}

@article{Tian2024La327,
  title = {Correlation effects and concomitant two-orbital $s_{\pm}$-wave superconductivity in {La}$_3${Ni}$_2${O}$_7$ under high pressure},
  author = {Tian, Yi-Heng and Chen, Yin and Wang, Jia-Ming and He, Rong-Qiang and Lu, Zhong-Yi},
  journal = {Phys. Rev. B},
  volume = {109},
  pages = {165154},
  year = {2024},
  doi = {10.1103/PhysRevB.109.165154}
}

@article{Xia2025La327,
  title = {Sensitive dependence of pairing symmetry on {Ni}-$e_g$ crystal field splitting in the nickelate superconductor {La}$_3${Ni}$_2${O}$_7$},
  author = {Xia, Chengliang and Liu, Hongquan and Zhou, Shengjie and Chen, Hanghui},
  journal = {Nat. Commun.},
  volume = {16},
  pages = {1054},
  year = {2025},
  doi = {10.1038/s41467-025-56206-0}
}

@article{Zhang2026La5311,
  title = {Pairing mechanism and superconductivity in pressurized {La}$_5${Ni}$_3${O}$_{11}$},
  author = {Zhang, Ming and Chen, Cui-Qun and Yao, Dao-Xin and Yang, Fan},
  journal = {Sci. China Phys. Mech. Astron.},
  volume = {69},
  pages = {257411},
  year = {2026},
  doi = {10.1007/s11433-025-2907-0}
}

@article{Werner2006CTHYB,
  title = {Continuous-time solver for quantum impurity models},
  author = {Werner, Philipp and Comanac, Armin and de' Medici, Luca and Troyer, Matthias and Millis, Andrew J.},
  journal = {Phys. Rev. Lett.},
  volume = {97},
  pages = {076405},
  year = {2006},
  doi = {10.1103/PhysRevLett.97.076405}
}

@article{Gull2011CTQMC,
  title = {Continuous-time {M}onte {C}arlo methods for quantum impurity models},
  author = {Gull, Emanuel and Millis, Andrew J. and Lichtenstein, Alexander I. and Rubtsov, Alexey N. and Troyer, Matthias and Werner, Philipp},
  journal = {Rev. Mod. Phys.},
  volume = {83},
  pages = {349--404},
  year = {2011},
  doi = {10.1103/RevModPhys.83.349}
}

@article{Wang2009SelfEnergy,
  title = {Antiferromagnetism and the gap of a {M}ott insulator: Results from analytic continuation of the self-energy},
  author = {Wang, X. and Gull, E. and de' Medici, L. and Capone, M. and Millis, A. J.},
  journal = {Phys. Rev. B},
  volume = {80},
  pages = {045101},
  year = {2009},
  doi = {10.1103/PhysRevB.80.045101}
}

@article{Kresse1996CMS,
  title = {Efficiency of ab-initio total energy calculations for metals and semiconductors using a plane-wave basis set},
  author = {Kresse, G. and Furthm{\"u}ller, J.},
  journal = {Comput. Mater. Sci.},
  volume = {6},
  pages = {15--50},
  year = {1996},
  doi = {10.1016/0927-0256(96)00008-0}
}

@article{Kresse1996PRB,
  title = {Efficient iterative schemes for ab initio total-energy calculations using a plane-wave basis set},
  author = {Kresse, G. and Furthm{\"u}ller, J.},
  journal = {Phys. Rev. B},
  volume = {54},
  pages = {11169--11186},
  year = {1996},
  doi = {10.1103/PhysRevB.54.11169}
}

@article{Kresse1999PAW,
  title = {From ultrasoft pseudopotentials to the projector augmented-wave method},
  author = {Kresse, G. and Joubert, D.},
  journal = {Phys. Rev. B},
  volume = {59},
  pages = {1758--1775},
  year = {1999},
  doi = {10.1103/PhysRevB.59.1758}
}

@misc{Liu2026Figshare,
  author = {Liu, Yue and Yue, Changming and Hu, Haoyu},
  title = {{Data for ``Electronic Correlations and $d$-Wave Superconductivity in La$_6$Ni$_5$O$_{12}$''}},
  howpublished = {Version 1, [Dataset], Figshare},
  year = {2026},
  doi = {10.6084/m9.figshare.35362609.v1}
}

@article{Perdew1996PBE,
  title = {Generalized gradient approximation made simple},
  author = {Perdew, John P. and Burke, Kieron and Ernzerhof, Matthias},
  journal = {Phys. Rev. Lett.},
  volume = {77},
  pages = {3865--3868},
  year = {1996},
  doi = {10.1103/PhysRevLett.77.3865}
}

@article{Pizzi2020Wannier90,
  title = {{Wannier90} as a community code: new features and applications},
  author = {Pizzi, Giovanni and Vitale, Valerio and Arita, Ryotaro and Bl{\"u}gel, Stefan and Freimuth, Frank and
            G{\'e}ranton, Guillaume and Gibertini, Marco and Gresch, Dominik and Johnson, Charles and Koretsune, Takashi and
            Ib{\'a}{\~n}ez-Azpiroz, Julen and Lee, Hyungjun and Lihm, Jae-Mo and Marchand, Daniel and Marrazzo, Antimo and
            Mokrousov, Yuriy and Mustafa, Jamal I. and Nohara, Yoshiro and Nomura, Yusuke and Paulatto, Lorenzo and
            Ponc{\'e}, Samuel and Ponweiser, Thomas and Qiao, Junfeng and Th{\"o}le, Florian and Tsirkin, Stepan S. and
            Wierzbowska, Malgorzata and Marzari, Nicola and Vanderbilt, David and Souza, Ivo and Mostofi, Arash A. and Yates, Jonathan R.},
  journal = {J. Phys.: Condens. Matter},
  volume = {32},
  pages = {165902},
  year = {2020},
  doi = {10.1088/1361-648X/ab51ff}
}
